\documentclass[review,3p, times]{elsarticle}

\usepackage[english]{babel}
\usepackage{amsmath}
\usepackage{amssymb}
\usepackage{bm}
\usepackage{amsthm}

\usepackage{enumitem}
\theoremstyle{remark}
\newtheorem{remark}{Remark}
\usepackage{algorithm}
\usepackage{algpseudocode}
\usepackage{booktabs}
\usepackage{array}
\usepackage{longtable}
\usepackage{tcolorbox}
\usepackage{tikz}
\usepackage{siunitx}
\theoremstyle{definition}

\usepackage{subcaption}
\usepackage[colorlinks=true, allcolors=blue]{hyperref}
\usepackage{xcolor}
\usepackage[normalem]{ulem}

\definecolor{mainblue}{RGB}{31, 78, 121}
\definecolor{accentred}{RGB}{192, 0, 0}
\definecolor{accentgreen}{RGB}{0, 112, 44}
\definecolor{boxbg}{RGB}{235, 244, 255}
\definecolor{notebg}{RGB}{255, 248, 230}
\definecolor{noteborder}{RGB}{255, 165, 0}

\tcbuselibrary{skins, breakable}

\newtcolorbox{formulabox}[1][]{
  enhanced, colback=boxbg, colframe=mainblue,
  fonttitle=\bfseries, title=#1, boxrule=1pt, arc=4pt
}
\newtcolorbox{notebox}[1][Caution]{
  enhanced, colback=notebg, colframe=noteborder,
  fonttitle=\bfseries\color{noteborder}, title=#1, boxrule=1pt, arc=4pt
}
\newtcolorbox{resultbox}[1][Final results]{
  enhanced, colback=white, colframe=accentred,
  fonttitle=\bfseries\color{accentred}, title=#1, boxrule=1.5pt, arc=4pt
}

\journal{Ocean Engineering}

\graphicspath{{figs/}{./}}   
\begin{document}

\begin{frontmatter}

\title{Bridging model simplicity and plant complexity: the dominant role of curvature feedforward over cost tuning in Linear MPC for KVLCC2 Berthing}

\author[label1]{Jaeyong Lee\corref{cor1}}
\ead{jlee@deu.ac.kr}

\cortext[cor1]{Corresponding author}

\affiliation[label1]{organization={Dept. of Naval Arch. and Ocean Eng., Dong-eui University},
            city={Busan}, 
            postcode={47340}, 
            country={Rep. of KOREA}}

\author[label2]{Toshiyuki Ohtsuka}
\ead{ohtsuka.toshiyuki.7z@kyoto-u.ac.jp}
\affiliation[label2]{organization={Graduate School of Informatics, Kyoto University},
             city={Kyoto}, 
             postcode={606-8501}, 
             country={JAPAN}}

\begin{abstract}
This study examines whether a linear model predictive control (MPC) scheme designed from a low-order model can guide a large ship along a curved approach path while it decelerates toward the berth, and what limits its accuracy. We identify a first-order Nomoto+surge nominal model of the KVLCC2 tanker from simulated zigzag and surge-step maneuvers on a nonlinear Manoeuvring Mathematical Modeling Group (MMG) model; the model is relinearized at the current speed as the ship slows from $5$ to $3$~kt. On the MMG plant, cross-track accuracy is sensitive to a scalar multiplier on the curvature-feedforward term. Jointly optimizing this multiplier with the cost weights reduces the maximum cross-track error to $0.99$~m, compared with an $18.0$~m floor from retuning the weights alone. Decomposing the MPC optimal input shows that cross-track error is dominated by curvature feedforward rather than state feedback. The required correction stems from dynamics omitted by the nominal model (e.g., sway and nonlinear resistance); this mismatch is systematic and scales with path curvature rather than behaving as a bounded, zero-mean disturbance. Hence, constraint tightening is not the most natural robustness mechanism for such mismatch. 
\end{abstract}

\begin{highlights}
\item A low-order gray-box model suffices to design a linear MPC for tanker berthing
\item Curvature feedforward, not feedback cost tuning, dominates cross-track accuracy
\item One curvature-gain multiplier absorbs most of the model-plant mismatch
\item Joint re-optimization cuts maximum cross-track error from 18.0 m to 0.99 m
\item Mismatch is curvature-scaling, so rigid-tube robust MPC is a poor fit
\end{highlights}


\end{frontmatter}


\section*{Nomenclature}
\addcontentsline{toc}{section}{Nomenclature}

\noindent\textit{Notation.} Scalars are set in italic (e.g.\ $a$, $T_s$, $e_y$); vectors and matrices in bold italic (e.g.\ $\bm{x}$, $\bm{A}_d$, $\bm{Q}_s$). Subscripts and superscripts are never bold, and a single element identified by index subscripts (e.g.\ $A_{d,r\delta}$, the $(r,\delta)$ element of $\bm{A}_d$) is a scalar and therefore italic.\par\medskip

\begin{longtable}{@{}lp{10.5cm}@{}}
\toprule
Symbol & Meaning (first defined) \\
\midrule
\endhead
$\bm{x}$ & State vector, $(e_y,e_\psi,r,\delta,u)^T$ (Eq.~\eqref{eq:state-input-def}) \\
$\bm{u}_c$ & Control input vector, $(\dot\delta,\Delta n)^T$ (Eq.~\eqref{eq:state-input-def}) \\
$e_y$ & Cross-track error (Eq.~\eqref{eq:ey_def}) \\
$e_\psi$ & Heading error, $\psi-\psi_r$ (Eq.~\eqref{eq:error_def}) \\
$r$ & Yaw rate [rad/s] \\
$\delta,\dot\delta$ & Rudder angle, rudder rate \\
$\Delta n$ & Propeller RPM increment [rps] \\
$\kappa(s)$ & Path curvature at arc length $s$ \\
$\psi_r(s)$ & Reference path heading at arc length $s$ \\
$\bm{p}(k),\ \bm{p}_r(s)=(x_r(s),y_r(s))$ & Vessel position at time $k$; reference path position at arc length $s$ \\
$\bm{t}(s),\bm{n}(s)$ & Path tangent, normal unit vectors (Eq.~\eqref{eq:TN_def}) \\
$s^\ast(k)$ & Projected arc-length coordinate of the vessel at time $k$ (Section~\ref{ssec:frenet}) \\
$K,T$ & Nomoto gain, time constant \\
$M$ & Number of samples in the identification record (Eq.~\eqref{eq:ls-regressor}) \\
$K_u,T_u$ & Surge gain, time constant \\
$\bm{A}_c,\bm{B}_c,\bm{d}_c$ & Continuous-time state-space matrices and curvature forcing vector \\
$\bm{d}_e$ & Curvature forcing of the path-error subsystem (Eq.~\eqref{eq:path_error_ss}) \\
$d_{11},d_{22}$ & Linear and quadratic surge resistance coefficients (Eq.~\eqref{eq:surgedynamicsmodel}) \\
$d(\cdot,\cdot),d_{\min}$ & Distance to the avoidance polygon and its minimum clearance (Eq.~\eqref{eq:clearance-constraint}) \\
$w_g$ & Width of the Gaussian curvature filter (Eq.~\eqref{eq:kappa-gaussian}) \\
$\bm{A}_d,\bm{B}_d,\bm{d}_d$ & Discrete-time (ZOH) state-space matrices and forcing vector (Section~\ref{ssec:zoh}) \\
$\bar{\bm{A}}_d,\bar{\bm{B}}_d,\bar{\bm{d}}_d$ & Normalized counterparts used in the QP (Section~\ref{ssec:discrete-normalized-model}) \\
$\lambda,\gamma$ & Discrete decay factors $e^{-T_s/T}$, $e^{-T_s/T_u}$ (Eq.~\eqref{eq:Ad-Bd-dd-def}) \\
$\bm{G}_m,\bm{H}_m,\bm{D}_m$ & MPC prediction matrices \\
$\bm{Q}_s,\bm{R}_s$ & Nominal MPC cost weights (normalized coordinates) \\
$\bm{Q}_\mathrm{anc},\bm{R}_\mathrm{anc}$ & Ancillary gain design weights (diagonal elements $Q_{\mathrm{anc},i}$, $R_{\mathrm{anc},i}$) -- a separate infinite-horizon DARE problem, not the same optimization as $\bm{Q}_s,\bm{R}_s$ \\
$\bm{S}_x,\bm{S}_u$ & Diagonal normalization (scaling) matrices for the state and input (Section~\ref{ssec:normalization}) \\
$\bm{e}_p$ & Position error vector $\bm{p}-\bm{p}_r(s^\ast)$ (Section~\ref{ssec:frenet}) \\
$\bm{x}_N$ & Local Nomoto state vector used only in the model derivation \\
$r_\mathrm{P}$ & Pearson correlation coefficient \\
$\bm{U}^\ast$ & Nominal optimal control sequence, solution of the QP of Eq.~\eqref{eq:qp-constrained} \\
$\bm{\Gamma},\bm{\Gamma}_\text{phys}$ & MPC gain matrix (normalized, physical coordinates), $\bm{\Gamma}\triangleq\bm{H}^{-1}\bm{H}_m^T\bar{\bm{Q}}$ \\
$\bm{K}_f$ & Gradient map $\bm{H}_m^T\bar{\bm{Q}}$, so that $\bm{f}=\bm{K}_f\bm{E}_0$ (Eq.~\eqref{eq:optimal-U}) \\
$\bm{S}_i,\bm{U}_i$ & Inverse scaling matrices $\bm{S}_x^{-1}$, $\bm{S}_u^{-1}$ (Section~\ref{ssec:normalization}) \\
$\bm{K}_\text{anc}$ & Ancillary correction gain \\
$N_p,N_c$ & Prediction horizon, control horizon \\
$T_s$ & Sampling period \\
$c_\kappa$ & Curvature-gain multiplier applied to $\kappa(s)$ (Eq.~\eqref{eq:Ac_Bc_dc}) \\
\bottomrule
\end{longtable}

\section{Introduction}

\subsection{Background and Motivation}
\label{ssec:background-motivation}

Autonomous ship berthing is one of the most demanding maritime sub-problems due to tight positional accuracy requirements, strongly nonlinear low-speed hydrodynamics, and quay-side disturbances~\cite{sun2026aisberthing}. Ship berthing control faces a fundamental data limitation: full Manoeuvring Mathematical Modeling Group (MMG) hydrodynamic derivatives require expensive captive-model testing that is rarely performed for in-service vessels. Instead, what is practically obtainable is a small set of low-speed maneuvering tests (zigzag, turning circle, and speed/RPM runs) following standard IMO/ITTC protocols adapted for berthing speeds. This creates an unavoidable gap between the simplified low-order model used for controller design and the higher-fidelity, unknown real vessel dynamics. 

Recent research shows a clear shift toward integrated, autonomous decision-making systems. Although reinforcement learning (RL) represents a promising tool for this decision-making layer, deploying it on full-scale vessels is severely hindered by excessive exploration costs, critical safety risks, and environmental uncertainties~\cite{cui2019rlboat}. Model predictive control (MPC) has by contrast demonstrated substantial success by directly incorporating operational constraints and vessel dynamics~\cite{zhang2023maneuvering}. However, MPC presupposes access to an adequately accurate maneuvering model, bringing the problem back to the core identification bottleneck. This paper investigates whether a linear MPC built from such a low-order model can reliably track a curved berthing path despite this gap.

To address this bottleneck, we identify a low-order \emph{gray-box} model from berthing-speed maneuvering tests~\cite{greyboxreview2022}. Unlike black-box neural network models previously used for ship path following and berthing~\cite{wakita2024mbrl}, our gray-box model retains an explicit physical structure (a first-order Nomoto/surge model), making the sources of tracking error and model-plant mismatch directly interpretable. This mechanistic analysis provides a clear account of the controller's strengths and limitations, establishing a candidate foundation for future gray-box-to-RL pipelines.

\subsection{Related Works}
\label{sec:related-work}

\paragraph{Nomoto/gray-box models for ship MPC}
The first-order Nomoto model~\cite{nomoto1957} remains the standard low-order steering model identified from sea trials via a classical procedure~\cite{journee2001}. While Nomoto-based linear MPC and its adaptive variants have been validated for path following~\cite{shipmpc2023,ren2018adaptive}, and gray-box identification of MMG-type models from maneuvering data has been demonstrated~\cite{greyboxreview2022}, full nonlinear Fossen-model-based NMPC berthing controllers~\cite{mmgnmpcberthing2026} sidestep model-plant mismatch at the expense of requiring complete hydrodynamic derivatives and high computational loads. It remains open how much accuracy a simple gray-box model retains under deliberate model simplification.

\paragraph{Tube MPC under bounded disturbances}
Tube MPC~\cite{mayne2005robust} has been successfully applied to vessel dynamic positioning under bounded environmental disturbances~\cite{tubedp2019}. However, rigid-tube formulations become conservative or fail when mismatch is state- or input-dependent rather than a fixed additive bound~\cite{parametricrmpc2022,sltmpc2021}. Whether such state-dependent, curvature-driven mismatch dominates in first-order gray-box berthing MPC has not been empirically characterized.

\paragraph{Adaptive mismatch compensation}
Embedded online disturbance estimation~\cite{disturbcompmpc} and adaptive Nomoto models~\cite{ren2018adaptive} update parameters to track model error dynamically instead of relying on a fixed offline bound. However, these works do not isolate the specific structural mechanism of curvature-driven mismatch that justifies adaptive responses over rigid-tube tightening.

\paragraph{Curvature feedforward}
In lateral control for automated highway and autonomous vehicles, adding curvature feedforward reduces tracking errors far beyond what feedback gain tuning alone can achieve~\cite{uspatent5979581,chen2022mpcpreview}. In ship path following, path curvature is commonly handled at the guidance level, where it enters the desired heading or yaw-rate reference through the Frenet--Serret kinematics~\cite{dopan2004,breivik2004,belleter2019}. Placing the curvature instead in the prediction model of a linear MPC, as an exogenous forcing term, offers a slowly responding ship three practical advantages: the curvature over the whole horizon is previewed, the resulting rudder action is computed through the ship dynamics, and this action is subject to the same input constraints as the feedback within a single optimization. It also keeps the curvature contribution separable in the control law. Existing literature demonstrates this effect empirically, leaving a gap for an explicit algebraic account of how cost weights and curvature feedforward interact in MPC formulations.

\subsection{Statement of Contributions}
\label{ssec:contributions}

This paper addresses the four research gaps identified above through the following core contributions:

\begin{enumerate}

  \item \textbf{Low-Order Gray-Box Identification and MPC Design:}
  We identify a low-order nominal gray-box model from simulated berthing
  maneuvering data generated by the nonlinear MMG plant and formulate a
  linear MPC with explicit curvature-preview feedforward
  (Section~\ref{sec:mpc-formulation}), retaining a compact model structure
  for analytical tractability.

  \item \textbf{Algebraic Decomposition of Control Law:}
  We derive the closed-form expression of the unconstrained MPC control law and decompose it into
  state-feedback, curvature-feedforward, and speed-tracking terms
  (Section~\ref{sec:mechanistic-analysis}), thereby establishing the explicit
  dependence of the rudder-rate command on the cost weights and curvature
  preview.

  \item \textbf{Characterization of Model--Plant Mismatch:}
  Using problem-specific data, we characterize the state-dependent and
  curvature-dependent structure of the mismatch between the nominal model
  and the nonlinear MMG plant (Section~\ref{ssec:mismatch-mechanism}), and
  identify its implications for online adaptive compensation versus
  conventional rigid-tube tightening.

  \item \textbf{Closed-Loop Evaluation and Gap Quantification:}
  We evaluate the proposed controller against the nonlinear MMG plant in
  simulated berthing maneuvers (Section~\ref{sec:results}),
  quantify the resulting model--plant performance gap, and assess the
  effectiveness and limitations of scalar curvature-gain compensation.

\end{enumerate}

Rather than relying on a single tracking metric, this work establishes a
mechanistic interpretation of the closed-loop control behavior, supported by
a systematic and reproducible parameter-design procedure.

\subsection{Paper Organization}
\label{ssec:paper-organization}

The remainder of this paper is organized as follows. Section~\ref{sec:modeling}
formulates the control-oriented low-order model, combining first-order Nomoto
and surge dynamics with Frenet--Serret error kinematics, and develops the
corresponding linear MPC with curvature-preview feedforward. Section~\ref{sec:mechanistic-analysis} derives the closed-form expression of the unconstrained optimal control law, analytically characterizing the limits of state-feedback tuning and the mechanism of curvature-feedforward compensation. Section~\ref{sec:results} presents the simulation study. It first specifies the KVLCC2 berthing scenario at Sinseondae Terminal, the reference path, and the data-driven parameter design based on Bayesian optimization (Section~\ref{sec:sim-preparation}), and then evaluates closed-loop performance on the matched Nomoto plant and the mismatched MMG plant, validating the theoretical decomposition and computational tractability. Finally, Section~\ref{sec:conclusion} summarizes the findings, limitations, and future research directions.

\section{Control-Oriented Low-Order Berthing Dynamics}
\label{sec:modeling}

Ship hydrodynamic modeling balances physical fidelity against empirical identification. Standard white-box formulations (e.g., the MMG model) detail complex hydrodynamic mechanisms but require costly captive model tests. Conversely, purely data-driven black-box models sacrifice physical interpretability and out-of-distribution generalization. To reconcile this trade-off, we adopt a gray-box approach that enforces a physics-informed structure while identifying key maneuvering coefficients from low-speed berthing trials. This yields a mathematically concise yet physically interpretable foundation for the low-order surge and Nomoto dynamics synthesized herein.

\subsection{Nomoto Model Identification}
\label{ssec:nomoto-identification}

\subsubsection{MMG Standard Method and Identification Strategy}
\label{ssec:mmg-model}

The KVLCC2 (KRISO Very Large Crude Carrier 2) is a benchmark hull
form widely adopted in the ship maneuvering community for validating
mathematical models and control algorithms. Developed by the Korea
Research Institute of Ships and Ocean Engineering (KRISO), the vessel
represents a full-form, single-screw very large crude oil carrier
with a length between perpendiculars of $L_{pp}=320$~m, and has
served as one of the principal benchmark hulls in the SIMMAN
workshops~\cite{SIMMAN2008}, which established standardized captive-
and free-running maneuvering datasets used throughout the field. Its
full-form hull, characterized by a large yaw time constant and
sluggish low-speed maneuverability, represents a demanding test case
for evaluating whether a low-order model can adequately capture the
dynamics relevant to precision berthing control.

The MMG standard method~\cite{yasukawa2015} serves as the full
nonlinear validation plant for verifying the identified Nomoto-surge
integrated model. It captures the coupled surge, sway, and yaw
dynamics induced by the additively decomposed forces and moments
acting on the hull, propeller, and rudder:
\begin{equation}
\begin{aligned}
  (m+m_x)\dot u - (m+m_y)v_m r - x_G m r^2 &= X_H + X_R + X_P, \\
  (m+m_y)\dot v_m + (m+m_x)ur + x_G m \dot r &= Y_H + Y_R, \\
  (I_{zG}+x_G^2 m+J_z)\dot r + x_G m(\dot v_m+ur) &= N_H + N_R,
\end{aligned}
  \label{eq:mmg-3dof}
\end{equation}
where $u,v_m,r$ are the surge velocity, the sway velocity at
midship, and the yaw rate; $m$ is the ship mass, $x_G$ is the
longitudinal position of the center of gravity, $m_x$ and $m_y$ are
the added masses in the surge and sway directions, and $I_{zG}$ and
$J_z$ are the yaw moment of inertia about the center of gravity and
the added yaw moment of inertia, respectively. The right-hand-side
terms decompose the total force and moment on each axis by physical
origin: $X_H,Y_H,N_H$ are the hull hydrodynamic force and moment
components, $X_P$ is the propeller thrust, and $X_R,Y_R,N_R$ are the
rudder-induced force and moment components. The hydrodynamic
coefficients underlying these terms are calibrated specifically for
the KVLCC2 benchmark hull introduced above~\cite{yasukawa2015}. The hull
derivatives, added masses and rudder--hull interaction coefficients are
those of Tables~1--3 of~\cite{yasukawa2015}, with the full-scale rudder
span $H_R=15.80$~m, the rudder lift-gradient coefficient
$f_\alpha=2.747$, and the geometrical inflow angle to the propeller
$\beta_P=\beta-x'_P r'$ with $\beta=\tan^{-1}(-v_m/u)$ and $x'_P=-0.5$
(assumed, since $x'_P$ is not tabulated). The remaining settings follow
the SIMMAN benchmark conditions~\cite{SIMMAN2008}: the thrust-deduction
factor and the wake fraction in straight motion are taken from empirical
formulas ($t_P=0.255$, $w_{P0}=0.355$; $t_P=0.220$ in~\cite{yasukawa2015}),
the straight-motion resistance is calibrated to the SIMMAN
self-propulsion point ($n=1.453$~rps at $15.5$~kt), and the rudder rate
is limited to $2.34^\circ$/s ($1.76^\circ$/s was used in the full-scale
simulations of~\cite{yasukawa2015}). The
MMG model incorporates the complete set of hydrodynamic derivatives
and functions strictly as a high-fidelity white-box benchmark rather
than a controller internal model.

While full MMG hydrodynamic derivatives require impractical captive tests for operational autonomous vessels, low-order Nomoto parameters $(K,T)$ can be identified directly from sea-trial or simulation data. Among candidate identification techniques—including feature-based zigzag formulas, turning-circle steady-state fits, and full-time-series least-squares (LS) regression—the full-time-series LS method was selected for this study. By fitting the discretized Nomoto dynamics across the complete low-speed maneuvering time series rather than isolated scalar features, this approach maximizes data utilization, minimizes local measurement noise sensitivity, and yields a robust, reproducible parameter set $(K,T)$ for controller synthesis.

The first-order continuous Nomoto dynamics, $T\dot{r} + r = K\delta$, can be discretized with a forward-Euler approximation. Given the identification sampling interval ($\Delta t = 0.5~\mathrm{s}$) relative to the vessel time constant ($T \approx 5.5\text{--}7.3\times10^2~\mathrm{s}$), the model simplifies to the linear regression form:
\begin{equation}
    r(k) = a\,r(k-1) + b\,\delta(k), \qquad
    a \approx 1-\frac{\Delta t}{T}, \quad b \approx \frac{K\Delta t}{T}.
    \label{eq:nomoto1-euler}
\end{equation}
The $M-1$ consecutive discrete sample pairs extracted from the zigzag trial are compiled into the regressor matrix $\bm{\Phi}$ and the observation vector $\bm{y}$:
\begin{equation}
    \bm{\Phi} = \begin{bmatrix} r(0) & \delta(1) \\ r(1) & \delta(2) \\ \vdots & \vdots \\ r(M-2) & \delta(M-1) \end{bmatrix} \in \mathbb{R}^{(M-1)\times 2},
    \qquad
    \bm{y} = \begin{bmatrix} r(1) \\ r(2) \\ \vdots \\ r(M-1) \end{bmatrix} \in \mathbb{R}^{M-1}.
    \label{eq:ls-regressor}
\end{equation}
The unknown coefficient vector $\bm{\theta} = [a, \, b]^\top$ is estimated via ordinary least squares:
\begin{equation}
    \hat{\bm{\theta}} = \arg\min_{\bm{\theta}} \|\bm{y} - \bm{\Phi}\bm{\theta}\|_2^2 = (\bm{\Phi}^\top \bm{\Phi})^{-1} \bm{\Phi}^\top \bm{y}.
    \label{eq:ls-solution}
\end{equation}

To ensure numerical stability and prevent ill-conditioning, $\hat{\bm{\theta}}$ is computed using singular value decomposition (SVD) rather than explicitly forming the normal equations $\bm{\Phi}^\top \bm{\Phi}$. Finally, the continuous Nomoto parameters $(K_{\mathrm{LS}}, T_{\mathrm{LS}})$ are recovered from the estimated discrete coefficients $(\hat{a}, \hat{b})$:
\begin{equation}
    T_{\mathrm{LS}} = \frac{\Delta t}{1-\hat{a}}, \qquad
    K_{\mathrm{LS}} = \frac{\hat{b}}{1-\hat{a}}.
    \label{eq:ls-KT}
\end{equation}
Equation~\eqref{eq:nomoto1-euler} is a forward-Euler form that pairs $r(k)$ with the contemporaneous rudder angle $\delta(k)$, and Eq.~\eqref{eq:ls-KT} is the corresponding Euler recovery. Repeating the identification with the causal ZOH form $r(k)=a\,r(k-1)+b\,\delta(k-1)$, $a=e^{-\Delta t/T}$, $b=K(1-a)$, and the exact recovery $T=-\Delta t/\ln\hat a$ changes $K$ and $T$ by less than $0.7\%$ at every tested speed (both decrease, so $K/T$ is unchanged to within $0.03\%$), because $\Delta t/T<10^{-3}$.

The first-order Nomoto parameters $(K,T)$ were identified via
zigzag maneuvering tests conducted at three mean speeds
($5$, $4$, and $3$~kt) using a $10^\circ/10^\circ$ rudder amplitude,
sampled at $\Delta t = 0.5$~s. The rudder-angle and yaw-rate time
series from each test were regressed via the ordinary-least-squares
procedure, with the resulting coefficients converted to $(K,T)$ via
Eq.~\eqref{eq:ls-KT}; the identified values are summarized in
Table~\ref{tab:nomoto-KT}.

\begin{table}[h]
\centering
\caption{Identified first-order Nomoto parameters at each tested
zigzag speed ($10^\circ/10^\circ$ amplitude), via ordinary least
squares. $T'=TU/L_{pp}$
is the dimensionless time constant; $\delta$ in rad.}
\label{tab:nomoto-KT}
\begin{tabular}{crrr}
\toprule
Speed & $K$ [s$^{-1}$] & $T$ [s] & $T'$ \\
\midrule
5~kt & 0.01704 & 549.0 & 4.41 \\
4~kt & 0.01309 & 623.1 & 4.01 \\
3~kt & 0.00916 & 730.0 & 3.52 \\
\bottomrule
\end{tabular}
\end{table}

The $10^\circ/10^\circ$ zigzag is a standard maneuver that gives sufficient
excitation at the low berthing speeds, and the identified dimensionless time
constants ($T'=3.5$--$4.4$) lie within the range ($T'\sim1$--$10$) typical of
comparable hull forms reported in the literature.

Traditional MMG-type maneuvering models, formulated primarily for transit 
speeds, have structural limitations in the low-speed or near-zero-speed 
regime typical of berthing~\cite{ogawa1978mathematical,taniguchi2025maneuvering}. 
At low speeds, hydrodynamic behavior shifts from lift-dominated to 
cross-flow drag-dominated dynamics, and standard polynomial derivatives may 
diverge as ship speed approaches zero~\cite{taniguchi2025maneuvering}. 
This can cause systematic model--plant mismatch when a simplified nominal 
model approximates low-speed vessel behavior, consistent with the limited 
generalization of models identified from standard maneuvers to berthing 
conditions~\cite{miyauchi2024harbor}. Accordingly, the controller operating 
envelope is restricted to a final approach speed of $3$~kt, where the 
identified gray-box model remains valid. The terminal near-zero-speed phase 
is deferred to auxiliary devices such as tugboats or thrusters, consistent 
with the limited independent berthing capability of conventional 
propeller--rudder vessels~\cite{chen2025multitug}.

\subsubsection{Derivation of State Space Model with 1st Order Nomoto Model}
\label{sssec:1st-order-derivation}

Based on the first-order Nomoto dynamics, the continuous-time state-space representation is constructed as follows. Defining the heading--yaw-rate subset of the state vector 
$\bm{x}_N=[\psi,r]^\top$, where $\psi$ denotes the heading angle
and $r$ is the yaw rate, the state derivatives are obtained directly:
\begin{align*}
    \dot{x}_1 &= \dot{\psi} = r = x_2, \\
    \dot{x}_2 &= \dot{r} = -\frac{1}{T}r + \frac{K}{T}\delta = -\frac{1}{T} x_2 + \frac{K}{T}\delta.
\end{align*}
Unlike the second-order Nomoto model, an explicit $\dot{r}$ state is unnecessary because the dynamics are already first-order with respect to $r$.

To incorporate physical actuator limits directly within the control framework, state augmentation is applied by incorporating the rudder angle ($\delta$) as a state variable and the rudder rate ($\dot{\delta}$) as the control input. Expanding the state vector to $\bm{x}_N = [\psi, \, r, \, \delta]^\top$ yields the continuous-time state-space system:
\begin{equation}
    \dot{\bm{x}}_N = 
    \begin{bmatrix} 
        0 & 1 & 0 \\ 
        0 & -\dfrac{1}{T} & \dfrac{K}{T} \\ 
        0 & 0 & 0 
    \end{bmatrix} 
    \bm{x}_N + 
    \begin{bmatrix} 
        0 \\ 
        0 \\ 
        1 
    \end{bmatrix}\dot{\delta}.
    \label{eq:nomoto1-statespace}
\end{equation}
Noticeably, Eq.~\eqref{eq:nomoto1-statespace} constitutes the $(\psi, r, \delta)$ block of the integrated state matrices $(\bm{A}_c, \bm{B}_c)$ derived later in this section, once $\psi$ is converted into the heading error $e_\psi$ via the Frenet--Serret transformation introduced next.

The rationale for selecting $\dot{\delta}$ rather than $\delta$ as the primary control input stems from practical actuator specifications. In accordance with the SIMMAN 2008 benchmark for the KVLCC2 vessel, the steering rate is subject to a hard physical bound:
\begin{equation*}
    |\dot{\delta}| \le \dot{\delta}_{\text{max}} = 2.34^\circ/\mathrm{s}.
\end{equation*}
If $\delta$ were designated as the input, this rate limit would have to be enforced indirectly via inter-step rate-of-change constraints, $|\delta(k+1) - \delta(k)| \le \dot{\delta}_{\text{max}} T_s$, which couples decision variables across time steps in the quadratic programming (QP) formulation. Conversely, formulating the system with $\dot{\delta}$ as the input converts the steering rate limit into a simple, decoupled box constraint ($|\dot\delta|$ $\le \dot{\delta}_{\text{max}}$), significantly reducing QP matrix complexity, as detailed later in this section.

\subsection{Surge Modeling}
\label{sssec:surge-greybox}

\subsubsection{Surge Equation of Motion from the General MMG Equations}
As a ship approaches its berthing position, its speed gradually decreases,
allowing for the assumption that the lateral velocity ($v$) and
yaw rate ($r$) are negligibly small; consequently, their
product ($vr$) becomes infinitesimal. Under this assumption, only the
longitudinal acceleration term $(m+m_x)\dot{u}$ remains significant,
and the general surge equation reduces to
\begin{equation*}
    (m+m_x)\dot{u} = X_H + X_P + X_R.
\end{equation*}
The primary objective of modeling the surge motion is to characterize
the longitudinal acceleration capacity; incorporating lateral
coupling terms would increase modeling complexity and compromise the
stability of parameter identification, a simplification further
justified by treating the $vr$ term as part of nonlinear ship
resistance or of the unclassified lumped disturbance.

$X_H$ denotes the longitudinal hydrodynamic force acting on the hull,
primarily composed of the static resistance ($R_0$, or $X_{uu}u^2$)
together with higher-order hydrodynamic derivatives such as
$X_{vv}$, $X_{vr}$, and $X_{rr}$, which account for the added
resistance induced by drifting and turning motion. $X_R$ represents
the longitudinal drag force generated by the rudder: as the rudder
deflects to initiate a change in heading, the normal force $F_N$
acting on the rudder surface has a longitudinal component
($F_N\sin\delta$) that opposes the surge motion, known as induced
drag, and is conventionally written as $X_R = -(1-t_R)F_N\sin\delta$,
where $t_R$ is the steering resistance deduction coefficient
accounting for hull-rudder interaction.

\subsubsection{Proposed gray-box surge dynamics}
As established above, the surge channel of the MMG standard method decomposes into
\begin{equation*}
(m+m_x)\dot{u} = X_H(u,v,r)+X_P(u,n)+X_R(u,v,r,\delta)
\end{equation*}
Recapping this decomposition here: $X_H$ (hull), $X_P$ (propeller),
and $X_R$ (rudder) are each, in the full MMG formulation, expanded
into polynomial hydrodynamic-derivative terms whose coefficients
require the captive-model testing described above. The gray-box surge
model developed in this section retains only the physical structure
of this decomposition while identifying its coefficients from the
low-speed maneuvering tests.

Identifying the full governing model requires a large set of hydrodynamic derivatives, involving complex nonlinear dependencies on sway velocity ($v$), yaw rate ($r$), and rudder angle ($\delta$). To simplify this process, three assumptions are introduced:
\begin{itemize}
  \item \textbf{Rudder force.} The rudder force in the surge dynamics is neglected ($X_R \approx 0$). Under steady forward motion with small rudder angles during slow deceleration, the primary role of the rudder is to generate sway force and yaw moment; its surge contribution, $-(1-t_R)F_N\sin\delta$, remains a secondary effect.

  \item \textbf{Hull resistance.} Lateral coupling forces are integrated into the total hull resistance, where $X_H$ is typically expressed as
  \begin{equation*}
    X_H = X_{uu} u|u| + X_{vv}v^2 + X_{rr}r^2 + \cdots.
  \end{equation*}
  In the forward deceleration region, where $v\approx 0$ and $r \approx 0$, the $X_{uu} u|u|$ term becomes dominant. These effects are therefore consolidated into a single resistance term.

  \item \textbf{Propeller thrust.} Since the thrust deduction factor $t_p$ and the thrust coefficient $K_T(J)$ are unknown, the propeller thrust is modeled with a lumped parameter $\alpha_n$:
  \begin{equation*}
    X_p = (1-t_p)K_T(J)\rho n^2 D_p^4 \simeq \alpha_n n|n|.
  \end{equation*}
\end{itemize}

Based on these assumptions, the finalized gray-box model for the surge dynamics is proposed as follows:
\begin{equation}
(m+m_x)\,\dot u = \alpha_n n|n| - d_{11}u - d_{22}u^2,
\label{eq:surgedynamicsmodel}
\end{equation}
where $\alpha_n$ is the lumped thrust coefficient, and $n|n|$ models directional propulsion. The term $d_{11} \approx \rho S_w C_T u_0$ represents linear viscous drag (frictional resistance, $R_F \propto u$), linearized at speed $u_0$ to dominate at low speeds. Conversely, $d_{22} = \frac{1}{2}\rho S_w C_T$ accounts for second-order pressure drag (form and wave-making resistance, $R_w \propto u^2$), which dominates in high-speed regimes due to pressure differentials.

\begin{figure}[t]
  \centering
  \includegraphics[width=.95\linewidth]{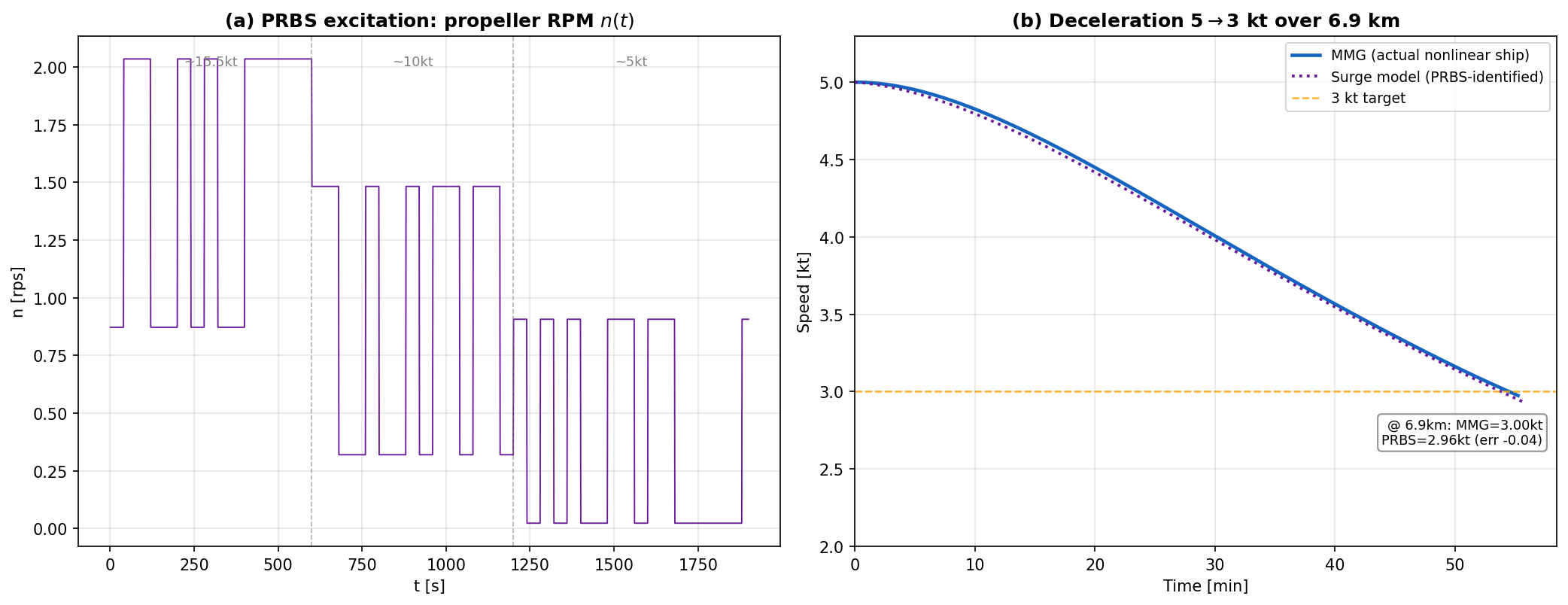}
  \caption{Pseudo-random binary sequence excitation and its validation on the deceleration maneuver.
    (a) Commanded propeller RPM $n(t)$ under the three-level PRBS
    protocol (mean levels $\sim\!15.5$, $10$, $5$\,kt, PRBS switching
    every $40$\,s); (b) resulting deceleration from 5\,kt to 3\,kt over
    $6.9$\,km: the actual nonlinear MMG ship (solid) versus the
    PRBS-identified linear surge model (dotted) driven by the
    identical RPM profile.}
  \label{fig:prbs-ab}
\end{figure}

To overcome the ill-conditioning from $n$--$u$ multicollinearity in standard maneuvering tests, the surge parameters $\{\alpha_n, d_{11}, d_{22}\}$ are identified via a multi-level pseudo-random binary sequence (PRBS) experiment. The vessel is operated at three mean speeds ($1.00$, $0.62$, and $0.32\,n_\text{sp}$, corresponding to $15.5$, $10$, and $5$~kt), with commanded RPM perturbed by a PRBS signal ($\pm0.40\,n_\text{sp}$, switching every $40$~s; Figure~\ref{fig:prbs-ab}a). This decoupling of $n|n|$ from $u$ drastically improves the condition number of $\bm{\Phi}^\top\bm{\Phi}$ relative to the ramp baseline. The coefficients are subsequently recovered via ridge-regularized least squares ($\hat{\bm{\theta}} = (\bm{\Phi}^\top\bm{\Phi} + \mu \bm{I})^{-1}\bm{\Phi}^\top \bm{y}$, where $\bm{y} = (m+m_x)\dot{u}$ and $\mu = 1$), with $d_{11}$ and $d_{22}$ lower-bounded by their physically expected orders of magnitude to enforce non-negative resistance.

The practical validity of this identification is confirmed via a deceleration simulation using the actual MMG ship's RPM profile (Figure~\ref{fig:prbs-ab}b). At the $6.9$\,km waypoint, the PRBS-identified model achieves $2.96$\,kt against the MMG's $3.00$\,kt ($-0.04$\,kt, $1.3\%$ error), confirming the model's fidelity for deceleration-profile design. Because the lowest identification speed is $5$~kt, applying the surge model in the $3$--$5$~kt berthing regime is a mild extrapolation; the deceleration record of Figure~\ref{fig:prbs-ab}b, which ends at $3$~kt, partly covers this range.

\subsubsection{Linearization and Derivation of State Space Model}

Let us linearize Eq.~\eqref{eq:surgedynamicsmodel} about the operating point $(u_0, n_0)$. The steady-state condition $\alpha_n n_0|n_0| = d_{11}u_0 + d_{22}u_0^2$
gives:
\begin{equation}
  (m + m_x)\,\Delta\dot u
  = \underbrace{2\alpha_n |n_0|}_{\partial X_P/\partial n\big|_{n=n_0}}\,\Delta n
  - \underbrace{(d_{11} + 2d_{22}u_0)}_{\partial R/\partial u\big|_{u=u_0}}\,\Delta u.
  \label{eq:surge_linearised}
\end{equation}
Defining the speed time constant $(T_u)$ and surge speed gain $(K_u)$:
\begin{align}
  T_u(u_0) &= \frac{m + m_x}{d_{11} + 2d_{22}u_0},
  \label{eq:Tu} \\
  K_u(u_0, n_0) &= \frac{2\alpha_n |n_0|}{d_{11} + 2d_{22}u_0},
  \label{eq:Ku}
\end{align}
the linearized surge model is the first-order system:
\begin{equation}
  T_u\,\Delta\dot u = -\Delta u + K_u\,\Delta n,
  \label{eq:surge_1st_order}
\end{equation}
or equivalently in state-space form, written consistently in the increments $\Delta u=u-u_0$ and $\Delta n=n-n_0$:
\begin{equation}
  \Delta\dot u = -\frac{1}{T_u}\,\Delta u + \frac{K_u}{T_u}\,\Delta n.
  \label{eq:surge_ss}
\end{equation}

Equation~\eqref{eq:surge_ss} expresses the isolated surge-error dynamics in standard first-order linear state-space form. Defining the scalar state $u_\text{err}:=\Delta u$ and scalar input $\Delta n$ yields
\begin{equation}
\dot u_\text{err} = A_u\,u_\text{err} + B_u\,\Delta n,
\qquad
A_u = -\frac{1}{T_u}, \qquad B_u = \frac{K_u}{T_u},
\label{eq:surge_ss_final}
\end{equation}
where the operating point $(u_0,n_0)$ is the current measured speed and propeller speed: the model is relinearized at every sampling instant, and when the absolute speed $u$ is used as a state in Section~\ref{ssec:integrated-5state}, the operating-point constant reappears as the affine term $d_{c,u}=u_0/T_u$ (Eq.~\eqref{eq:d-u-forcing}). This formulation represents the surge counterpart to the yaw-dynamics state-space model. Subsequently, both subsystems are integrated into a unified five-state model in the following subsection.

\subsection{Kinematic Error Dynamics for Arbitrary Paths}
\label{ssec:frenet}
\subsubsection{Frenet--Serret Frame in NED Ship Dynamics}
In the North-East-Down (NED) frame, the ship's horizontal kinematics are expressed as
\begin{equation}
  \dot{\bm{p}} = u\begin{bmatrix}\cos\psi\\\sin\psi\end{bmatrix}
              + v\begin{bmatrix}-\sin\psi\\\cos\psi\end{bmatrix},
  \label{eq:kinematics_global}
\end{equation}
which are ill-suited as state variables for linear MPC: the trigonometric coupling among $u$, $v$, and $\psi$ prevents accurate linearization over sustained maneuvers, while penalizing deviation from a fixed coordinate $(x_r,y_r)$ yields a time-varying reference trajectory. Formulating the kinematics in the Frenet--Serret frame resolves both limitations.

Consider a smooth reference path $\mathcal P$ parameterized by arc length $s$, characterized by position $\bm{p}_r(s)$, tangent heading $\psi_r(s)$, and signed curvature $\kappa(s) = d\psi_r/ds$. The unit tangent and normal vectors are defined as
\begin{equation}
  \bm{t}(s) = \begin{bmatrix}\cos\psi_r\\\sin\psi_r\end{bmatrix}, \qquad
  \bm{n}(s) = \begin{bmatrix}-\sin\psi_r\\\cos\psi_r\end{bmatrix},
  \label{eq:TN_def}
\end{equation}
satisfying the Frenet--Serret identities $d\bm{t}/ds = \kappa\bm{n}$ and $d\bm{n}/ds = -\kappa\bm{t}$. Defining the orthogonal projection of the ship's position onto $\mathcal P$ as $s^*(t) = \arg\min_s \lVert\bm{p}(t) - \bm{p}_r(s)\rVert$, the corresponding cross-track error $e_y(t)$ and heading error $e_\psi(t)$ are formulated as
\begin{align}
  e_y(t) &= \bigl[\bm{p}(t) - \bm{p}_r(s^*)\bigr] \cdot \bm{n}(s^*), \label{eq:ey_def}\\
  e_\psi(t) &= \psi(t) - \psi_r\!\bigl(s^*(t)\bigr). \label{eq:error_def}
\end{align}
The sign conventions adopted in this formulation are as follows:
\begin{itemize}[noitemsep]
  \item $e_y > 0$ indicates that the ship is located to the starboard (right) of the path, whereas $e_y < 0$ denotes a port offset.
  \item $e_\psi > 0$ signifies a starboard heading deviation relative to the path tangent, requiring a port rudder correction ($\delta < 0$).
  \item $\kappa > 0$ corresponds to a path curving to starboard.
\end{itemize}

By definition of the orthogonal projection $s^*$, the position error vector $\bm{e}_p:= \bm{p} - \bm{p}_r(s^*)$ is orthogonal to the tangent vector $\bm{t}(s^*)$, such that $\bm{e}_p \cdot \bm{t} = 0$. Differentiating this orthogonality condition with respect to time using $\dot{\bm{p}}_r = \bm{t}\dot s^*$, $\dot{\bm{t}} = \kappa\bm{n}\dot s^*$, and $\dot{\bm{p}} \cdot \bm{t} = u\cos e_\psi - v\sin e_\psi$ yields
\begin{equation}
  (u\cos e_\psi - v\sin e_\psi) - \dot s^* + \kappa e_y\dot s^* = 0 
  \;\Longrightarrow\; 
  \dot s^* = \frac{u\cos e_\psi - v\sin e_\psi}{1 - \kappa e_y}.
  \label{eq:s_dot_final}
\end{equation}
Because $\bm{e}_p = e_y\bm{n}$ and $\bm{t} \cdot \bm{n} = 0$, differentiating Eq.~\eqref{eq:ey_def} yields $\dot e_y = \dot{\bm{p}} \cdot \bm{n}$, where the term $\bm{e}_p \cdot \dot{\bm{n}}$ vanishes via orthogonality:
\begin{equation}
  \dot e_y = u\sin e_\psi + v\cos e_\psi.
  \label{eq:error_dyn_y}
\end{equation}
Finally, differentiating Eq.~\eqref{eq:error_def} with $\dot\psi_r = \kappa\dot s^*$ gives the heading error dynamics:
\begin{equation}
  \dot e_\psi = r - \kappa\dot s^*.
  \label{eq:error_dyn_psi}
\end{equation}

\subsubsection{Linearization and State Equations}
Under three assumptions, the nonlinear error dynamics of
Eqs.~\eqref{eq:error_dyn_y} and~\eqref{eq:error_dyn_psi} reduce to a linear
system. First, the sway velocity is assumed negligible
($v\approx0$), which holds when the drift angle of the vessel remains
small. Second, the heading error is assumed small
($|e_\psi|\ll1$~rad), so that $\sin e_\psi\approx e_\psi$ and
$\cos e_\psi\approx1$. Third, the path curvature is assumed gentle
relative to the cross-track offset ($|\kappa e_y|\ll1$), so that
$1/(1-\kappa e_y)\approx1$ and the coupling term
$\kappa\,\dot s^{*}e_y$ can be neglected. With the path-progress rate
approximated by the forward speed, $\dot s^{*}\approx u\approx u_0$,
the error dynamics become
\begin{align}
  \dot e_y &\approx u_0\,e_\psi,
  \label{eq:ey_dot}\\
  \dot e_\psi &\approx r - \kappa\,u_0.
  \label{eq:epsi_dot}
\end{align}

\begin{remark}[Physical interpretation]
  Equation~\eqref{eq:ey_dot}: a bow-to-starboard heading error ($e_\psi > 0$) sweeps
  the ship toward the starboard side of the path at rate $u_0 e_\psi$,
  increasing $e_y$.
  Equation~\eqref{eq:epsi_dot}: the yaw rate $r$ (positive = starboard, driven by
  $\delta > 0$) grows $e_\psi$; the path's own clockwise curvature
  $\kappa u_0$ naturally reduces $e_\psi$ on a right-turning route.
\end{remark}
Combining Eqs.~\eqref{eq:ey_dot} and~\eqref{eq:epsi_dot} yields
\begin{equation}
  \dot{\bm{x}}_e
  = \begin{bmatrix}\dot e_y \\ \dot e_\psi\end{bmatrix}
  = \underbrace{\begin{bmatrix}0 & u_0 \\ 0 & 0\end{bmatrix}}_{\bm{A}_e}
    \begin{bmatrix}e_y \\ e_\psi\end{bmatrix}
  + \underbrace{\begin{bmatrix}0 \\ 1\end{bmatrix}}_{\bm{B}_{e,r}} r
  + \underbrace{\begin{bmatrix}0 \\ -\kappa u_0\end{bmatrix}}_{\bm{d}_e},
  \label{eq:path_error_ss}
\end{equation}
where $\bm{d}_e$ is the curvature-induced exogenous term. On a
starboard-turning path ($\kappa>0$), the path tangent rotates
clockwise, driving $\dot e_\psi$ negative unless the vessel turns at
the matching rate $r=\kappa u_0$; on straight segments ($\kappa=0$),
this term vanishes, $\bm{d}_e=\bm{0}$.

\subsection{Discrete-Time Normalized State-Space Model}
  \label{ssec:discrete-normalized-model}
    \subsubsection{Integrated 5-State Linear System}
    \label{ssec:integrated-5state}
    
    Combining all sub-systems (first-order Nomoto model, the surge equation, and Frenet--Serret error kinematics), the full state vector is:

    \begin{equation}
      \bm{x} = \begin{bmatrix} e_y \\ e_\psi \\ r \\ \delta \\ u \end{bmatrix},
      \qquad
      \bm{u}_c = \begin{bmatrix} \dot\delta \\ \Delta n \end{bmatrix},
      \label{eq:state-input-def}
    \end{equation}
    where $e_y$ [m] denotes cross-track error, $e_\psi$ [rad] heading error,
    $r$ [rad/s] yaw rate, $\delta$ [rad] rudder angle, $u$ [m/s] surge speed, $\dot\delta$ [rad/s] rudder rate, and $\Delta n$ [rps] propeller RPM increment.
    The state and input vectors $\bm{x}$, $\bm{u}_c$
    of Eq.~\eqref{eq:state-input-def} yield the continuous-time linear
    state-space model with the system state matrix $\bm{A}_c \in \mathbb{R}^{5 \times 5}$, input matrix $\bm{B}_c \in \mathbb{R}^{5 \times 2}$ and the feedforward vector $\bm{d}_c$ as follows:
    \begin{equation}
      \dot{\bm{x}} = \bm{A}_c\,\bm{x} + \bm{B}_c\,\bm{u}_c + \bm{d}_c,
      \label{eq:full_ss}
    \end{equation}
    \begin{equation}
  \bm{A}_c =
  \begin{bmatrix}
    0 & u_0 & 0 & 0 & 0 \\
    0 & 0 & 1 & 0 & 0 \\
    0 & 0 & -\tfrac{1}{T} & \tfrac{K}{T} & 0 \\
    0 & 0 & 0 & 0 & 0 \\
    0 & 0 & 0 & 0 & -\tfrac{1}{T_u}
  \end{bmatrix},
  \quad
  \bm{B}_c =
  \begin{bmatrix}
    0 & 0 \\
    0 & 0 \\
    0 & 0 \\
    1 & 0 \\
    0 & \tfrac{K_u}{T_u}
  \end{bmatrix},
  \quad
  \bm{d}_c =
  \begin{bmatrix}
    0 \\ -c_\kappa\kappa u_0 \\ 0 \\ 0 \\ \tfrac{u_0}{T_u}
  \end{bmatrix}.
  \label{eq:Ac_Bc_dc}
\end{equation}

The feedforward vector $\bm{d}_c$ depends on the current path curvature $\kappa(s)$, which is known from the pre-planned reference trajectory. The scalar curvature-gain multiplier $c_\kappa$ rescales the curvature forcing derived from the nominal model; $c_\kappa=1$ is the nominal value, and $c_\kappa$ is treated as a tuning parameter in Section~\ref{sec:results}. For brevity, $c_\kappa$ is not written in the derivations below, where $\kappa$ stands for $c_\kappa\kappa$. On straight segments, $\kappa = 0$ and only the surge entry $u_0/T_u$ of $\bm{d}_c$ remains (Eq.~\eqref{eq:d-u-forcing}). The implemented controller solves, at every step, a QP with box constraints on the inputs only: the rudder rate ($-2.34^\circ/\text{s} \le \dot{\delta} \le 2.34^\circ/\text{s}$) and the propeller-speed increment $\Delta n$. The QP is solved with OSQP (absolute and relative tolerances $10^{-7}$, at most $2\times10^4$ iterations, warm start). The rudder angle limit ($|\delta| \le 35^\circ$) is not a QP constraint; it is applied as saturation when the rate command is integrated, and the final command (QP first input plus ancillary correction) is clipped to the physical limits.
    
    Using the rudder angle directly as a control input ($\bm{u}_c = [\delta, \Delta n]^T$) would introduce cross-step coupling via the inter-step difference $\delta(k) - \delta(k-1)$ to enforce actuator rate limits, thereby complicating the standard QP constraint structure. Reformulating $\delta$ as an augmented state with the rudder rate $\dot{\delta}$ as the control input ($\bm{u}_c = [\dot{\delta}, \Delta n]^T$) resolves this by turning the rate limit into an independent, decoupled box constraint on the decision variables. Although this formulation retains the standard QP form without additional difference matrices, explicitly embedding $\delta$ in the state vector $\bm{x} = [e_y, e_\psi, r, \delta, u]^T$ introduces the state-transition coupling $A_{d,r\delta}$, through which the rudder angle drives the yaw rate over one sampling interval (Section~\ref{ssec:zoh}), and the cross-term $H_{m,e_y\dot\delta}$, through which the rudder rate drives the predicted cross-track error (Section~\ref{sec:mpc-formulation}). Together they give rise to the structural limitation detailed below.
    
   The surge speed $u_0$ denotes the current operating point and is updated at each sampling instant. Within one optimization, however, $u_0$ and the model are held fixed over the whole prediction horizon, so the prediction model is a quasi-LPV (gain-scheduled) approximation. During deceleration the actual speed decreases along the horizon, which is a source of prediction error, largest late in the horizon, that the speed-equilibrium analysis of Eq.~\eqref{eq:u-identity} does not capture. The yaw dynamics are represented by the first-order Nomoto model with gain $K$ and time constant $T$, while the surge dynamics are described by a first-order model with gain $K_u$ and time constant $T_u$. The continuous-time state-space model in Eq.~\eqref{eq:full_ss} therefore defines the nominal model underlying the subsequent MPC formulation, including the coupling between rudder angle, yaw rate, heading error, and cross-track error.

The curvature-dependent forcing term follows directly from the Frenet-frame kinematics,
\begin{equation}
\dot e_\psi
=
\underbrace{r}_{\dot\psi_{\rm ship}}
-
\underbrace{\kappa u_0}_{\dot\psi_{\rm path}},
\label{eq:frenet-kinematics}
\end{equation}
giving the curvature-driven entries of $\bm{d}_c$,
\begin{equation}
\bm{d}_c=
\begin{bmatrix}
0 & -\kappa u_0 & 0 & 0 & (\cdot)
\end{bmatrix}^{T}.
\label{eq:d-vector}
\end{equation}
Here, $\kappa u_0$ represents the rotation rate of the reference-path tangent and is an exogenous, path-driven term rather than a vessel-dynamic state or direct control effect. In the linearized model adopted here, path curvature therefore enters only through the affine forcing vector $\bm{d}_c$, while $\bm{A}_c$ and $\bm{B}_c$ describe the vessel dynamics.

This separation is preserved throughout the discretization and normalization processes (from $\bm{d}_c$ to its discretized form $\bm{d}_d$ and normalized form $\bar{\bm{d}}_d$), allowing the curvature dependence to be isolated within the prediction matrix $\bm{D}_m$. Consequently, the subsequent analysis can distinguish the vessel-dependent state-transition structure, including the coupling terms between $r$ and $\delta$ in $\bm{A}_d$, from the curvature-dependent feedforward contribution $\bm{U}_{D_m}$.

A second affine term is introduced in the surge row of $\bm{d}_c$ to maintain physical consistency. Without forcing ($d_{c,u}=0$), the continuous system matrix component $A_{c,uu} = -1/T_u$ falsely implies that the surge speed decays to zero in the absence of propeller increments ($\Delta n = 0$). To reflect the constant equilibrium speed under steady RPM, the state equation is relinearized at each sampling instant about the current measured speed $u_0:= u_{\text{actual}}$, yielding the affine term:
\begin{equation}
  d_{c,u} = \frac{u_0}{T_u},
  \label{eq:d-u-forcing}
\end{equation}
such that $\dot{u} = (-u + u_0 + K_u \Delta n)/T_u$. This guarantees $\dot{u}=0$ at $(u_0, \Delta n=0)$, allowing the absolute surge speed $u$ to be directly employed as a state variable throughout this study.

\subsubsection{ZOH Discretization}
\label{ssec:zoh}
To implement the MPC formulation, the continuous-time linear model $(\bm{A}_c, \bm{B}_c, \bm{d}_c)$ must be discretized under a zero-order hold (ZOH) assumption over the sampling interval $T_s$. Since $\bm{A}_c$ contains zero eigenvalues corresponding to the non-decaying states $(e_y, e_\psi, \delta)$, it is singular, precluding the standard matrix-inversion formula $\bm{A}_c^{-1}(e^{\bm{A}_c T_s} - \bm{I})$. Following the augmented-matrix method~\cite{vanloan1978computing}, we construct the block matrix:
\begin{equation}
  \bm{M} = \begin{bmatrix} \bm{A}_c & \bm{B}_c & \bm{d}_c \\ 0 & 0 & 0 \\ 0 & 0 & 0 \end{bmatrix}, \qquad
  \exp(\bm{M} T_s) = \begin{bmatrix} \bm{A}_d & \bm{B}_d & \bm{d}_d \\ 0 & \bm{I} & 0 \\ 0 & 0 & 1 \end{bmatrix},
  \label{eq:Ad-Bd-dd-def}
\end{equation}
which evaluates $\bm{A}_d$, $\bm{B}_d$, and the discrete forcing vector $\bm{d}_d$ simultaneously. Defining the decay factors $\lambda = e^{-T_s/T}$ and $\gamma = e^{-T_s/T_u}$, exact closed-form expressions for $\bm{A}_d$ and $\bm{B}_d$ are obtained. Since the operating regime yields $\varepsilon = T_s/T \ll 1$ ($T_s = 5$\,s vs. $T \approx 549$\,s), expanding these exact matrices to leading non-zero order yields the small-$T_s$ approximations:
\begin{equation}
  \bm{A}_d \approx \left[\begin{array}{cccc|c}
    1 & u_0 T_s & \dfrac{u_0 T_s^2}{2} & \dfrac{u_0 K T_s^3}{6 T} & 0 \\[6pt]
    0 & 1 & T_s & \dfrac{K T_s^2}{2 T} & 0 \\[6pt]
    0 & 0 & 1 - \dfrac{T_s}{T} & \dfrac{K T_s}{T} & 0 \\[4pt]
    0 & 0 & 0 & 1 & 0 \\ \hline
    0 & 0 & 0 & 0 & 1 - \dfrac{T_s}{T_u}
  \end{array}\right], \qquad
  \bm{B}_d \approx \left[\begin{array}{c|c}
    \dfrac{K u_0 T_s^4}{24 T} & 0 \\[6pt]
    \dfrac{K T_s^3}{6 T} & 0 \\[6pt]
    \dfrac{K T_s^2}{2 T} & 0 \\[4pt]
    T_s & 0 \\ \hline
    0 & \dfrac{K_u T_s}{T_u}
  \end{array}\right].
  \label{eq:Ad-Bd-approx}
\end{equation}
The high-order dependence on $T_s$ in the $e_y$ row—specifically $O(T_s^3)$ for $A_{d,e_y\,\delta}$ and $O(T_s^4)$ for $B_{d,e_y\,\dot\delta}$—algebraically reflects the relative degree of 4 associated with the integrator chain from rudder rate $\dot{\delta}$ to cross-track error $e_y$ (via rudder angle $\delta$, yaw rate $r$, and heading error $e_\psi$), where control actions undergo four successive integrations before directly influencing the cross-track position.

Similarly, integrating the continuous forcing vector $\bm{d}_c = [0, -\kappa u_0, 0, 0, u_0/T_u]^T$ through the state-transition kernel over $[0, T_s]$ yields the exact discrete forcing vector:
\begin{equation}
  \bm{d}_d = \int_0^{T_s} e^{\bm{A}_c \tau} \bm{d}_c \, d\tau = 
  \begin{bmatrix}
    -\kappa u_0^2 T_s^2 / 2 \\[2pt]
    -\kappa u_0 T_s \\[2pt]
    0 \\[2pt]
    0 \\[2pt]
    u_0 (1 - \gamma)
  \end{bmatrix}.
  \label{eq:dd-vector}
\end{equation}
Note that $d_{d,e_y}$ depends quadratically on the forward speed ($u_0^2$), since $u_0$ enters both the heading disturbance $d_{c,e_\psi}=-\kappa u_0$ and the kinematic coupling from the heading error $e_\psi$ to the cross-track error $e_y$. In the surge channel, by contrast, the forcing $d_{d,u}=u_0(1-\gamma)\approx u_0T_s/T_u$ is linear in $u_0$, and its accumulation over the prediction horizon approaches $u_0$, which enforces the speed equilibrium under steady propeller RPM.

\subsubsection{Normalization}
\label{ssec:normalization}
The state variables and control inputs span vastly different physical units and numerical scales ($e_y \sim 10^1\,\text{m}$ vs. $e_\psi \sim 10^{-2}\,\text{rad}$). Direct inclusion of these raw quantities into the quadratic cost function $J$ causes $e_y$ to dominate the optimization, rendering the weighting matrices $\bm{Q}$ and $\bm{R}$ effectively meaningless as design parameters. To remove this unit dependence, all variables entering the QP are rescaled by their expected maximum excursions via diagonal scaling matrices $\bm{S}_x = \mathrm{diag}(1/E_{y,sc}, 1/E_{\psi,sc}, 1/R_{sc}, 1/D_{sc}, 1/U_{sc})$ and $\bm{S}_u$. The system is formulated entirely in normalized dimensionless coordinates:
\begin{equation}
  \bm{x}_s = \bm{S}_x \bm{x}, \qquad \bm{u}_s = \bm{S}_u \bm{u}_c,
  \label{eq:normalized-coords}
\end{equation}
ensuring that state and input deviations are of order unity near their operational limits. All prediction matrices, cost structures, and MPC gains are derived in this normalized frame, with physical control actions recovered via $\bm{S}_x^{-1}$ and $\bm{S}_u^{-1}$ only at execution; these inverse scalings are written $\bm{S}_i\triangleq\bm{S}_x^{-1}$ and $\bm{U}_i\triangleq\bm{S}_u^{-1}$ below.

Under this coordinate transformation, the continuous forcing vector $\bm{d}_c$ and its discrete ZOH counterpart $\bm{d}_d$ propagate into the normalized QP vector $\bar{\bm{d}}_d = \bm{S}_x \bm{d}_d = [-\kappa u_0^2 T_s^2 / (2 E_{y,sc}), \, -\kappa u_0 T_s / E_{\psi,sc}, \, 0, \, 0, \, u_0(1-\gamma)/U_{sc}]^T$. Crucially, because the scale factor $E_{\psi,sc}$ appears in the denominator of $\bar{d}_{d,e_\psi}$, tightening $E_{\psi,sc}$ directly inflates the normalized curvature forcing. Since $\bar{\bm{d}}_d$ scales linearly into the feedforward prediction matrix $\bm{D}_m$, reducing $E_{\psi,sc}$ amplifies the anticipatory steering input $\bm{U}_{D_m}$ in a manner functionally equivalent to increasing an explicit curvature gain (e.g., $c_\kappa$). Thus, state normalization acts not merely as numerical conditioning, but as an implicit, highly sensitive tuning mechanism for path-curvature feedforward aggression.

\subsection{MPC Formulation with Curvature Feedforward}
\label{sec:mpc-formulation}

Following the discrete-time and normalized models established in Section~\ref{ssec:discrete-normalized-model}, the finite-horizon state trajectory is obtained by unrolling $\bm{x}_s(k+1)=\bar{\bm{A}}_d\bm{x}_s(k)+\bar{\bm{B}}_d\bm{u}_s(k)+\bar{\bm{d}}_d$ from the initial state $\bm{x}_s(0)=\bm{x}_0$. Stacking the predicted states $\bm{X} = [\bm{x}_s(1)^T, \dots, \bm{x}_s(N_p)^T]^T \in \mathbb R^{N_pn_x}$ over the prediction horizon $N_p$ yields the compact prediction equation:
\begin{equation}
\bm{X}=\bm{G}_m\bm{x}_0+\bm{H}_m\bm{U}+\bm{D}_m,
\qquad
\bm{X}\in\mathbb R^{N_pn_x},\quad
\bm{U}\in\mathbb R^{N_cn_u},
\label{eq:prediction-equation}
\end{equation}
where $\bm{G}_m$, $\bm{H}_m$, and $\bm{D}_m$ isolate the explicit contributions of the current state, the planned control sequence $\bm{U}$, and the curvature-induced forcing vector $\bar{\bm{d}}_d$, respectively. This structural decomposition provides the foundation for separating the optimal control law into feedback, feedforward, and reference-tracking gains.

The free response matrix $\bm{G}_m \in \mathbb R^{N_pn_x\times n_x}$, describing the unforced propagation of $\bm{x}_0$ with $\bar{\bm{A}}_d = \bm{S}_x \bm{A}_d \bm{S}_i$, is defined as:
\begin{equation}
\bm{G}_m = \begin{bmatrix} \bar{\bm{A}}_d \\ \bar{\bm{A}}_d^2 \\ \vdots \\ \bar{\bm{A}}_d^{N_p} \end{bmatrix}.
\end{equation}

For $\bm{x}_0=\bm{0}$ and $\bar{\bm{d}}_d=\bm{0}$, the input-to-state impulse response matrix $\bm{H}_m \in \mathbb R^{N_pn_x\times N_cn_u}$ maps the control sequence over the control horizon $N_c \leq N_p$. Holding the terminal control input constant for $k \geq N_c$ yields the blocked prediction matrix:
\begin{equation}
\bm{H}_m=
\begin{bmatrix}
\bar{\bm{B}}_d & 0 & \cdots & 0 \\
\bar{\bm{A}}_d\bar{\bm{B}}_d & \bar{\bm{B}}_d & \cdots & 0 \\
\vdots & & \ddots & \vdots \\
\bar{\bm{A}}_d^{N_p-1}\bar{\bm{B}}_d & \cdots & \cdots & \displaystyle\sum_{j=0}^{N_p-N_c}\bar{\bm{A}}_d^j\bar{\bm{B}}_d
\end{bmatrix}.
\end{equation}
This blocking strategy curtails the optimization search space while preserving the full dynamic horizon.

Under $\bm{x}_0=\bm{0}$ and $\bm{U}=\bm{0}$, the constant curvature forcing $\bar{\bm{d}}_d$ accumulates over time as $\bm{D}_{m,k} = \sum_{j=0}^{k}\bar{\bm{A}}_d^{k-j}\bar{\bm{d}}_d$, or equivalently:
\begin{equation}
\bm{D}_m=\bm{M}_{d_d}\bar{\bm{d}}_d,
\qquad
\bm{M}_{d_d}=
\begin{bmatrix}
\bm{I} \\
\bm{I}+\bar{\bm{A}}_d \\
\bm{I}+\bar{\bm{A}}_d+\bar{\bm{A}}_d^2 \\
\vdots \\
\displaystyle\sum_{j=0}^{N_p-1}\bar{\bm{A}}_d^j
\end{bmatrix}.
\end{equation}
Assuming piecewise-constant path curvature over the horizon consistent with the ZOH parameterization, $\bm{D}_m$ represents the integrated path-curvature disturbance.

Because $\bar{\bm{d}}_d=[\bar{d}_{d,e_y},\bar{d}_{d,e_\psi},0,0,\bar{d}_{d,u}]^T$, curvature impacts propagate through the $e_y$, $e_\psi$, and $u$ channels. Given the near-identity structure of $\bar{\bm{A}}_d$, the lateral-directional accumulation over $k = 0, \dots, N_p-1$ follows:
\begin{align}
D_{m,k,e_\psi} &\approx (k+1)\bar{d}_{d,e_\psi} = -(k+1)\frac{\kappa u_0T_s}{E_{\psi,sc}}, \\
D_{m,k,e_y} &\approx \frac{(k+1)(k+2)}{2} \bar A_{d,e_y\,e_\psi}\bar{d}_{d,e_\psi},
\end{align}
demonstrating linear and quadratic horizon growth for heading and cross-track errors, respectively, while $D_{m,k,r} = D_{m,k,\delta} = 0$.

In the surge channel, the sub-unity pole $\bar A_{d,uu} = \gamma < 1$ induces a geometric series accumulation:
\begin{equation}
D_{m,k,u} = \sum_{j=0}^{k}\gamma^{k-j}\bar{d}_{d,u} = \bar u_0(1-\gamma^{k+1}),
\qquad \bar u_0=\frac{u_0}{U_{sc}}.
\label{eq:Dm-u}
\end{equation}
Because the surge dynamics are decoupled from lateral states, the unforced surge evolution obeys $(\bm{G}_m\bm{x}_0)_{k,u} = \gamma^{k+1}x_{0,u}$. Setting $x_{0,u}=\bar u_0$ and combining it with Eq.~\eqref{eq:Dm-u} leads to the exact equilibrium identity:
\begin{equation}
(\bm{G}_m\bm{x}_0)_{k,u}+D_{m,k,u} = \bar u_0, \qquad \forall k.
\label{eq:u-identity}
\end{equation}
Thus, without active RPM corrections ($\Delta n = 0$), the model intrinsically preserves steady-state surge speed rather than exhibiting an artificial decay. This property directly stems from the equilibrium forcing $d_{c,u}=u_0/T_u$ formulated in Eq.~\eqref{eq:d-u-forcing}.

Substituting Eq.~\eqref{eq:prediction-equation} into the objective $J=(\bm{X}-\bm{X}_{\rm ref})^T\bar{\bm{Q}}(\bm{X}-\bm{X}_{\rm ref})+\bm{U}^T\bar{\bm{R}} \bm{U}$ with block-diagonal weightings $\bar{\bm{Q}} = \mathrm{blkdiag}(\bm{Q}_s,\dots,\bm{Q}_s)$ and $\bar{\bm{R}} = \mathrm{blkdiag}(\bm{R}_s,\dots,\bm{R}_s)$ yields the compact quadratic performance index:
\begin{equation}
J=(\bm{H}_m\bm{U}+\bm{E}_0)^T\bar{\bm{Q}}(\bm{H}_m\bm{U}+\bm{E}_0)+\bm{U}^T\bar{\bm{R}} \bm{U},
\end{equation}
where the combined free-response prediction error $\bm{E}_0$ is defined as:
\begin{equation}
\bm{E}_0=\bm{G}_m\bm{x}_0+\bm{D}_m-\bm{X}_{\rm ref}
\qquad\text{(free-response error)}.
\label{eq:E0-def}
\end{equation}
The implemented controller solves, at every sampling instant, the input-constrained QP
\begin{equation}
  \bm{U}^\ast=\arg\min_{\bm{U}}\; J(\bm{U})
  \quad\text{subject to}\quad
  \bm{U}_{\min}\le\bm{U}\le\bm{U}_{\max},
  \label{eq:qp-constrained}
\end{equation}
where $\bm{U}_{\min}$ and $\bm{U}_{\max}$ stack the normalized rudder-rate and propeller-increment bounds over the control horizon (Section~\ref{ssec:integrated-5state}); only the first input of $\bm{U}^\ast$ is applied.
The vector $\bm{E}_0$ unifies the initial state drift, curvature-induced disturbance, and reference offset into a single control-independent term, directly enabling the closed-form expression of the unconstrained part of the solution and controller gain decomposition derived next.

\section{Mechanistic Analysis of Linear MPC for Ship Berthing Control}
\label{sec:mechanistic-analysis}

\begin{figure}[htbp]
  \centering
  \includegraphics[width=.95\linewidth]{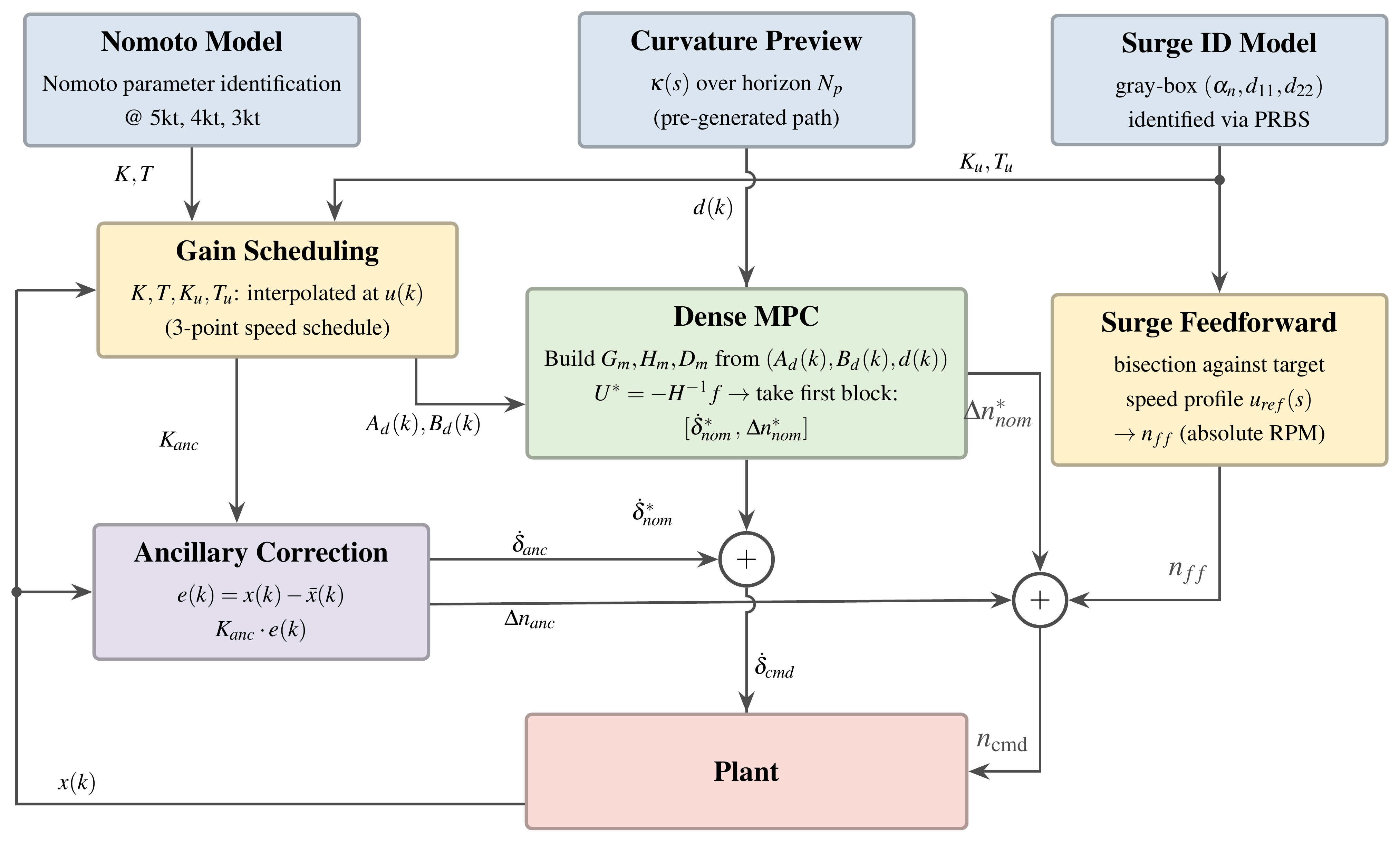}
  \caption{Signal-flow architecture of the deployed linear MPC with ancillary feedback. The nominal control sequence $\bm{U}^\ast$, ancillary error-driven correction $\bm{K}_\text{anc}\,\bm{e}(k)$, and offline surge feedforward $n_{ff}$ are linearly combined to form the total control commands $\dot\delta_\text{cmd}$ and $n_\text{cmd}$ executed by the physical plant.}
  \label{fig:mpc-structure}
\end{figure}

Before deriving the closed-form expression of the unconstrained optimal control law, it is instructive to outline the deployed signal-flow architecture (Figure~\ref{fig:mpc-structure}). The gain-scheduled linear Nomoto/surge models and curvature preview $\kappa(s)$ feed into the MPC solver, whose solution $\bm{U}^\ast$ yields the nominal control input $\bm{u}^\ast_\text{nom}(k)=[\dot\delta^\ast_\text{nom}(k),\,\Delta n^\ast_\text{nom}(k)]^T$. Crucially, this nominal command is combined with an ancillary feedback correction $\bm{u}_\text{anc}(k)$ to attenuate model-plant mismatch, alongside an offline surge feedforward RPM $n_{ff}(k)$ matching the reference speed $u_\text{ref}(s)$. This structure (a nominal MPC plus an ancillary feedback on the deviation from the nominal prediction) is borrowed from tube MPC~\cite{mayne2005robust}. The constraint tightening that gives tube MPC its robustness guarantee was, however, inactive in all simulations reported here (finding F6), so no robustness guarantee is claimed, and the controller is referred to as linear MPC with ancillary feedback.

Specifically, the ancillary error evaluates the deviation of the measured plant state $\bm{x}(k)$ from the nominal one-step prediction $\bar{\bm{x}}(k)$:
\begin{equation}
  \bm{e}(k) = \bm{x}(k) - \bar{\bm{x}}(k),
  \qquad
  \bar{\bm{x}}(k) = \bm{A}_d(k{-}1)\bm{x}(k{-}1) + \bm{B}_d(k{-}1)\bm{u}^\ast_\text{nom}(k{-}1) + \bm{d}_d(k{-}1),
  \label{eq:tube-error}
\end{equation}
with $\bm{e}(0)=\bm{0}$. The ancillary gain matrix $\bm{K}_\text{anc}$, scheduled with surge speed $u(k)$, generates the feedback correction $\bm{u}_\text{anc}(k) = [\dot\delta_\text{anc}(k),\, \Delta n_\text{anc}(k)]^T = \bm{K}_\text{anc}\bm{e}(k)$. The final plant commands, bounded by actuator saturation, are assembled as:
\begin{align}
  \dot\delta_\text{cmd}(k) &= \operatorname{sat}\bigl(\dot\delta^\ast_\text{nom}(k) + \dot\delta_\text{anc}(k);\ \dot\delta_{\max}\bigr),
  \label{eq:delta-cmd}\\
  n_\text{cmd}(k) &= n_{ff}(k) + \operatorname{sat}\bigl(\Delta n^\ast_\text{nom}(k) + \Delta n_\text{anc}(k);\ \Delta n_{\max}\bigr).
  \label{eq:n-cmd}
\end{align}
Saturation ensures hard safety limits since the unconstrained ancillary correction is added to the bound-respecting nominal MPC output. On the steering channel, rate commands are integrated over $T_s$ subject to physical rudder limits. On the propulsion channel, MPC and ancillary terms act as increments relative to $n_{ff}(k)$. The subsequent sections specifically analyze the nominal MPC component.

To execute this architecture online, a condensed QP formulation is adopted over a sparse structure. Although matrix construction scales as $\mathcal{O}(N_p n_x N_c n_u)$, the online solver burden is governed primarily by the decision-variable dimension: $N_c n_u$ for condensed QPs versus $N_p n_x + N_c n_u$ for sparse QPs. Given the high state-to-input ratio ($n_x=5$ versus $n_u=2$), condensing reduces the decision variables from $1440$ to $240$ at $N_p=240$—a sixfold reduction. The online matrix assembly time ($\sim$160~ms) remains comfortably within the execution time budget, preserving the computational efficacy of the condensed framework.

\subsection{Explicit Optimal Control Law \& Gain Decomposition}
\label{ssec:optimal-control-law-decomp}

Since the cost function $J$ (Section~\ref{sec:mpc-formulation}) is strictly convex and quadratic with respect to $\bm{U}$, the QP of Eq.~\eqref{eq:qp-constrained} has a unique solution, characterized by its Karush--Kuhn--Tucker (KKT) conditions. Expanding $J=\bm{U}^T\bm{H}\bm{U}+2\bm{f}^T\bm{U}+\text{const.}$ with
\begin{equation}
  \bm{H}=\bm{H}_m^T\bar{\bm{Q}}\bm{H}_m+\bar{\bm{R}},\qquad
  \bm{f}=\underbrace{\bm{H}_m^T\bar{\bm{Q}}}_{\bm{K}_f}\bm{E}_0,
  \label{eq:optimal-U}
\end{equation}
and denoting by $\mathcal{A}$ the set of input bounds active at the solution, with the corresponding rows of $\pm\bm{I}$ collected in $\bm{A}_{\mathcal{A}}$ and the multipliers $\bm{\lambda}_{\mathcal{A}}\ge\bm{0}$ (scaled to absorb the factor of two), the stationarity condition $\bm{H}\bm{U}^\ast+\bm{f}+\bm{A}_{\mathcal{A}}^T\bm{\lambda}_{\mathcal{A}}=\bm{0}$ gives
\begin{equation}
  \bm{U}^\ast=\underbrace{-\bm{H}^{-1}\bm{f}}_{\text{unconstrained solution}}\;\underbrace{-\,\bm{H}^{-1}\bm{A}_{\mathcal{A}}^T\bm{\lambda}_{\mathcal{A}}}_{\bm{U}_c\ (\text{constraint correction})}.
  \label{eq:kkt-solution}
\end{equation}
The first term is the canonical unconstrained MPC solution; the constraint correction $\bm{U}_c$ vanishes when no input bound is active ($\mathcal{A}=\emptyset$).
In Eq.~\eqref{eq:optimal-U}, $\bm{H} \in \mathbb R^{N_cn_u\times N_cn_u}$, $\bm{K}_f\triangleq\bm{H}_m^T\bar{\bm{Q}}$ and $\bm{f} = \bm{K}_f\bm{E}_0 \in \mathbb R^{N_cn_u}$. Here, $\bm{H}$ depends exclusively on the plant model dynamics and weight matrices, whereas all time-varying state trajectory errors, future path curvature, and reference inputs enter the unconstrained part of $\bm{U}^\ast$ solely through the unforced error vector $\bm{E}_0$.

Because $\bm{E}_0=\bm{G}_m\bm{x}_0+\bm{D}_m-\bm{X}_\text{ref}$ (Eq.~\eqref{eq:E0-def}) and both $\bm{f}$ and the unconstrained part of $\bm{U}^\ast$ depend linearly on $\bm{E}_0$, this three-term structure propagates directly into an additive decomposition of the optimal control sequence:
\begin{equation}
  \bm{U}^* = \underbrace{-\bm{H}^{-1}\bm{f}_{x_0}}_{\bm{U}_{x_0}}
            + \underbrace{-\bm{H}^{-1}\bm{f}_{D_m}}_{\bm{U}_{D_m}}
            + \underbrace{-\bm{H}^{-1}\bm{f}_\text{ref}}_{\bm{U}_\text{ref}}
            \;+\;\bm{U}_c,
  \qquad \bm{f}_{(\cdot)}=\bm{H}_m^T\bar{\bm{Q}}\,(\cdot).
  \label{eq:U-decomposition}
\end{equation}
The mechanistic analysis of Sections~\ref{ssec:feedback-limits}--\ref{sec:influence-factors} concerns the three model-driven terms and sets $\bm{U}_c=\bm{0}$; the size of $\bm{U}_c$ on the applied first input in the simulated scenarios is reported in Sections~\ref{sec:curvature-dominance} and~\ref{ssec:mmg-result-analysis}. It is negligible on the matched plant, about $30\%$ of the first input (RMS) on the MMG plant, and dominant without curvature feedforward at large $Q_{e_y}$.
Since $\bm{H}^{-1}$ is shared across all three components, their relative control authority is determined entirely by how strongly each error source projects onto the input channels through $\bm{H}_m^T\bar{\bm{Q}}$---an algebraic property of the model and cost structure independent of any particular closed-loop trajectory. This decomposition is extended next to derive the expected relative dominance between $\bm{U}_{x_0}$ and $\bm{U}_{D_m}$ for a slow-responding hull such as the KVLCC2, a ranking evaluated empirically against closed-loop simulations in subsequent sections. Table~\ref{tab:decomposition-summary} summarizes the physical interpretation of these three components.

\begin{table}[h]
\centering
\caption{Physical interpretation of the three components of the unconstrained part of the optimal control law $\bm{U}^*$.}
\label{tab:decomposition-summary}
\begin{tabular*}{\textwidth}{@{\extracolsep{\fill}} lll}
\toprule
Component & Source & Physical meaning \\
\midrule
$\bm{U}_{x_0}$ & Current state $\bm{x}_0$ & State feedback (error correction) \\
$\bm{U}_{D_m}$ & Path curvature $\kappa$ & Curvature feedforward (anticipatory steering) \\
$\bm{U}_\text{ref}$ & Reference $\bm{X}_\text{ref}$ & Target tracking (surge speed regulation) \\
\bottomrule
\end{tabular*}
\end{table}

Writing Eq.~\eqref{eq:U-decomposition} with $\bm{U}_c=\bm{0}$ as $\bm{U}^\ast=-\bm{\Gamma}\bm{E}_0$ with $\bm{\Gamma}\triangleq\bm{H}^{-1}\bm{H}_m^T\bar{\bm{Q}}\in\mathbb{R}^{n_uN_c\times n_xN_p}$ shows that the unconstrained solution is a linear map from the predicted error sequence to the control sequence. It is the multi-step counterpart of the static gain $\bm{u}=-\bm{K}\bm{x}$, to which it reduces for $N_p=N_c=1$. In a receding-horizon setting, only the first block-row of $\bm{\Gamma}$ is applied at each step. To compare the contribution of individual states, we retain the block $\bm{\Gamma}_{1,1}$ acting on the first predicted error, set $\bm{D}_m=\bm{X}_\text{ref}=\bm{0}$, and approximate the first predicted state by $\bm{x}_0$. After conversion to physical units this gives $\bm{\Gamma}_\text{phys}$, which is used only to compare gain magnitudes; the online command additionally depends on the later blocks of $\bm{\Gamma}$, on $\bm{D}_m$, and on the QP constraints:
\begin{equation}
  \bm{u}_c^*(0) \approx -\underbrace{\bm{U}_i\,\bm{\Gamma}_s^{(1:n_u,\,1:n_x)}\bm{S}_x}_{\bm{\Gamma}_\text{phys}}\,\bm{x}_0,
  \qquad \bm{\Gamma}_\text{phys}\in\mathbb R^{n_u\times n_x}.
  \label{eq:Kphys-derivation}
\end{equation}
Evaluated from the identified model parameters (Section~\ref{ssec:discrete-normalized-model}) at a representative operating speed ($u_0=5$~kt), with the Nomoto-plant Bayesian-optimal weights of Section~\ref{ssec:bo-nomoto}, the dimensional gain matrix is given by (column units, $\dot\delta$ row: $e_y$ in rad\,s$^{-1}$\,m$^{-1}$, $e_\psi$ and $\delta$ in s$^{-1}$, $r$ dimensionless; $\Delta n$ row: $u$ in rev\,m$^{-1}$):
\begin{equation}
  \bm{\Gamma}_\text{phys} =
  \begin{bmatrix}
    2.1{\times}10^{-6} & 8.58{\times}10^{-3} & 1.941{\times}10^{-2} & 5.029{\times}10^{-3} & 0 \\
    0 & 0 & 0 & 0 & 1.643{\times}10^{-3}
  \end{bmatrix},
  \label{eq:Kphys}
\end{equation}
wherein the steering channel is governed by the yaw-rate, heading-error and rudder-angle entries. The yaw-rate damping gain $\Gamma_{\dot\delta\,r}=1.94{\times}10^{-2}$ dominates the steering channel, followed by the heading-error gain $\Gamma_{\dot\delta\,e_\psi}=8.6\times10^{-3}$, whereas cross-track error feedback is negligible ($\Gamma_{\dot\delta\,e_y}\approx2.1\times10^{-6}$~rad\,s$^{-1}$ per meter, roughly four orders of magnitude smaller than $\Gamma_{\dot\delta\,r}$). The RPM channel is completely decoupled from lateral dynamics, governed solely by speed tracking ($\Gamma_{\Delta n\,u}=1.64{\times}10^{-3}$). As demonstrated in Eq.~\eqref{eq:single-step-Hm}, this negligible magnitude of $\Gamma_{\dot\delta\,e_y}$ is not a tuning artifact, but a structural property originating from the near-zero parameter $A_{d,r\delta}$ identified in Eq.~\eqref{eq:Ad-Bd-approx}.

\subsection{Mathematical Limitations of Direct State Feedback \& Cost Tuning}
\label{ssec:feedback-limits}

The gain matrix of Eq.~\eqref{eq:Kphys} was evaluated at one illustrative operating point. Its magnitude follows from the identified model's own time constants, independent of any particular operating condition.

\subsubsection{Control Path Analysis of the Single-Step Gain}
\label{ssec:control-path}
Since $\bm{\Gamma}=\bm{H}^{-1}\bm{H}_m^T\bar{\bm{Q}}$ depends on the plant only through $\bm{H}_m$, which is assembled from powers of $\bar{\bm{A}}_d$ and $\bar{\bm{B}}_d$ (Section~\ref{sec:mpc-formulation}), the magnitude of $\Gamma_{\dot\delta\,e_y}$ is set by how strongly $\dot\delta$ acts on $e_y$ in the discrete-time model. This coupling is a cascade $\dot\delta\to\delta\to r\to e_\psi\to e_y$: $\dot\delta$ enters only through the $\delta$-row of $\bm{B}_d$ (Section~\ref{ssec:integrated-5state}), and $e_y$ is reached only through $r$ and $e_\psi$ (Section~\ref{ssec:zoh}). The one-step coefficients along this cascade are $B_{d,\delta\,\dot\delta}=T_s$, $A_{d,r\delta}=K(1-e^{-T_s/T})$, $A_{d,e_\psi\,r}=T_s$, and $A_{d,e_y\,e_\psi}=u_0T_s$.

Three of these links are kinematic and depend only on $T_s$ and $u_0$. The remaining link, from rudder angle to yaw rate, follows the Nomoto dynamics $\dot r=(K\delta-r)/T$ and scales as $A_{d,r\delta}\approx KT_s/T$. For the KVLCC2 model identified in Section~\ref{ssec:nomoto-identification}, $T/T_s\approx110$ and $A_{d,r\delta}=1.54\times10^{-4}\,\mathrm{s^{-1}}$. Because every path from $\dot\delta$ to $e_y$ passes through this link, all entries of $\bm{H}_m$ that relate $\dot\delta$ to $e_y$ are proportional to $K/T$. For a rudder rate held over one sampling interval, the resulting $e_y$ response is
\begin{equation}
  B_{d,e_y\,\dot\delta}\approx\frac{u_0\,K\,T_s^{4}}{24\,T}
  =2.1\times10^{-3}~\mathrm{m\,(rad/s)^{-1}},
  \label{eq:single-step-Hm}
\end{equation}
which is larger by the factor $T/T_s\approx110$ for a hull of the same gain $K$ whose time constant is comparable to the sampling interval. This is a structural property of large, slow-turning hulls: at short horizons, the rudder rate has little algebraic leverage on cross-track error.

\subsubsection{Horizon Accumulation and Full-Horizon Feedback Gain}
\label{ssec:horizon-accumulation}
Equation~\eqref{eq:single-step-Hm} gives only the response over a single sampling interval. The executed gain aggregates such responses over the whole prediction horizon, weighted by $Q_{e_y}$ and the inverse Hessian $\bm{H}^{-1}$,
\begin{equation}
  \Gamma_{\dot\delta\,e_y} \;\propto\; Q_{e_y}\sum_{k=0}^{N_p-1} H_{m,k,e_y\,\dot\delta}.
  \label{eq:horizon-sum}
\end{equation}
Because $H_{m,k,e_y\,\dot\delta}$ grows by more than seven orders of magnitude from $k{=}0$ ($2.1\times10^{-3}$) to $k{=}N_p{-}1$ ($7.2\times10^{4}$~m\,(rad/s)$^{-1}$, physical units at $u_0=5$~kt), the late horizon dominates this sum.
At the nominal parameters ($N_p=240$,
$N_c=120$, $T_s=5$~s), the resulting gain is
\begin{equation}
  \Gamma_{\dot\delta\,e_y} = 1.71,\ 6.27,\ 42.5,\ 125.2
  \quad\text{for}\quad
  Q_{e_y}=1,\ 10,\ 500,\ 5000,\ \text{respectively}.
  \label{eq:K-vs-Qey}
\end{equation}
(effective gain $(\bm{\Gamma}\bm G_m)_{\dot\delta,e_y}$ from $\bm x_0$, normalized coordinates, $u_0=5$~kt, other weights at the Nomoto-plant Bayesian optimum).
This sub-proportional but measurable sensitivity confirms the preceding analysis, which attributed the $Q_{e_y}$-channel's contribution to horizon-accumulated (rather than single-step) feedback gain.

\subsection{Curvature-Driven Contribution to the Gradient Term \texorpdfstring{$\bm{f}_{D_m}$}{fDm}}

\label{ssec:mismatch-mechanism}

Because the disturbance vector $\bm{D}_m$ contains non-zero entries in the cross-track error $e_y$ and heading error $e_\psi$ channels (Section~\ref{sec:mpc-formulation}), the curvature-driven gradient term $\bm{f}_{D_m} = (\bm{H}_m^T\bar{\bm{Q}}\bm{D}_m)[\dot\delta]$ (Section~\ref{ssec:optimal-control-law-decomp}) evaluated along the steering channel reduces to
\begin{equation}
  f_{D_m,\dot\delta}
  = \underbrace{Q_{e_y}\sum_{k=0}^{N_p-1}H_{m,k,e_y\,\dot\delta}D_{m,k,e_y}}_{\text{(A)}}
  + \underbrace{Q_{e_\psi}\sum_{k=0}^{N_p-1}H_{m,k,e_\psi\,\dot\delta}D_{m,k,e_\psi}}_{\text{(B)}},
\label{eq:fdm-decomposition}
\end{equation}
revealing a second, $Q_{e_y}$-scaled actuation pathway distinct from the direct feedback route of Section~\ref{ssec:feedback-limits}. Both $H_{m,k,e_y\,\dot\delta}$ and $D_{m,k,e_y}$ are, by the same horizon-accumulation argument as Section~\ref{ssec:horizon-accumulation}, monotonically increasing functions of $k$; their product -- and hence term (A) -- is accordingly concentrated in the late horizon.

Combined with the finding of Section~\ref{ssec:feedback-limits} that direct feedback is structurally weak at short horizons, this yields the following prediction, examined empirically later in this paper: for a hull whose yaw time constant $T$ is large relative to the real-time-constrained sampling interval $T_s$, curvature feedforward $\bm{U}_{D_m}$ should dominate direct state feedback $\bm{U}_{x_0}$ as the primary driver of cross-track tracking accuracy, with $Q_{e_y}$ acting mainly by amplifying the feedforward channel rather than by strengthening direct correction. This prediction is tested against both the matched and mismatched plant models below.

\subsection{Component-Wise Determinants of Optimal Control Inputs}
\label{sec:influence-factors}

The optimal rudder-rate command $\dot\delta^* = U_{x_0,\dot\delta} + U_{D_m,\dot\delta} + U_{\text{ref},\dot\delta}$ synthesizes contributions from multiple control paths, as listed in Table~\ref{tab:ddelta-factors} based on the analytical findings from Sections~\ref{ssec:feedback-limits}--\ref{ssec:mismatch-mechanism}.

\begin{table}[h]
\centering
\caption{Consolidated influence factors governing the optimal rudder-rate command $\dot\delta^*$.}
\label{tab:ddelta-factors}
\begin{tabular}{cl>{\raggedright\arraybackslash}p{0.34\textwidth}>{\raggedright\arraybackslash}p{0.36\textwidth}}
\toprule
Item & Factor & Primary Mechanism & Role / Characteristic \\
\midrule
\textbf{1} & $Q_{e_y}\times D_{m,e_y}$ & Increasing $Q_{e_y}$ increases $\bm{U}_{D_m}$ & Curvature Feedforward (Dominant) \\
\textbf{2} & $\Gamma_{\dot\delta\,r}\times r$ & Direct state feedback & Yaw rate damping \\
\textbf{3} & $Q_{e_\psi}\times D_{m,e_\psi}$ & Scales with $Q_{e_\psi}$ (term (B) of Eq.~\eqref{eq:fdm-decomposition}) & Heading feedforward, independent of $Q_{e_y}$ \\
\textbf{4} & $\Gamma_{\dot\delta\,e_y}\times e_y$ & Increases from $1.71$ to $125.2$ (Eq.~\eqref{eq:K-vs-Qey}) & Secondary direct feedback \\
\textbf{5} & $\Gamma_{\dot\delta\,e_\psi}\times e_\psi$ & Direct state feedback & Heading feedback (second-largest steering gain, Eq.~\eqref{eq:Kphys}) \\
\bottomrule
\end{tabular}
\end{table}

Notably, items 1 and 4 both govern cross-track error ($e_y$) tracking, yet operate via fundamentally distinct mechanisms: item 1 provides anticipatory curvature feedforward, whereas item 4 delivers direct error feedback whose gain scales with $Q_{e_y}$ rather than vanishing identically (Section~\ref{ssec:feedback-limits}). Meanwhile, item 2—which carries the largest single gain entry in $\bm{\Gamma}_\text{phys}$—acts primarily as a yaw-rate damper rather than driving direct path-steering action.

Conversely, the propeller-speed command is governed by a fully decoupled control channel. Because the continuous-time input matrix $\bm{B}_c$ (Section~\ref{ssec:integrated-5state}) maps $\Delta n$ exclusively into the surge state $u$, Eq.~\eqref{eq:u-identity} reduces $U_{x_0,\Delta n} + U_{D_m,\Delta n}$ to depend strictly on the speed tracking deviation:
\begin{equation}
  \Delta n^* \approx -\Gamma_{\Delta n\,u}\cdot u_\text{err},
  \quad \Gamma_{\Delta n\,u} = 0.0016, \quad u_\text{err}=u_0-u_\text{ref}(s).
  \label{eq:dn-star}
\end{equation}
Furthermore, because $H_{m,k,u\,\dot\delta}=0$ holds identically across all prediction horizons, the speed regulation weights $Q_u$ and $R_{\Delta n}$ can be tuned completely independently of the steering control parameters listed in Table~\ref{tab:ddelta-factors}.

\section{Results and Discussion}
\label{sec:results}

\subsection{Simulation Preparation: Scenario, Reference Path, and Controller Parameters}
\label{sec:sim-preparation}

This subsection specifies the inputs of the closed-loop simulation: the berthing scenario and the reference path that the vessel tracks, followed by the strategy used to determine the controller parameters.

\subsubsection{Berthing Scenario and Reference Path Generation}
\label{ssec:path-generation}
\label{sssec:scenario}

\begin{figure}[t]
  \centering
  \begin{subfigure}[b]{0.48\linewidth}
    \centering
    \includegraphics[width=\linewidth]{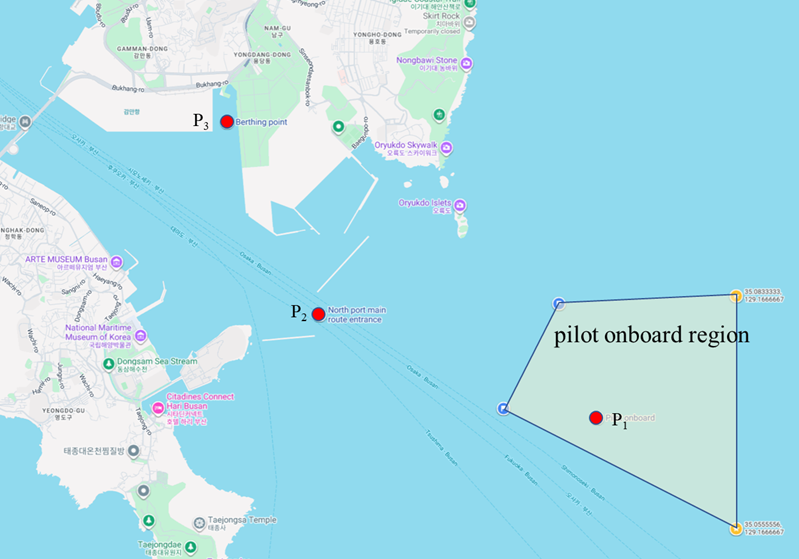}
    \caption{Sinseondae Terminal, Busan North Port.}
    \label{fig:sinseondae-map}
  \end{subfigure}
  \hfill
  \begin{subfigure}[b]{0.48\linewidth}
    \centering
    \includegraphics[width=\linewidth]{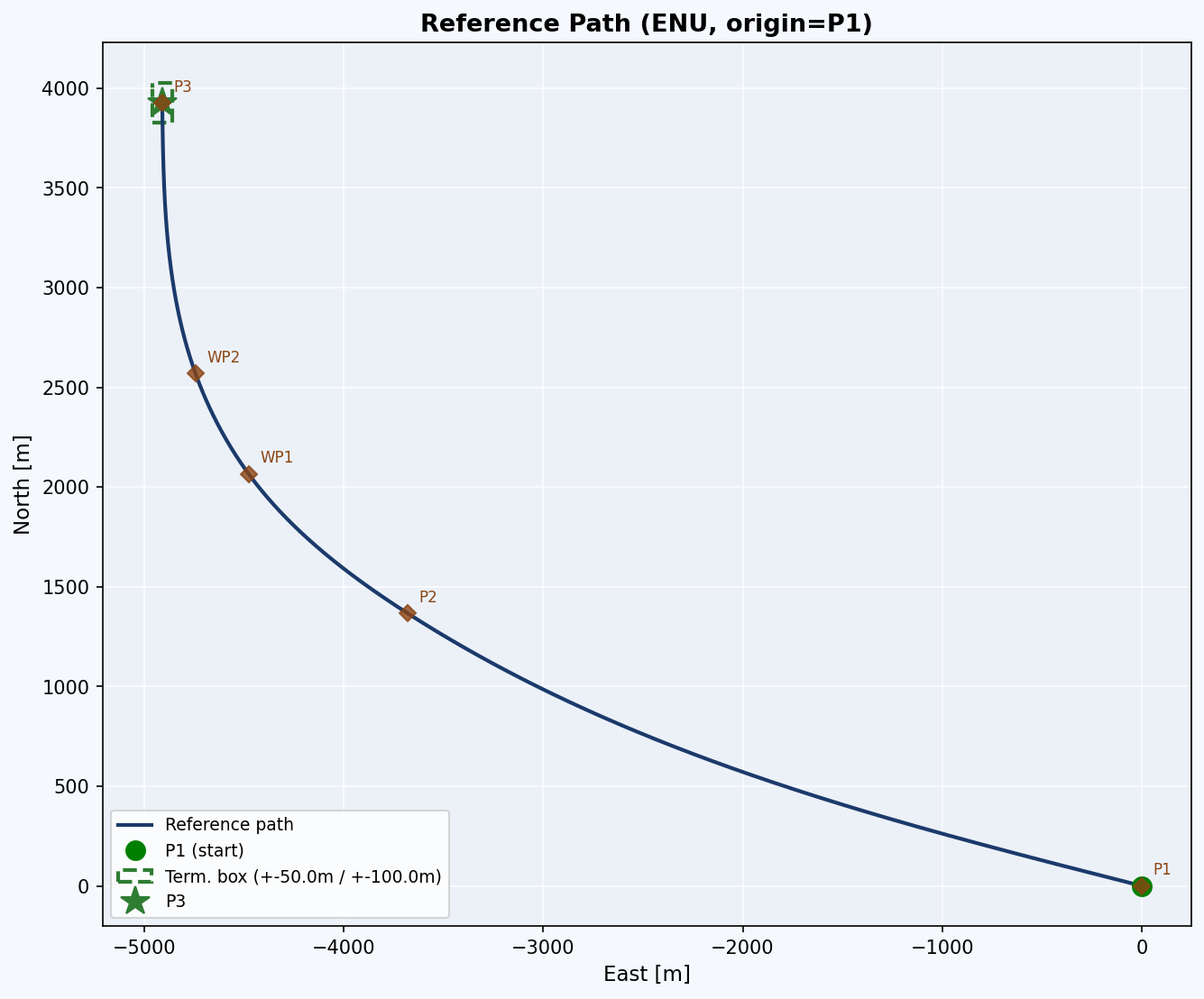}
    \caption{Reference path (ENU frame, origin at P1).}
    \label{fig:reference-path}
  \end{subfigure}
  \caption{Approach scenario and generated reference path.}
  \label{fig:scenario-overview}
\end{figure}

Vessels equipped only with a conventional propeller-rudder configuration lack independent berthing capability, since the rudder-induced lateral force at low speed is insufficient for precise position and heading control; they are therefore limited to approaching a pre-berthing position at or below a specified speed, with the final maneuver requiring external assistance such as tugboats~\cite{chen2025multitug}. The evaluation scenario models the approach of the KVLCC2 tanker ($L_{pp}=320$~m) to Sinseondae Terminal in Busan North Port (Figure~\ref{fig:sinseondae-map}), from the pilot boarding station (P1, the local East-North-Up (ENU) origin) through the Breakwater Passage (P2) to the Pre-Berthing Position (P3), with fixed WGS84 coordinates given in Table~\ref{tab:waypoints}. In the closed-loop simulation, the vessel enters at $5$~kt and decelerates linearly to $3$~kt, remaining within the low-speed regime where the identified models retain high fidelity. The maneuver is completed when the vessel reaches the $100\times200$~m target zone centered at the pre-berthing position ($x_N=3927$~m, $x_E=-4910$~m), aligned with the terminal frame.

\begin{table}[t]
  \centering
  \caption{Berthing scenario waypoints: fixed ($P_1$--$P_3$) and optimized collision-avoidance (WP1, WP2), WGS84.}
  \label{tab:waypoints}
  \begin{tabular}{cll}
    \toprule
    ID & Description & Latitude (N) \quad Longitude (E) \\
    \midrule
    P1 & 1st Pilot Boarding Station & $35^\circ04'11.0''$ \quad $129^\circ08'47.0''$ \\
    P2 & Breakwater Passage & $35^\circ04'55.2''$ \quad $129^\circ06'21.6''$ \\
    P3 & Pre-Berthing Position & $35^\circ06'18.0''$ \quad $129^\circ05'33.0''$ \\
    WP1 & Avoidance WP-1 & $35^\circ05'17.8''$ \quad $129^\circ05'50.1''$ \\
    WP2 & Avoidance WP-2 & $35^\circ05'34.1''$ \quad $129^\circ05'39.6''$ \\
    \bottomrule
  \end{tabular}
\end{table}

The reference path (Figure~\ref{fig:reference-path}) follows the waypoint-based construction widely used for ship berthing and path following, in which a sparse waypoint sequence is interpolated by a parametric curve: B\'{e}zier curves~\cite{miller2020bezier,liu2024}, B-splines~\cite{zhao2026berthing}, and B\'{e}zier or spline fits with an explicit curvature check~\cite{yuan2026line}. Following the Catmull-Rom formulation~\cite{yuksel2011}, a cubic B\'{e}zier draft is built through $\{\text{P1},\text{P2},\text{WP1},\text{WP2},\text{P3}\}$ and refit as a natural cubic spline over chord length. Because a B\'{e}zier draft is only $G^1$-continuous, its curvature jumps at each waypoint, a recognized problem for path tracking~\cite{lekkas2013}; the spline refit yields $C^2$ continuity and closed-form curvature and heading,
\begin{equation}
  \kappa(t)=-\frac{E'N''-N'E''}{(E'^2+N'^2)^{3/2}}, \qquad
  \psi_r(t)=\operatorname{atan2}(E',N')\bmod360^\circ,
  \label{eq:curvature-analytic}
\end{equation}
with heading measured clockwise from north and $\kappa>0$ denoting a starboard turn ($\dot\psi=r>0$). Here $t$ is the spline parameter, primes denote $d/dt$, and the arc length follows from $ds/dt=(E'^2+N'^2)^{1/2}$. With $\psi_r=\operatorname{atan2}(E',N')$, the curvature is $\kappa=d\psi_r/ds=(d\psi_r/dt)/(ds/dt)=(N'E''-E'N'')/(E'^2+N'^2)^{3/2}$, which is the expression in Eq.~\eqref{eq:curvature-analytic}; the minus sign arises because the heading is measured clockwise from north (east $E$ before north $N$ in $\operatorname{atan2}$), so that $\kappa>0$ coincides with $r>0$. The path is expressed in Frenet--Serret error coordinates~\cite{samson1995,ghommam2009}, with the cross-track and heading errors $e_y$ and $e_\psi$ of Eqs.~\eqref{eq:ey_def}--\eqref{eq:error_def} obtained at runtime by projecting the measured pose onto the tabulated path (2000 nodes) through a $k$-d tree search and orthogonal projection onto the adjacent segment.

Three additions go beyond this baseline. First, rather than placing the avoidance waypoints by hand, WP1 and WP2 are optimized by differential evolution (DE)~\cite{storn1997} followed by sequential least-squares quadratic programming (SLSQP)~\cite{kraft1988}, minimizing the maximum course change at the interior waypoints subject to a $100$~m clearance from the coastal avoidance polygon $\mathcal P$,
\begin{equation}
  g(\bm{z})=\min_s d\bigl(\bm{B}(s;\bm{z}),\mathcal P\bigr)-d_{\min}\geq0,
  \label{eq:clearance-constraint}
\end{equation}
where $\bm{z}=[\varphi_1,\ell_1,\varphi_2,\ell_2]^\top$ collects the waypoint coordinates and $d_{\min}=100$~m. The optimum distributes the overall $44.0^\circ$ course change evenly over the three interior waypoints with a verified minimum clearance of $100.3$~m, giving a $6.94$~km path whose turning maneuvers lie within $s\approx1236$--$6804$~m ($R_{\min}\approx1855$~m). Second, since $d\kappa/ds$ remains discontinuous at each waypoint even for a $C^2$ path and would produce unphysical feedforward transients, a Gaussian low-pass filter is applied to the curvature profile alone,
\begin{equation}
  \kappa_\text{smooth}(s)=(\kappa*g)(s), \qquad
  g(s)=\frac{1}{\sqrt{2\pi}w_g}\exp\!\left(-\frac{s^2}{2w_g^2}\right), \qquad w_g=200~\text{m},
  \label{eq:kappa-gaussian}
\end{equation}
which leaves the geometry and the Frenet errors unaffected, reduces the local curvature-rate peak at each waypoint by $1.4$--$2.1\times$ and the global peak curvature by $6.3\%$. Third, the smoothed curvature is supplied to the controller as the feedforward channel (Section~\ref{sec:mpc-formulation}): $\kappa(k)$ enters the feedforward vector $\bm{d}_c$ (Eq.~\eqref{eq:d-vector}) at the current step, and the curvature over the remaining horizon follows from $s(k+i\mid k)=s^\ast(k)+iu_0(k)T_s$.

\subsubsection{Parameter Design and Optimization Strategy}
\label{ssec:opt-strategy}

The controller parameters are determined in three stages, proceeding from analytical screening to simulation-based search. First, the temporal parameters are fixed from physical criteria rather than numerical optimization~\cite{rawlings2017mpc}: the sampling interval $T_s=5$~s satisfies the plant time-constant, curvature-resolution and real-time execution bounds, the prediction horizon $N_p=240$ gives a prediction window $N_pT_s=1200$~s, about $2.2$ times the dominant time constant ($T=549$~s at $5$~kt), and a preview distance of $1.8$--$3.1$~km over the $3$--$5$~kt speed range, which exceeds the minimum turning radius of the reference path ($R_{\min}=1855$~m), so that the curvature of an approaching turn enters the prediction well before the turn begins, and the control horizon is set to $N_c=N_p/2=120$. A check with the optimized weights over $N_p=60$--$240$ ($N_c=N_p/2$) gave the smallest $e_{y,\max}$ at $N_p=240$ on both plants ($0.041$~m on the Nomoto plant and $0.99$~m on the MMG plant).

Second, a reference for the state weights $\bm{Q}_s$ is obtained from Bryson's rule~\cite{bryson1975applied}, applied in the normalized coordinates of Section~\ref{ssec:normalization} so that the result does not depend on the physical units of each state,
\begin{equation}
  Q_{ii}^{\text{Bryson}} = \left(\frac{SC_i}{\mathrm{tol}_i}\right)^{2},
  \label{eq:bryson-normalized}
\end{equation}
where $\mathrm{tol}_i$ is the admissible deviation of the $i$-th state and $SC_i$ its normalization scale. Table~\ref{tab:bryson-corrected} compares this reference with the baseline weights $\bm{Q}_\text{path}$ from which the sensitivity analysis starts. The baseline lies within a factor of about $25$ of the Bryson reference for every state, which motivates the multiplier range $0.02$--$50$ used below. The Bryson values serve only as a starting point, because they encode state tolerances and not closed-loop tracking performance.

\begin{table}[h]
\centering
\caption{Normalized Bryson reference weights versus the baseline weights $\bm{Q}_\text{path}$ (ratio of baseline to Bryson in parentheses).}
\label{tab:bryson-corrected}
\begin{tabular}{lrrrr}
\toprule
State variable & Tolerance ($\mathrm{tol}_i$) & Scale ($SC_i$) & $Q_{ii}^{\text{Bryson}}$ & $Q_{ii}^{\text{baseline}}$ (ratio) \\
\midrule
$e_y$ & 5~m & 50~m & 100.00 & 25.0~~($0.25\times$) \\
$e_\psi$ & $5^\circ$ & $5^\circ$ & 1.00 & 1.00~~($1.0\times$) \\
$r$ & 0.005~rad/s & 0.001~rad/s & 0.04 & 1.00~~($25\times$) \\
$\delta$ & $10^\circ$ & $35^\circ$ & 12.25 & 5.44~~($0.44\times$) \\
$u$ & 0.5~m/s & 0.257~m/s & 0.26 & 6.60~~($25\times$) \\
\bottomrule
\end{tabular}
\end{table}
The ancillary weights $\bm{Q}_\mathrm{anc}$ and $\bm{R}_\mathrm{anc}$ are treated separately from the nominal weights, since they govern disturbance rejection rather than nominal path optimization~\cite{mayne2005robust,chisci2001persistent}.

Third, the $14$ cost-function weights, comprising the nominal weights ($\bm{Q}_\text{path}$, $\bm{R}_\text{mpc}$) and the ancillary weights, are tuned by joint Bayesian optimization of the peak cross-track error $e_{y,\max}=\max_k|e_y(k)|$ in closed-loop simulation~\cite{marco2016automatic,neumannbrosig2018dataefficient}. Because each evaluation requires a full closed-loop run, the search space is first narrowed by a one-at-a-time (OAT) sweep, in which parameter $j$ is scaled over a set of multipliers $\mathcal{M}_j$ while all other parameters are held at their baselines. The influence of each parameter is quantified by the normalized sensitivity
\begin{equation}
  S_j = \frac{\max_{m\in\mathcal{M}_j} e_{y,\max}(m) - \min_{m\in\mathcal{M}_j} e_{y,\max}(m)}{e_{y,\max}^{\text{baseline}}} \times 100\%,
  \label{eq:sensitivity-def}
\end{equation}
where $e_{y,\max}(m)$ is the peak cross-track error obtained with multiplier $m$. The sweep does not capture coupling between parameters, so the resulting intervals are order-of-magnitude neighborhoods rather than exact bounds, and a weight whose best value lies at the edge of the swept range has its interval widened before the joint search. Only the single-objective error metric is considered here, and multi-objective extensions that also weigh actuator effort and chattering are left for future work.

\subsection{Optimal Parameter Derivation on the Matched (Nomoto) Plant}
\label{ssec:nomoto-results}

This subsection evaluates the proposed model predictive control framework against the matched (Nomoto) vessel model across three sequential phases: OAT sensitivity sweep to delineate parameter influence and identify valid search boundaries; joint Bayesian optimization within the narrowed parameter space; and empirical evaluation of the resulting closed-loop tracking dynamics.

\subsubsection{OAT Sensitivity Analysis}
\label{ssec:nomoto-oat}

Prior to executing the $14$-dimensional joint Bayesian optimization, an explicit OAT sensitivity analysis was conducted to quantify the relative impact of the $14$ cost-function weights alongside the structural parameters ($N_p$ and the curvature scaling gain $c_\kappa$). Each parameter was evaluated across eleven proportional multipliers spanning $\{0.02, \dots, 50.0\}$ relative to baseline values (discretized into seven levels for $N_p$ and five levels for $c_\kappa$), while holding all unassigned parameters at their nominal baselines. A total of $167$ evaluations were executed, with all runs successfully returning valid closed-loop trajectories.

The complete sweep of all sixteen parameters is plotted in Figure~\ref{fig:nomoto-sensitivity-oat} of \ref{app:oat-sweep}, and Table~\ref{tab:nomoto-sensitivity-top} ranks them by the normalized sensitivity $S_j$ of Eq.~\eqref{eq:sensitivity-def}. Four parameters dominate the response: $c_\kappa$, $Q_r$, $Q_\delta$ and $Q_{e_y}$ exceed $4000\%$, whereas every other parameter stays at or below about $1000\%$. The ancillary state weights $Q_{\mathrm{anc},r}$, $Q_{\mathrm{anc},e_y}$ and $Q_{\mathrm{anc},e_\psi}$ leave $e_{y,\max}$ close to the baseline over most of the sweep and degrade it only at the largest multipliers (Figure~\ref{fig:nomoto-sensitivity-oat}).

\begin{table}[htbp]
\centering
\footnotesize
\renewcommand{\arraystretch}{0.8}
\setlength{\aboverulesep}{0.2ex}
\setlength{\belowrulesep}{0.3ex}
\setlength{\tabcolsep}{4pt}
\caption{Parameter sensitivity ranking derived from the OAT sweep on the matched Nomoto plant.}
\label{tab:nomoto-sensitivity-top}
\begin{tabular}{lrlcrl}
\toprule
Parameter & Sensitivity & Direction & Hit Boundary & Best $e_{y,\max}$ & Recommended Range \\
\midrule
$c_\kappa$ & 20585.2\% & Decrease & Yes & 0.14~m & $[1.00, 1.50]$ \\
$Q_r$ & 6777.5\% & Decrease & Yes & 0.84~m & $[0.0067, 0.060]$ \\
$Q_\delta$ & 5109.2\% & Decrease & Yes & 0.53~m & $[0.036, 0.326]$ \\
$Q_{e_y}$ & 4214.4\% & Increase & Yes & 0.32~m & $[417, 3750]$ \\
$R_{\mathrm{anc},\dot\delta}$ & 1046.0\% & Non-monotonic & No & 0.08~m & $[13.3, 119.7]$ \\
$Q_{\mathrm{anc},\delta}$ & 928.1\% & Decrease & Yes & 0.08~m & $[0.036, 0.326]$ \\
$Q_{e_\psi}$ & 417.6\% & Increase & Yes & 0.53~m & $[16.7, 150]$ \\
$R_{\dot\delta}$ & 267.1\% & Decrease & Yes & 0.07~m & $[0.027, 0.239]$ \\
$N_p$$^{a}$ & 177.0\% & Non-monotonic & No & 0.07~m & $[40, 80]$ \\
$Q_{\mathrm{anc},r}$ & 85.3\% & Non-monotonic & No & 0.14~m & $[0.033, 0.30]$ \\
$Q_{\mathrm{anc},e_y}$ & 42.9\% & Decrease & Yes & 0.14~m & $[0.167, 1.50]$ \\
$Q_{\mathrm{anc},u}$ & 41.7\% & Non-monotonic & No & 0.11~m & $[4.40, 39.6]$ \\
$R_{\mathrm{anc},\Delta n}$ & 41.7\% & Non-monotonic & No & 0.11~m & $[0.503, 4.53]$ \\
$Q_{\mathrm{anc},e_\psi}$ & 35.3\% & Decrease & Yes & 0.14~m & $[0.0067, 0.060]$ \\
$R_{\Delta n}$ & 34.7\% & Non-monotonic & No & 0.10~m & $[10.1, 90.6]$ \\
$Q_u$ & 12.5\% & Non-monotonic & No & 1.08~m & $[0.11, 0.99]$ \\
\bottomrule
\end{tabular}

\raggedright\footnotesize $^{a}$ In the $N_p$ sweep the control horizon was set to $N_c=N_p/4$; baseline $e_{y,\max}=0.145$~m.
\end{table}

Nine of the sixteen parameters—specifically $c_\kappa$, $Q_r$, $Q_\delta$, $Q_{e_y}$, $Q_{\mathrm{anc},\delta}$, $Q_{e_\psi}$, $R_{\dot\delta}$, $Q_{\mathrm{anc},e_y}$, and $Q_{\mathrm{anc},e_\psi}$—reported boundary convergence (\texttt{hit\_boundary = True} in Table~\ref{tab:nomoto-sensitivity-top}). This indicates that their optimum within the sweep occurred at the extreme threshold of the tested range, implying that the identified bounds constitute a localized search interval rather than a fully bracketed interior minimum. Conversely, the remaining seven parameters ($R_{\mathrm{anc},\dot\delta}$, $N_p$, $Q_{\mathrm{anc},r}$, $Q_{\mathrm{anc},u}$, $R_{\mathrm{anc},\Delta n}$, $R_{\Delta n}$, $Q_u$) demonstrated non-monotonic tracking characteristics with distinct interior minima.

\subsubsection{Bayesian Optimization}
\label{ssec:bo-nomoto}

Utilizing the search intervals bounded by the OAT sensitivity sweeps, a $14$-dimensional joint Bayesian optimization was executed on the matched Nomoto plant with fixed $c_\kappa = 1$. The optimization process was warm-started at the logarithmic midpoint of the bounded space (the first evaluation, $n=1$, returned $e_{y,\max} = 0.973$~m with a \texttt{QP\_UNSTABLE} flag) and completed $76$ function evaluations. Iterations $n \in \{1, 2, 7, 10\text{--}17, 20, 21, 24\text{--}27, 56\}$ triggered numerical instability flags (\texttt{QP\_UNSTABLE}) and were discarded, yielding $58$ valid closed-loop trajectories ($76.3\%$ success rate).

The best-performing parameter set ($n=30$) achieved a peak tracking error of $e_{y,\max} = 0.0414$~m:
\begin{align*}
  \bm{Q}_\text{path} &= \mathrm{diag}(416.668,\ 16.667,\ 0.00826,\ 0.0618,\ 0.2057), \\
  \bm{R}_\text{mpc} &= \mathrm{diag}(0.1383,\ 90.600), \\
  \bm{Q}_\mathrm{anc} &= \mathrm{diag}(2.624,\ 0.0212,\ 0.0658,\ 0.0859,\ 12.629), \\
  \bm{R}_\mathrm{anc} &= \mathrm{diag}(97.91,\ 0.5033).
\end{align*}
The five best-performing evaluations are listed in Table~\ref{tab:nomoto-bo-top5}.

\begin{table}[htbp]
\renewcommand{\arraystretch}{0.8}
\setlength{\aboverulesep}{0.2ex}
\setlength{\belowrulesep}{0.3ex}
\setlength{\tabcolsep}{4pt}
\centering
\caption{Top five Bayesian optimization evaluations on the matched Nomoto plant (out of 76 total iterations).}
\label{tab:nomoto-bo-top5}
\begin{tabular}{rrrrrr}
\toprule
Rank & $e_{y,\max}$ [m] & $Q_{e_y}$ & $Q_{e_\psi}$ & $Q_r$ & $Q_\delta$ \\
\midrule
1 & 0.0414 & 416.67 & 16.667 & 0.00826 & 0.06178 \\
2 & 0.0506 & 416.67 & 16.667 & 0.00721 & 0.03627 \\
3 & 0.0510 & 416.67 & 16.667 & 0.0600 & 0.03627 \\
4 & 0.0511 & 416.67 & 16.667 & 0.01652 & 0.03627 \\
5 & 0.0514 & 416.67 & 16.667 & 0.03335 & 0.03627 \\
\bottomrule
\end{tabular}
\end{table}

The Bayesian optimum is consistent with the directional trends identified by the OAT analysis. $Q_{e_y}$ and $Q_{e_\psi}$ were both increased by the same factor of $16.667$ relative to their baselines, suggesting that the two curvature-feedforward terms of Eq.~\eqref{eq:fdm-decomposition} are balanced in a fixed proportion. Conversely, $Q_r$ and $Q_\delta$ were reduced by factors of approximately $121$ and $88$, respectively, while $Q_u$ settled within the interior of its non-monotonic response range. The optimized $Q_\delta = 0.0618$ lies below the lowest value evaluated in the OAT sweep (a reduction by a factor of $50$, $e_{y,\max} = 0.527$~m), indicating that boundary hits in the OAT analysis identify the direction of improvement, which a widened Bayesian search range can then exploit.

\subsubsection{Closed-Loop Verification of the Best-Performing Set}
\label{ssec:nomoto-result-analysis}

The best-performing parameter set from Bayesian optimization was re-evaluated in a standalone closed-loop simulation to confirm trajectory reproduction and analyze transient dynamic behavior. Because the plant is the nominal model itself and no wind, current, waves or measurement noise is applied, the matched-plant result is an idealized check of the formulation, not a realistic performance figure; the MMG results of Section~\ref{ssec:mmg-mismatch} are the meaningful ones, and they too are free of disturbances and noise.

\newsavebox{\bxA}\newsavebox{\bxB}
\newlength{\hfig}\newlength{\wfigA}\newlength{\wfigB}
\sbox{\bxA}{\includegraphics{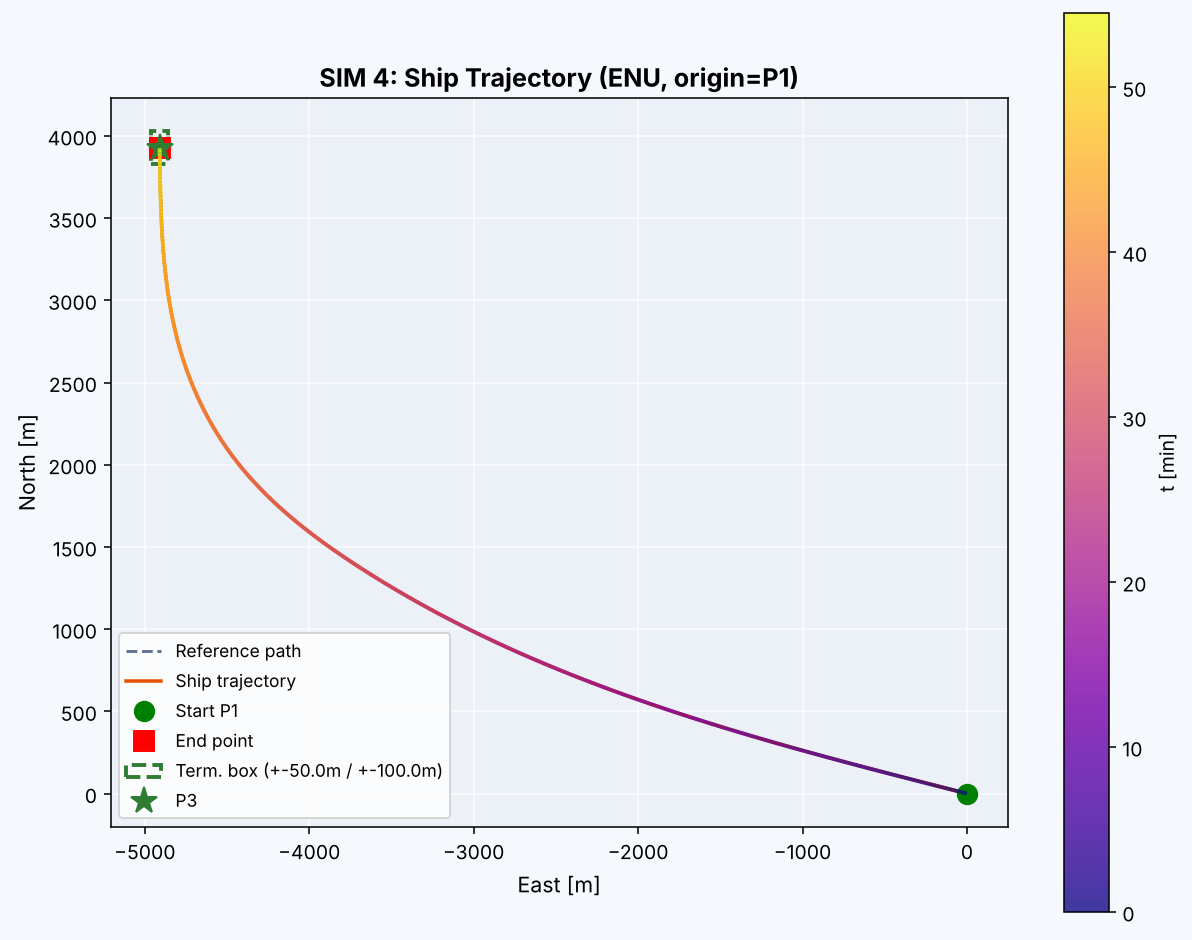}}
\sbox{\bxB}{\includegraphics{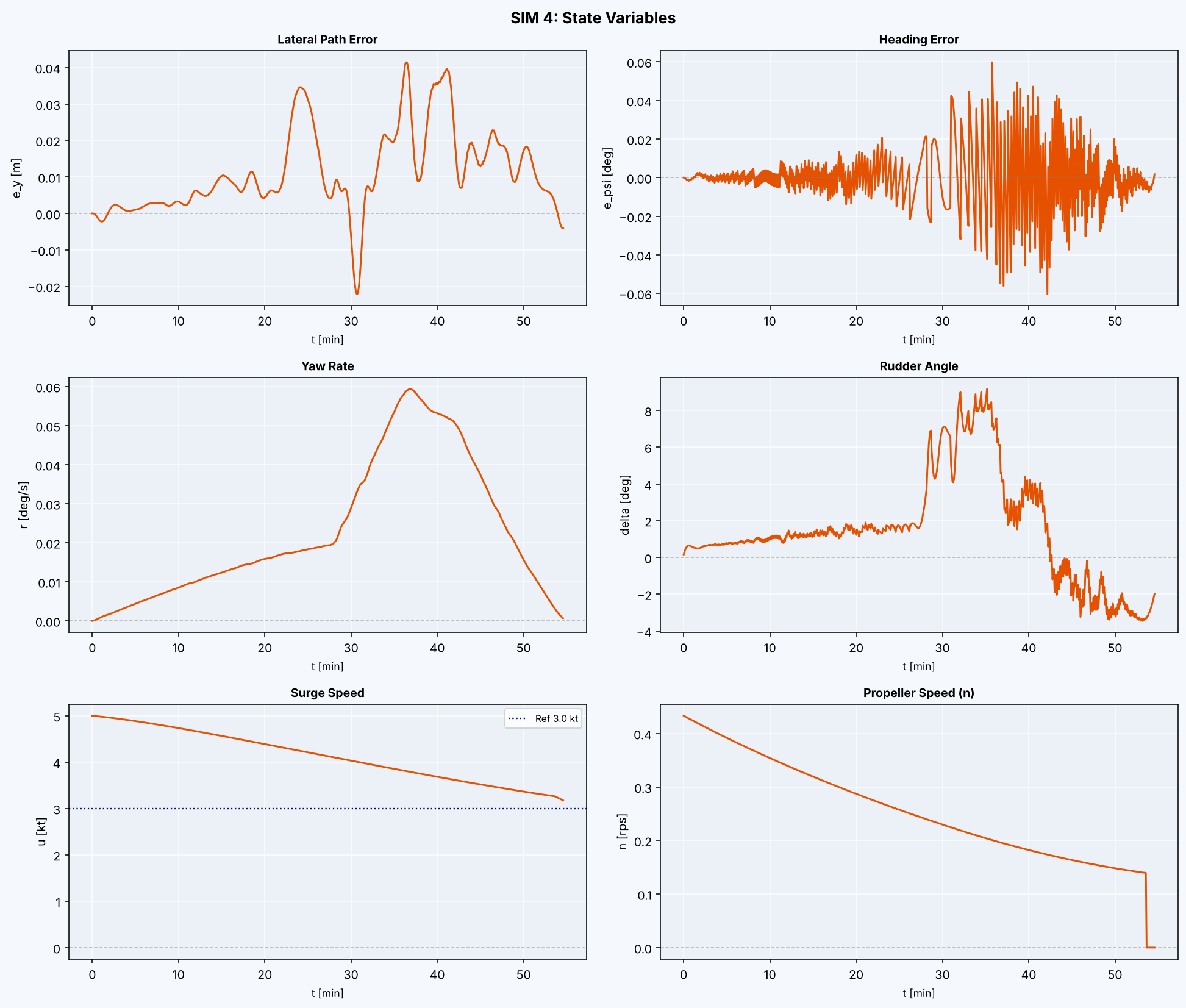}}
\setlength{\hfig}{\fpeval{0.96*\textwidth/(\wd\bxA/\ht\bxA+\wd\bxB/\ht\bxB)}pt}
\setlength{\wfigA}{\fpeval{\hfig*\wd\bxA/\ht\bxA}pt}
\setlength{\wfigB}{\fpeval{\hfig*\wd\bxB/\ht\bxB}pt}
\begin{figure*}[tp]
    \centering
    \begin{subfigure}[t]{\wfigA}
        \centering
        \includegraphics[width=\linewidth]{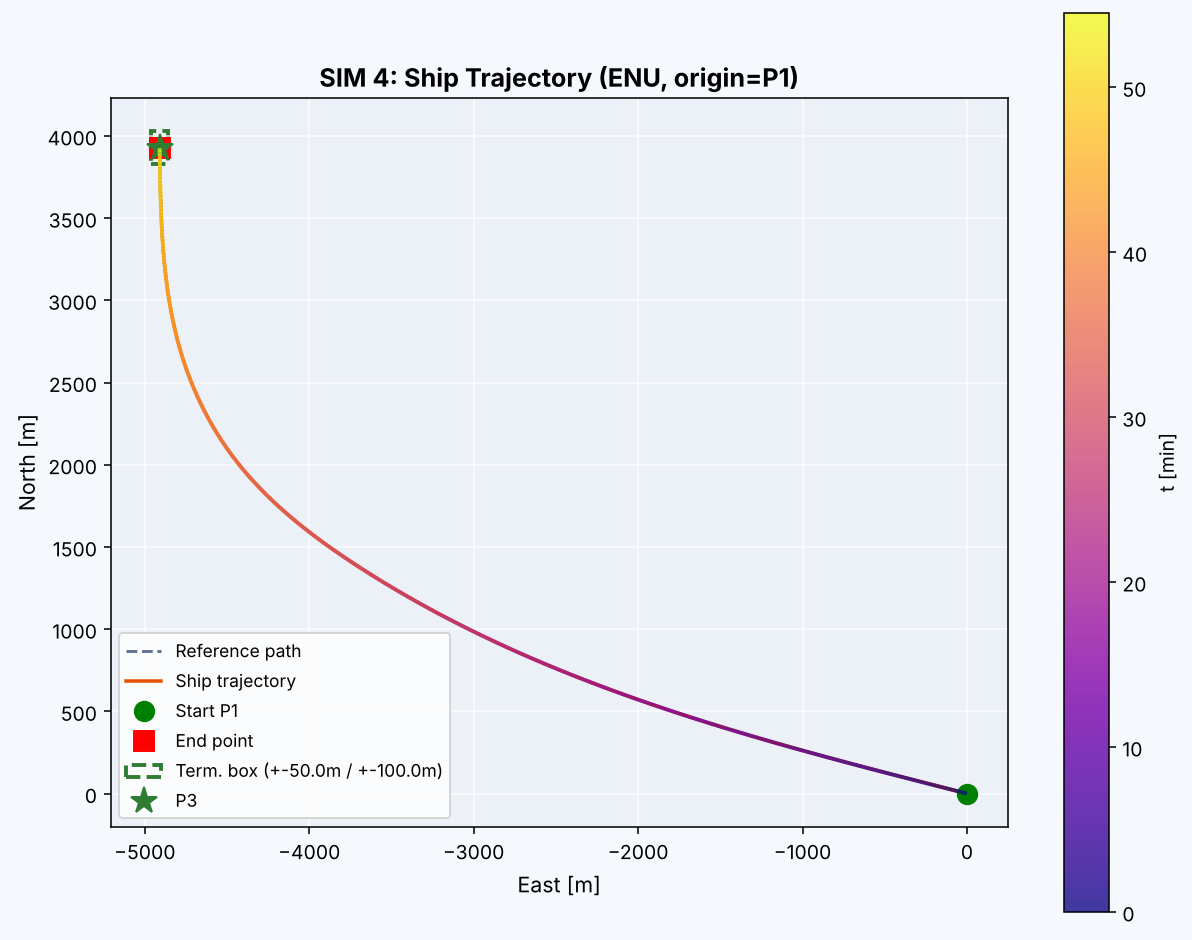}
        \caption{Closed-loop trajectory in ENU coordinates (origin at $P_1$).}
        \label{fig:nomoto-sim4-trajectory}
    \end{subfigure}
    \hfill
    \begin{subfigure}[t]{\wfigB}
        \centering
        \includegraphics[width=\linewidth]{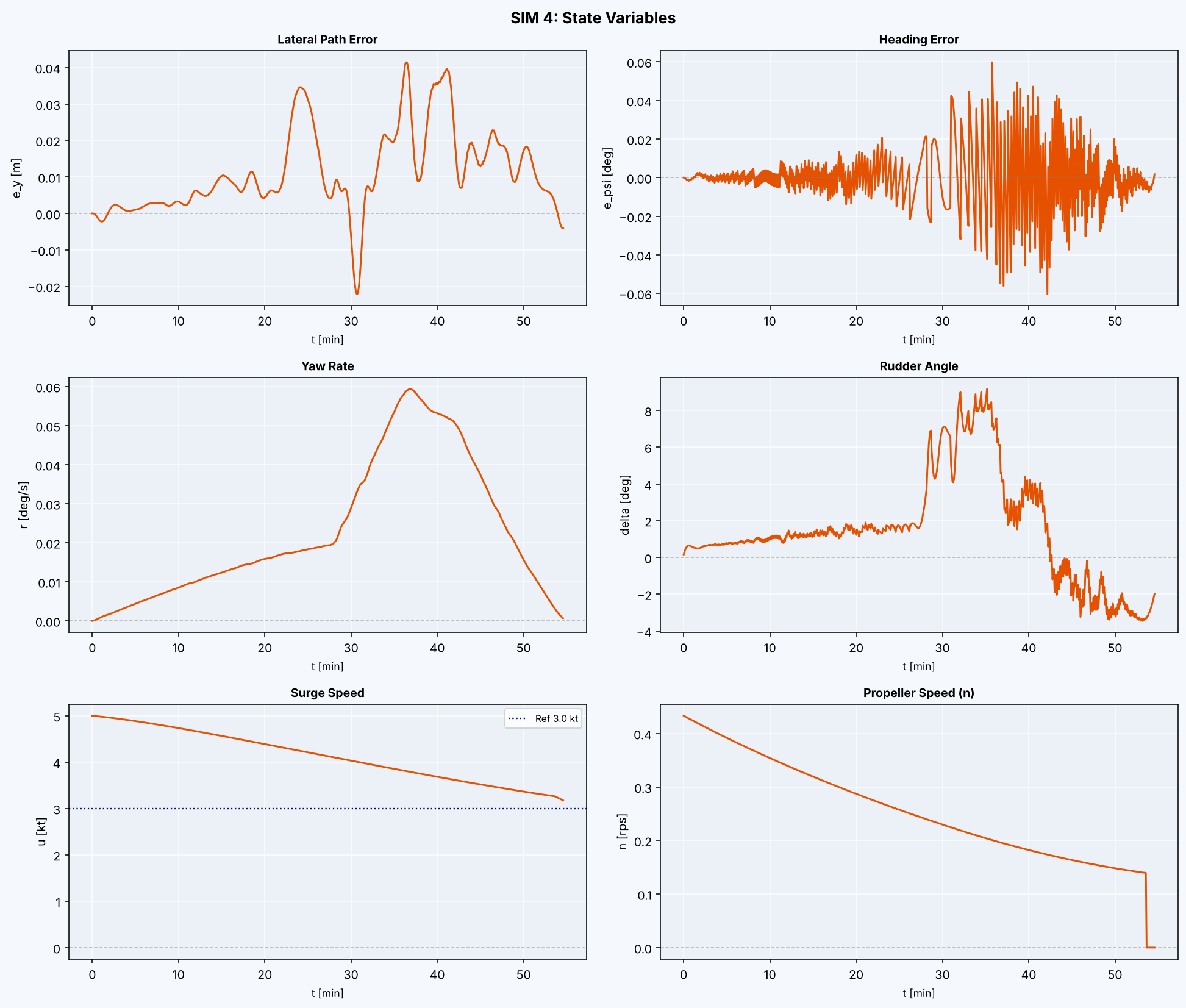}
        \caption{State time-series}
        \label{fig:nomoto-sim4-states}
    \end{subfigure}
    \caption{Closed-loop results for the matched Nomoto plant under the best-performing BO parameter set.}
    \label{fig:nomoto-sim4}
\end{figure*}

The standalone verification run replicated the optimized metric ($e_{y,\max} = 0.0414$~m occurring at $t = 36.4$~min). As shown in Figure~\ref{fig:nomoto-sim4-trajectory}, the vessel follows the reference trajectory smoothly from $P_1$ through $P_3$ without significant spatial overshoot, returning to a residual cross-track displacement of $e_y = -0.0040$~m at the conclusion of the $54.6$-minute simulation.

Inspection of control actions (Figure~\ref{fig:nomoto-sim4-states}) reveals a localized high-frequency rudder chattering phenomenon concealed by scalar spatial metrics. Rudder angle oscillations remain mild during the initial phase ($t < 20$~min, $\mathrm{std}$ $= 0.326^\circ$), but escalate significantly between $t \approx 29\text{--}46$~min ($\mathrm{std} = 3.342^\circ$, representing a $10.3$-fold increase in standard deviation, with peak excursions bounded between $-3.25^\circ$ and $+9.17^\circ$). Across the total trajectory, the step-to-step rudder rate $\Delta\delta$ flips sign on $63.3\%$ of control steps ($414$ out of $654$ steps). Heading error $e_\psi$ exhibits coupled oscillations reaching $\pm0.06^\circ$ over the same window, registering $e_\psi = 0.018^\circ$ at peak cross-track error $e_{y,\max}$.

This behavior matches the low-damping mechanism expected from the OAT results (Table~\ref{tab:nomoto-sensitivity-top}), manifesting as a low yaw-rate damping artifact: the BO optimum selected $Q_r = 0.00826$ (near the lower end of its recommended range $[0.0067, 0.060]$, far below the baseline value of $1.0$), driving the controller toward a reduced yaw-rate damping regime. The chattering is not caused by the solver: re-solving the same closed loop with an exact active-set QP solver gives $e_{y,\max}=0.033$~m with a similar rudder oscillation.

Conversely, surge velocity $u$ and propeller speed $n$ remain completely decoupled from rudder chattering. Surge speed declines linearly from $5.00$~kt to $3.17$~kt ($r = -1.000$ correlation with time), accurately tracking the commanded speed ramp (Section~\ref{sssec:scenario}). Commanded propeller speed $n$ decreases smoothly from $0.433$~rps to zero without reversals, owing to channel decoupling (Section~\ref{sec:influence-factors}); because $H_{m,k,u\,\dot\delta} = 0$ identically, low yaw damping $Q_r$ cannot destabilize the propulsion increment $\Delta n^\ast$, which remains dictated by speed tracking error $\Gamma_{\Delta n\,u}\,u_\text{err}$.

While single-objective minimization of $e_{y,\max}$ yields exceptional spatial tracking, it permits rapid actuator oscillations because control effort is unpenalized. Implementing multi-objective formulations (Section~\ref{ssec:opt-strategy}) that penalize control derivative energy or high-frequency chattering~\cite{gharib2021multiobjective} is necessary before field deployment, trading marginal tracking accuracy for smooth actuation within $Q_r$'s recommended bounds ($[0.0067, 0.060]$).

\subsubsection{Empirical Confirmation: Curvature Feedforward Dominance}
\label{sec:curvature-dominance}

Section~\ref{ssec:mismatch-mechanism} predicted that curvature feedforward $\bm{U}_{D_m}$ should dominate direct state feedback $\bm{U}_{x_0}$ as the primary driver of cross-track tracking accuracy for a hull of this class. This subsection tests that prediction against the closed-loop Nomoto-plant trajectory analyzed above.

Table~\ref{tab:gmx0-dm-ratio} reports the root-mean-square (RMS) magnitude of $\bm{D}_m$ relative to the total unforced error $\bm{E}_0 \approx \bm{G}_m \bm{x}_0 + \bm{D}_m$, evaluated across 132 sampling points (every fifth control step) along this trajectory, categorized by local path curvature relative to the maximum curvature $\kappa_{\max}$.

\begin{table}[htbp]
\centering
\renewcommand{\arraystretch}{0.8}
\setlength{\aboverulesep}{0.2ex}
\setlength{\belowrulesep}{0.3ex}
\setlength{\tabcolsep}{4pt}
\caption{Relative magnitude of the curvature disturbance vector $\bm{D}_m$ compared to $\bm{G}_m \bm{x}_0$, binned by local path curvature.}
\label{tab:gmx0-dm-ratio}
\begin{tabular}{lrrl}
\toprule
Curvature bin & $n$ & $\bm{D}_m$ fraction of $\bm{E}_0$ (mean) & Range \\
\midrule
Low ($|\kappa|<10\%\,\kappa_{\max}$) & 26 & $39.2\%$ & $25.7$--$43.0\%$ \\
Mid ($10$--$50\%\,\kappa_{\max}$) & 66 & $45.9\%$ & $26.5$--$60.0\%$ \\
High ($>50\%\,\kappa_{\max}$) & 40 & $41.0\%$ & $34.8$--$51.9\%$ \\
Overall average & 132 & $43.1\%$ & -- \\
\bottomrule
\end{tabular}
\end{table}

 The proportion of $\bm{D}_m$ within $\bm{E}_0$ stays between about $39\%$ and $46\%$ in all curvature bins ($43.1\%$ overall) and does not increase monotonically with curvature; because $N_p T_s$ spans $1.8$--$3.1$~km, even a point on a straight segment previews part of the next turn, so $\bm{D}_m$ is already substantial before the turn. During critical maneuvering phases, $\bm{G}_m \bm{x}_0$ and $\bm{D}_m$ exhibit comparable magnitudes, so that $\bm{U}_{D_m}$ is comparable in size to $\bm{U}_{x_0}$ while being dominant in its effect on tracking accuracy, consistent with the prediction of Section~\ref{ssec:mismatch-mechanism}. The wide intra-bin range ($26.5$--$60.0\%$ in the mid-curvature bin) reflects a smooth spatial transition rather than a discrete regime shift.

These findings indicate that the deployed controller operates predominantly as a curvature-feedforward structure supported by feedback regulation: $\bm{U}_{D_m}$ supplies anticipatory steering control, $\bm{U}_{x_0}$ provides yaw-rate damping alongside small $e_y$ corrections (Eq.~\eqref{eq:K-vs-Qey}), and $\bm{U}_\text{ref}$ regulates forward speed via the engine order $\Delta n$. Although classical guidance schemes (e.g., Pure Pursuit or Stanley) could achieve path tracking in similar environments, the MPC framework provides multivariable advantages including explicit enforcement of the actuator-rate constraint ($\dot\delta_{\max}$) in the optimization, systematic trade-offs between tracking precision and control effort, predictive curvature preview, and coupled speed-steering optimization.

A related question is whether the balance between $\bm{U}_{D_m}$ and $\bm{U}_{x_0}$ can be re-allocated by tuning $\bm{Q}_s$ and $\bm{R}_s$. Consider the ratio of the gradient terms that drive the two components,
\begin{equation}
  \frac{\|\bm{f}_{D_m}\|}{\|\bm{f}_{x_0}\|}
  = \frac{\|\bm{H}_m^T\bar{\bm{Q}}\bm{D}_m\|}{\|\bm{H}_m^T\bar{\bm{Q}}\bm{G}_m \bm{x}_0\|}.
  \label{eq:ratio}
\end{equation}
The inverse Hessian $\bm{H}^{-1}$ multiplies both terms in the same way and therefore does not enter this ratio; both gradient terms are formed by the same projection operator $\bm{H}_m^T\bar{\bm{Q}}$, so their relative size is set mainly by the curvature geometry acting through $\bm{D}_m$ and by the plant structure acting through $\bm{G}_m\bm{x}_0$, in particular the near-zero gain $A_{d,r\delta}$ of Eq.~\eqref{eq:Ad-Bd-approx}. Increasing $Q_{e_y}$ therefore amplifies $\bm{f}_{D_m}$ and $\bm{f}_{x_0}$ together, enlarging the total control action $\bm{U}^\ast=\bm{U}_{x_0}+\bm{U}_{D_m}$ and reducing tracking error substantially, without shifting the balance appreciably toward feedback. Re-balancing requires altering the underlying system structure rather than the cost weights.

Table~\ref{tab:hm-dm-products} tabulates $H_{m,k,e_y\,\dot\delta}$, $D_{m,k,e_y}$, and their product at representative horizon steps, drawn from the closed-loop state at the maximum path curvature ($t=36.58$~min) in normalized units, confirming that both factors grow with $k$ and that their product -- and hence term (A) of Eq.~\eqref{eq:fdm-decomposition} -- is concentrated in the late horizon.

\begin{table}[htbp]
\centering
\caption{$H_{m,k,e_y\,\dot\delta}$, $D_{m,k,e_y}$, and their product over the prediction horizon ($N_p=240$, closed-loop state at maximum curvature, normalized units; multiply $H$ by $1224$ for m\,(rad/s)$^{-1}$).}
\label{tab:hm-dm-products}
\begin{tabular}{rrrr}
\toprule
$k$ & $H_{m,k,e_y\,\dot\delta}$ & $D_{m,k,e_y}$ & Product \\
\midrule
0 & $7.9\times10^{-7}$ & $-0.00051$ & $\approx 0$ \\
40 & $1.95\times10^{-1}$ & $-0.832$ & $-1.62\times10^{-1}$ \\
100 & $2.68$ & $-4.828$ & $-1.29\times10^{1}$ \\
239 & $2.90\times10^{1}$ & $-20.73$ & $-6.02\times10^{2}$ \\
\bottomrule
\end{tabular}
\end{table}

Table~\ref{tab:fdm-qey} confirms that term (A) exhibits strict, \emph{exact} linear scaling with respect to $Q_{e_y}$ at this pre-inversion stage.

\begin{table}[htbp]
\renewcommand{\arraystretch}{0.8}
\setlength{\aboverulesep}{0.2ex}
\setlength{\belowrulesep}{0.3ex}
\setlength{\tabcolsep}{4pt}
\centering
\caption{$f_{D_m,\dot\delta}$ decomposition versus $Q_{e_y}$ at the pre-inversion stage ($N_p=240$, other weights at the Nomoto-plant Bayesian optimum, $Q_{e_\psi}=16.667$).}
\label{tab:fdm-qey}
\begin{tabular}{rrrr}
\toprule
$Q_{e_y}$ & (A) & (B) & A/$Q_{e_y}$ \\
\midrule
1 & $-2.79\times10^{4}$ & $-1.89\times10^{5}$ & $-27923.2$ \\
100 & $-2.79\times10^{6}$ & $-1.89\times10^{5}$ & $-27923.2$ \\
10000 & $-2.79\times10^{8}$ & $-1.89\times10^{5}$ & $-27923.2$ \\
\bottomrule
\end{tabular}
\end{table}

This strict linearity is modulated upon multiplication by the inverse Hessian matrix $-\bm{H}^{-1}$ (Section~\ref{ssec:optimal-control-law-decomp}). Table~\ref{tab:post-inversion} traces this same parameter sweep through to the resulting control input components $\bm{U}_{D_m}^{(A)}=-\bm{\Gamma}\bm{D}_m^{(e_y\text{ only})}$. The ratio $\bm{U}_{D_m}^{(A)}/Q_{e_y}$ collapses by four orders of magnitude across the evaluated range: because $\bm{H}$ itself embeds $Q_{e_y}$ and expands with it, the actual control input saturates even as $Q_{e_y}$ inflates the raw gradient term $\bm{f}_{D_m}$ without bound. $\bm{U}_{x_0}$ scales concurrently with $\bm{U}_{D_m}$, maintaining a close magnitude balance with opposite sign, and their net sum $\bm{U}^\ast$ remains compact, growing smoothly and without change of sign across the sweep.

\begin{table}[htbp]
\centering
\renewcommand{\arraystretch}{0.8}
\setlength{\aboverulesep}{0.2ex}
\setlength{\belowrulesep}{0.3ex}
\setlength{\tabcolsep}{4pt}
\caption{Parameter sweep of $Q_{e_y}$ from Table~\ref{tab:fdm-qey} evaluated post-inversion ($\bm{H}^{-1}$) to display control-input contributions (normalized units).}
\label{tab:post-inversion}
\begin{tabular}{rrrrr}
\toprule
$Q_{e_y}$ & $\bm{U}_{D_m}^{(A)}$ & $\bm{U}_{D_m}^{(B)}$ & $\bm{U}_{x_0}$ & $\bm{U}^\ast$ \\
\midrule
1 & $+11.621$ & $-6.603$ & $-4.986$ & $+0.032$ \\
500 & $+11.761$ & $-4.968$ & $-6.733$ & $+0.060$ \\
10000 & $+12.067$ & $-1.049$ & $-10.895$ & $+0.124$ \\
\bottomrule
\end{tabular}
\end{table}

To isolate the individual contributions of curvature feedforward ($\bm{U}_{D_m}$) and direct state feedback ($\bm{U}_{x_0}$), the curvature gain is set to $c_\kappa=0$, forcing $\bm{D}_m\equiv\bm{0}$ and $\bm{U}_{D_m}=\bm{0}$ identically. Table~\ref{tab:nomoto-alpha-sweep} compares $e_{y,\max}$ across a $Q_{e_y}$ sweep on the matched Nomoto plant under full actuation ($c_\kappa=1$) versus pure feedback ($c_\kappa=0$).

\begin{table}[htbp]
\centering
\caption{Maximum cross-track error $e_{y,\max}$ versus $Q_{e_y}$ with ($c_\kappa=1$) and without ($c_\kappa=0$) curvature feedforward ($N_p=240$, $N_c=120$, $T_s=5$~s; other weights at the Nomoto-plant Bayesian optimum).}
\label{tab:nomoto-alpha-sweep}
\begin{tabular}{rrr}
\toprule
$Q_{e_y}$ & $e_{y,\max}$ [m], $c_\kappa=1$ & $e_{y,\max}$ [m], $c_\kappa=0$ \\
\midrule
1 & 0.237 & 73.0 \\
100 & 0.065 & 13.6 \\
500 & 0.040 & 9.16 \\
1000 & 0.053 & 8.29 \\
\bottomrule
\end{tabular}

\raggedright\footnotesize With $c_\kappa=1$, $Q_{e_y}=5000$ reaches the convergence limit of the QP solver for the ill-conditioned Hessian (condition number $\sim10^{9}$; five failed QPs and $e_{y,\max}=1.60$~m). The table is therefore limited to $Q_{e_y}\le1000$.
\end{table}
Under pure feedback ($c_\kappa=0$), increasing $Q_{e_y}$ reduces $e_{y,\max}$ by a factor of approximately 9, confirming that the feedback gain $\Gamma_{\dot\delta\,e_y}$ is not strictly zero when integrated over the full prediction horizon (Section~\ref{ssec:feedback-limits}). This channel alone fails to achieve sub-meter tracking precision and does not converge to zero -- consistent with proportional control attempting to reject a persistent curvature-induced bias without integral action. Curvature feedforward accordingly serves as the primary steering mechanism, providing a more than two-order-of-magnitude reduction in tracking error, while direct feedback provides a complementary, secondary corrective effect, confirming the prediction of Section~\ref{ssec:mismatch-mechanism}.

Because the analysis above sets the constraint correction $\bm{U}_c$ of Eq.~\eqref{eq:U-decomposition} to zero, its size for the implemented constrained controller was measured from the QP solutions logged in closed loop. On the Nomoto plant with the optimized weights, an input bound was active somewhere in the control horizon at $36\%$ of the steps, but the applied first input never reached a bound and the difference between the constrained and unconstrained first inputs was negligible. Without curvature feedforward ($c_\kappa=0$), the rudder-rate bound becomes active on the applied first input as $Q_{e_y}$ grows: at $0.3\%$ of the steps for $Q_{e_y}=500$, $18\%$ for $Q_{e_y}=1000$ and $56\%$ for $Q_{e_y}=5000$. In that regime the constrained controller departs from the unconstrained analysis, which further limits what can be obtained by raising $Q_{e_y}$.

\subsection{Parameter Portability and Model--Plant Mismatch on the MMG Plant}
\label{ssec:mmg-mismatch}

This subsection tests whether the parameters tuned on the matched Nomoto plant carry over to the full nonlinear MMG plant, and explains why they do not.

\subsubsection{Direct Transfer of the Nomoto-Optimal Parameters (Baseline)}
\label{ssec:mmg-transfer-failure}

To evaluate parameter portability under model mismatch, the Nomoto-derived best-performing parameter set ($\bm{Q}_\text{path} = \mathrm{diag}(416.668, 16.667, 0.00826, 0.0618, 0.2057)$, $\bm{R}_\text{mpc} = \mathrm{diag}(0.1383, 90.600)$, $c_\kappa = 1$) was applied directly to the full nonlinear MMG plant without recalibration.

\newsavebox{\bxMa}\newsavebox{\bxMb}
\newlength{\hfigM}\newlength{\wfigMa}\newlength{\wfigMb}
\sbox{\bxMa}{\includegraphics{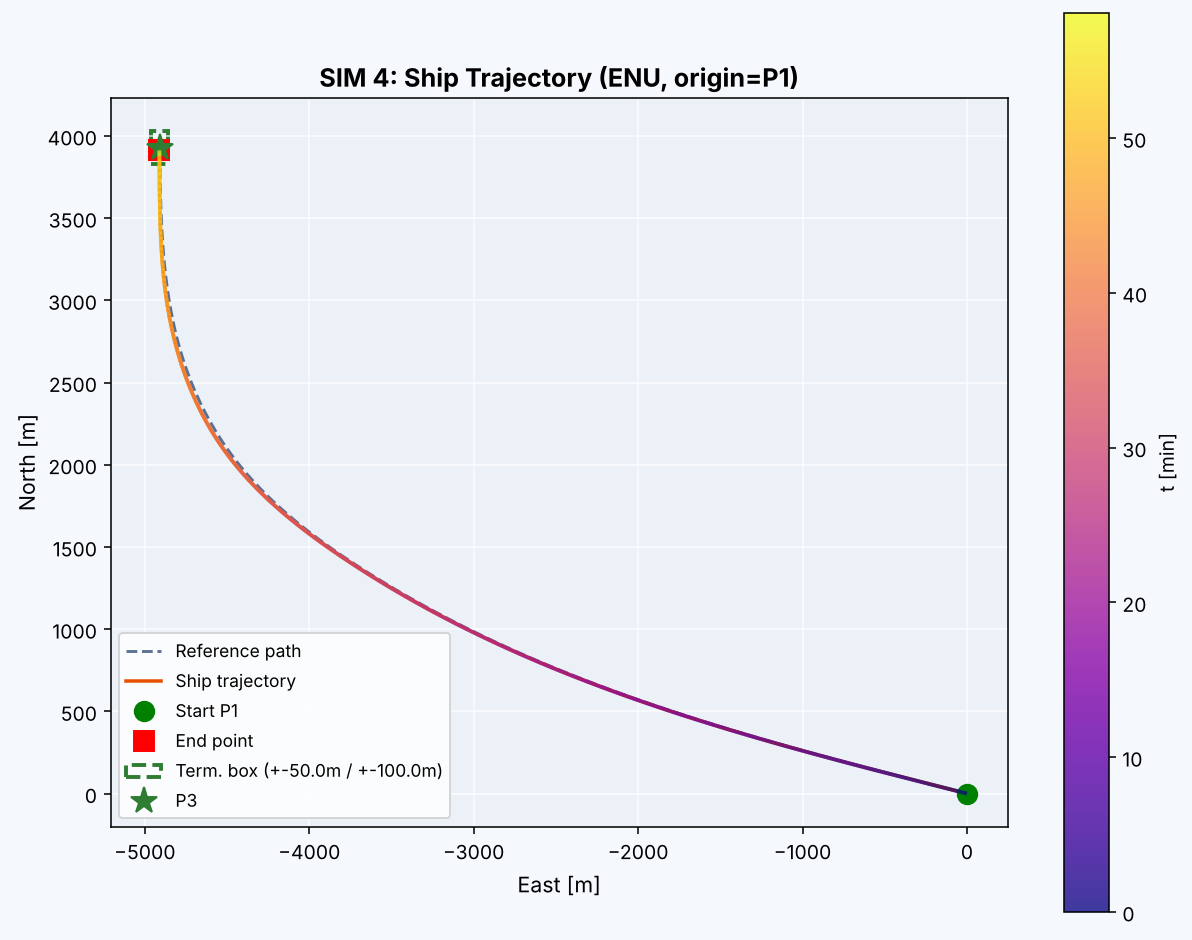}}
\sbox{\bxMb}{\includegraphics{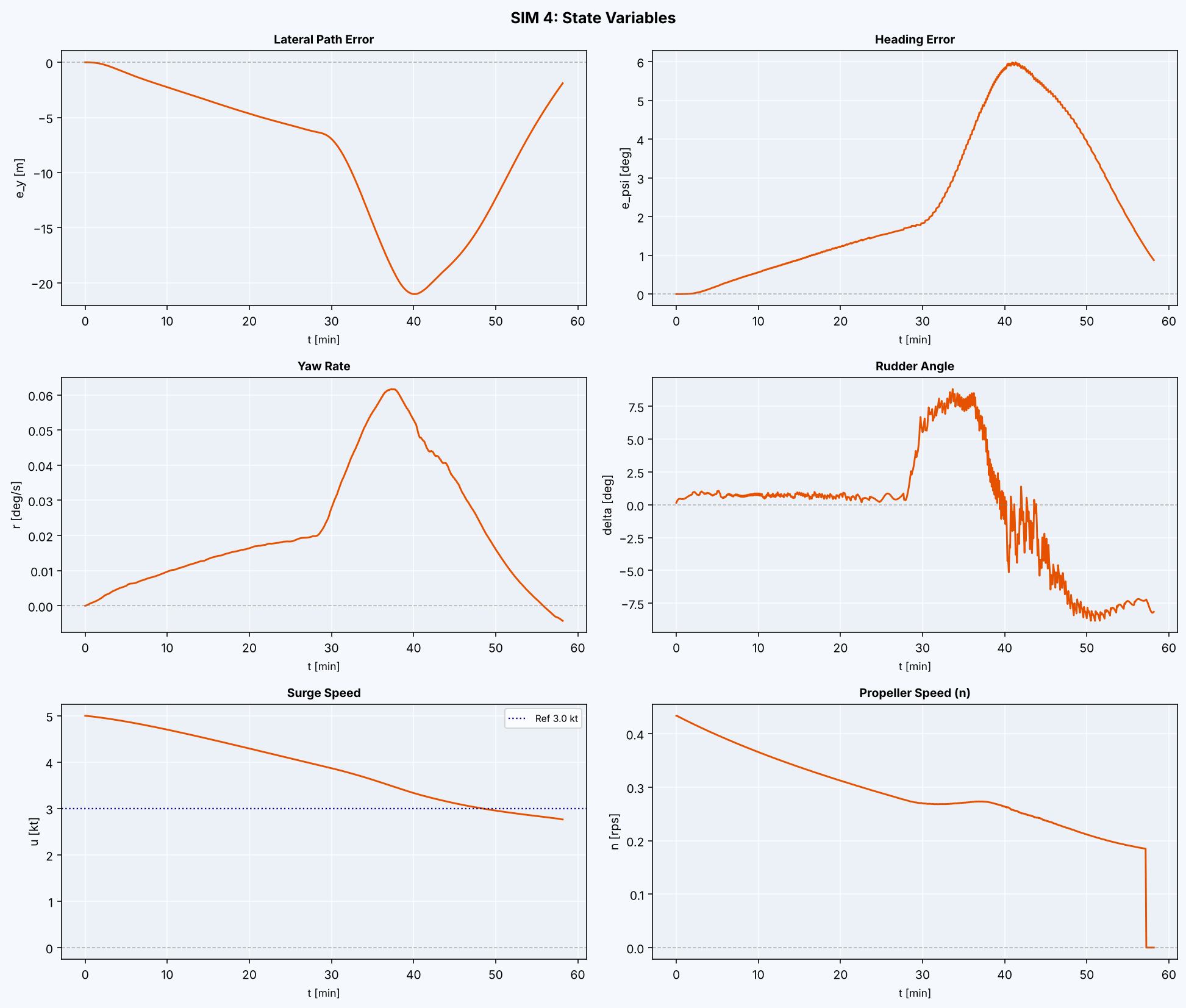}}
\setlength{\hfigM}{\fpeval{0.96*\textwidth/(\wd\bxMa/\ht\bxMa+\wd\bxMb/\ht\bxMb)}pt}
\setlength{\wfigMa}{\fpeval{\hfigM*\wd\bxMa/\ht\bxMa}pt}
\setlength{\wfigMb}{\fpeval{\hfigM*\wd\bxMb/\ht\bxMb}pt}
\begin{figure*}[tp]
    \centering
    \begin{subfigure}[t]{\wfigMa}
        \centering
        \includegraphics[width=\linewidth]{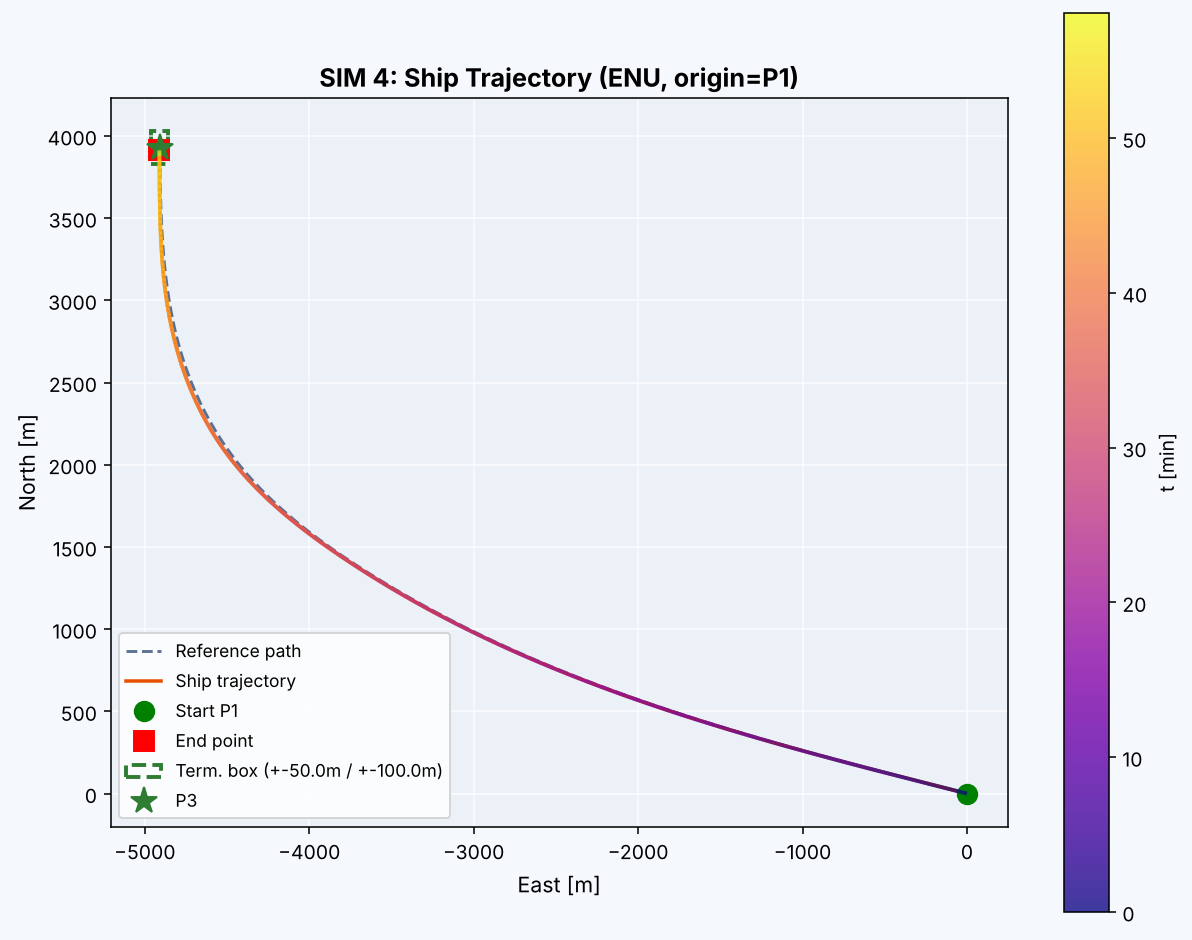}
        \caption{Closed-loop spatial trajectory.}
        \label{fig:mmg-nomoto-params-trajectory}
    \end{subfigure}
    \hfill
    \begin{subfigure}[t]{\wfigMb}
        \centering
        \includegraphics[width=\linewidth]{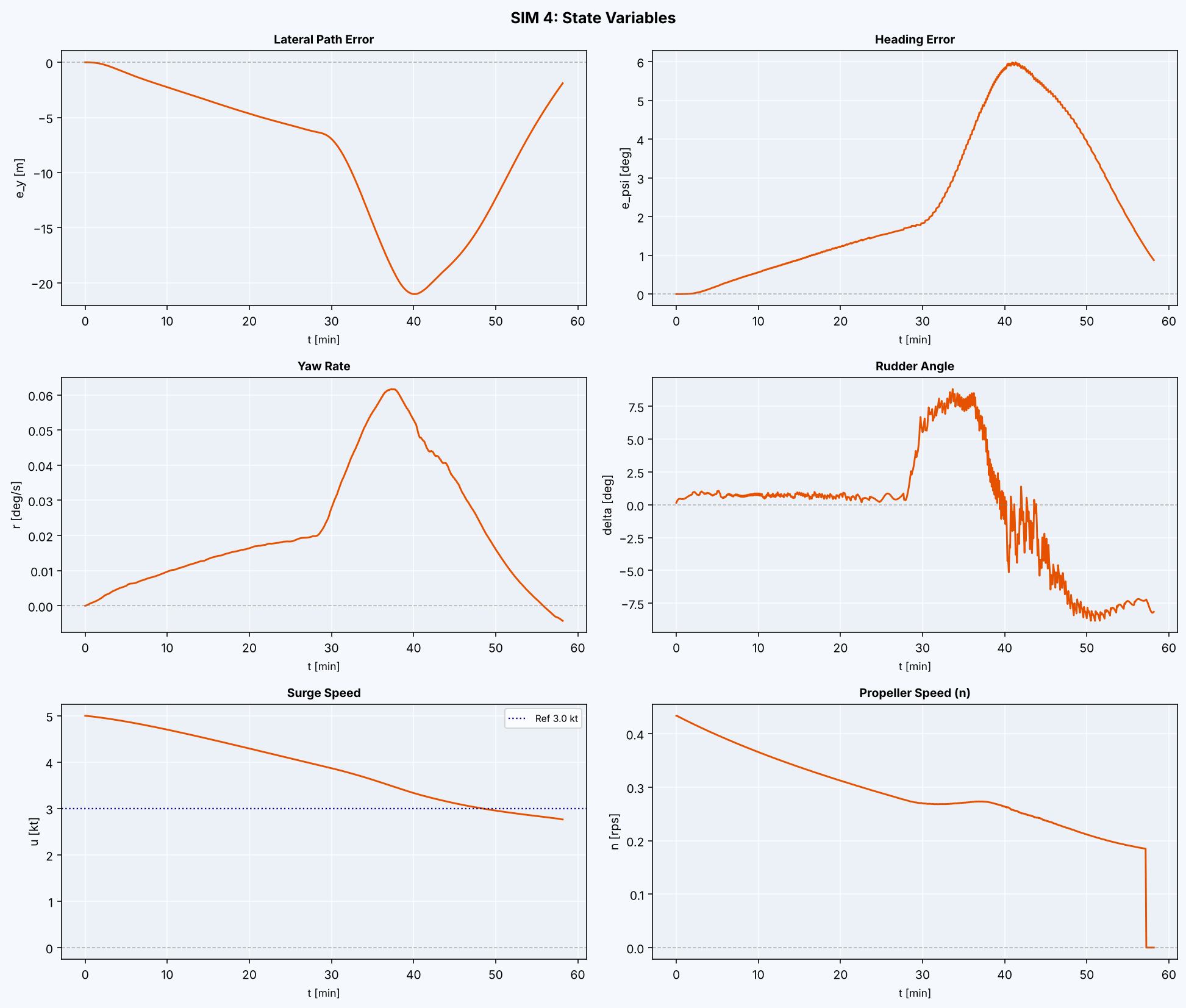}
        \caption{Closed-loop state responses.}
        \label{fig:mmg-nomoto-params-states}
    \end{subfigure}
    \caption{Closed-loop results on the full nonlinear MMG plant under unmodified Nomoto-optimal parameters.}
    \label{fig:mmg-nomoto-params}
\end{figure*}

The trajectory (Figure~\ref{fig:mmg-nomoto-params-trajectory}) exhibits large lateral deviation along curved segments, reaching a peak cross-track error of $e_y = 21.02$~m at $t = 40.08$~min---representing a 508-fold degradation relative to the $0.0414$~m achieved on the matched plant. As the path straightens toward $P_3$, the controller recovers, reducing the cross-track error to $e_y = -1.90$~m ($91.0\%$ error recovery) within the terminal segment. All $699$ QP solves converged successfully (\texttt{solved}). State responses (Figure~\ref{fig:mmg-nomoto-params-states}) reveal that cross-track error correlates strongly with path curvature ($r_\mathrm{P} = 0.978$ across all $699$ samples), demonstrating systematic under-compensation. Heading error $e_\psi$ peaks at $5.98^\circ$ during turning maneuvers before decaying as the yaw rate $r$ stabilizes. The rudder sign-flip rate ($57.1\%$) is of the same order as the matched-plant level ($63.3\%$), confirming that low yaw-rate damping ($Q_r = 0.00826$) induces chattering independently of plant order. These findings demonstrate that parameters calibrated on lower-order models degrade under unmodeled dynamics, underscoring the need for plant-specific OAT screening and Bayesian optimization (Sections~\ref{ssec:mmg-oat} and~\ref{ssec:mmg-bo}).

\subsubsection{Mismatch Mechanism and the Limits of Cost Tuning}
\label{sec:mismatch}

Section~\ref{ssec:mismatch-mechanism} established that $Q_{e_y}$ amplifies the curvature feedforward action $\bm{U}_{D_m}$ through a mechanism that operates independently of the underlying plant, as $\bm{D}_m$ is evaluated solely from the nominal model $(\bm{A}_c,\bm{B}_c,\bm{d}_c)$ and reference trajectory parameters $(\kappa,u_0)$. On the matched Nomoto plant, retuning the cost parameters $\bm{Q}_s$ alone reduces path-tracking errors to sub-meter accuracy (Table~\ref{tab:nomoto-alpha-sweep}, $c_\kappa=1$). On the mismatched MMG plant, the identical cost retuning saturates at $e_{y,\max}=18.0$~m ($c_\kappa=1$). Closing this performance gap requires re-optimizing the curvature feedforward gain $c_\kappa$ jointly with $\bm{Q}_s$, which restores tracking precision to $0.99$~m at $c_\kappa=3$ (Table~\ref{tab:mmg-bo-alpha}, detailed in Section~\ref{ssec:mmg-bo}).

This outcome introduces a distinction regarding the mismatch mechanism of Section~\ref{ssec:mismatch-mechanism}: that mechanism explains \emph{how} $Q_{e_y}$ acts, a purely QP-algebraic property uniform across plants, whereas the resulting tracking accuracy depends on \emph{how faithful} the amplified signal $\bm{D}_m$ is to the true system dynamics. Because $\bm{D}_m$ is generated from the nominal model, it captures the true curvature-induced disturbance only when the nominal model matches the plant -- a condition satisfied by construction for the Nomoto model, but violated for the MMG model, whose sway dynamics and nonlinear resistance are omitted from $(\bm{A}_c,\bm{B}_c,\bm{d}_c)$. Amplifying an imprecise signal remains beneficial because the sign and approximate magnitude of $\bm{D}_m$ offer informative feedforward action, but achievable tracking performance cannot exceed the inherent fidelity of the nominal signal, and remains bounded by the Hessian-driven saturation ($\bm{H}^{-1}$) established in Section~\ref{sec:curvature-dominance}.

This distinction is formalized in
\begin{equation}
  \bm{U}_{D_m} = -\bm{H}^{-1}\underbrace{\bm{H}_m^T\bar{\bm{Q}}}_{\text{depends on }Q_{e_y}}\; \underbrace{\bm{D}_m(c_\kappa)}_{\text{depends on }c_\kappa}.
  \label{eq:UDm-both}
\end{equation}
Equation~\eqref{eq:UDm-both} shows that $Q_{e_y}$ scales the gain matrix applied \emph{to} $\bm{D}_m$ without modifying the disturbance vector itself, whereas $c_\kappa$, entering directly through $d_{c,e_\psi}=-c_\kappa\kappa u_0$, alters the internal information content of the amplified signal -- a structural adaptation rather than a cost-function tuning exercise, discussed further in the Conclusion. The remaining residual error of $0.99$~m ($\approx24\times$ higher than the matched-plant optimum) stems from unmodeled physical phenomena that $c_\kappa$ cannot compensate for, most notably the sway-induced displacement absent from the reduced state vector, which the drift-angle analysis of Section~\ref{ssec:qepsi-reversal} identifies as the most likely main contributor; nonlinear resistance and propeller--rudder interaction are also omitted and may contribute. Fully eliminating this error necessitates a structural plant-model enhancement rather than further scalar cost manipulation, as discussed in the Conclusion.

\subsection{Parameter Re-Optimization and Mechanistic Analysis on the MMG Plant}
\label{ssec:mmg-reopt}

Having shown that the Nomoto-optimal parameters do not transfer, this subsection re-tunes the controller on the MMG plant with the same sensitivity-then-Bayesian procedure, verifies the resulting optimum in closed loop, and analyzes why the optimal weights and the residual error differ from those of the matched plant.

\subsubsection{One-at-a-Time Sensitivity Analysis on the MMG Plant}
\label{ssec:mmg-oat}

An OAT sensitivity analysis was re-executed on the MMG plant, preceded by a sampling time ($T_s$) sweep to re-validate real-time feasibility. Nine candidate intervals for $T_s$ were evaluated with $N_p$ and $N_c$ scaled to keep prediction horizon length $N_p T_s$ constant. For $T_s = 2$~s and $3$~s, the closed loop diverges ($e_{y,\max} = 1025.0$~m and $973.1$~m). This divergence is not a real-time effect: the simulation applies each command without computational delay, and the worst-case step execution time at $T_s=3$~s ($0.79$~s) is well within the sampling interval. Its cause has not been isolated; a likely contributor is the longer horizon ($N_p=600$ and $400$) required to keep $N_pT_s$ constant, which worsens the conditioning of the condensed QP. All sampling intervals $T_s \ge 5$~s maintain real-time feasibility, with $T_s = 5$~s achieving the lowest peak error ($e_{y,\max} = 36.77$~m).

With $T_s = 5$~s retained, the baseline peak error is $e_{y,\max} = 36.8$~m. The full sweep over all fifteen evaluated parameters is plotted in Figure~\ref{fig:mmg-sensitivity-oat} of \ref{app:oat-sweep-mmg}, and Table~\ref{tab:mmg-sensitivity-top} ranks them by the normalized sensitivity $S_j$ of Eq.~\eqref{eq:sensitivity-def}. Compared with the matched plant, the weights that dominated there respond very differently: $Q_r$ falls to $12.3\%$, whereas $Q_{e_\psi}$ ($95.2\%$), $Q_{e_y}$ ($72.1\%$), $R_{\dot\delta}$ ($56.6\%$) and $Q_\delta$ ($42.8\%$) lead among the weights. The sensitivity of $N_p$ ($1369.3\%$) is produced by a single truncation outlier at $N_p = 20$ ($538.3$~m) rather than by a gradual trend, since $(538.3 - 34.8)/36.8 \approx 1369\%$.

\begin{table}[htbp]
\centering
\footnotesize
\renewcommand{\arraystretch}{0.8}
\setlength{\aboverulesep}{0.2ex}
\setlength{\belowrulesep}{0.3ex}
\setlength{\tabcolsep}{4pt}
\caption{Parameter sensitivity ranking derived from OAT analysis on the MMG plant.}
\label{tab:mmg-sensitivity-top}
\begin{tabular}{lrllrl}
\toprule
Parameter & Sensitivity & Direction & Hit Boundary & Best $e_{y,\max}$ & Recommended Range \\
\midrule
$N_p$$^{a}$ & 1369.3\% & Non-monotonic & No & 34.84~m & $[60, 120]$ \\
$Q_{e_\psi}$ & 95.2\% & Decrease & Yes & 35.31~m & $[0.0067, 0.060]$ \\
$Q_{e_y}$ & 72.1\% & Increase & Yes & 22.52~m & $[417, 3750]$ \\
$R_{\dot\delta}$ & 56.6\% & Increase & Yes & 18.47~m & $[66.5, 598.5]$ \\
$Q_\delta$ & 42.8\% & Non-monotonic & No & 29.60~m & $[0.036, 0.326]$ \\
$R_{\mathrm{anc},\dot\delta}$& 26.5\% & Non-monotonic & No & 31.16~m & $[0.067, 0.599]$ \\
$Q_{\mathrm{anc},\delta}$ & 16.5\% & Non-monotonic & No & 32.66~m & $[36.3, 326]$ \\
$Q_{\mathrm{anc},e_y}$ & 14.4\% & Increase & Yes & 31.79~m & $[417, 3750]$ \\
$Q_{\mathrm{anc},r}$ & 12.5\% & Increase & Yes & 32.35~m & $[16.7, 150]$ \\
$Q_r$ & 12.3\% & Decrease & Yes & 36.50~m & $[0.0067, 0.060]$ \\
$Q_{\mathrm{anc},e_\psi}$ & 10.8\% & Increase & Yes & 32.93~m & $[16.7, 150]$ \\
$Q_u$ & 1.2\% & Non-monotonic & No & 36.41~m & $[0.044, 0.396]$ \\
$R_{\Delta n}$ & 1.2\% & Non-monotonic & No & 36.41~m & $[50.3, 453]$ \\
$Q_{\mathrm{anc},u}$ & 0.2\% & Non-monotonic & No & 36.71~m & $[0.22, 1.98]$ \\
$R_{\mathrm{anc},\Delta n}$ & 0.2\% & Non-monotonic & No & 36.71~m & $[10.1, 90.6]$ \\
\bottomrule
\end{tabular}

\raggedright\footnotesize $^{a}$ $N_c=N_p/4$ in the $N_p$ sweep; baseline $e_{y,\max}=36.8$~m.
\end{table}

Seven parameters ($Q_{e_\psi}, Q_{e_y}, R_{\dot\delta}, Q_{\mathrm{anc},e_y}, Q_{\mathrm{anc},r}, Q_{\mathrm{anc},e_\psi}, Q_r$) report boundary hits (\texttt{hit\_boundary = True} in Table~\ref{tab:mmg-sensitivity-top}). The remaining eight exhibit non-monotonic response curves, with $N_p = 80$ producing an optimal local error of $34.8$~m when excluding the severe $N_p = 20$ truncation outlier ($538.3$~m).

\subsubsection{Bayesian Optimization over the Curvature Gain}
\label{ssec:mmg-bo}

A $14$-dimensional joint Bayesian optimization was performed at four discrete curvature scaling levels $c_\kappa \in \{1, 2, 3, 4\}$, running $76$ iterations per configuration (Table~\ref{tab:mmg-bo-alpha}). The search for $c_\kappa = 1$ was performed once over the bounds derived from the MMG OAT sweep, whereas the searches for $c_\kappa \in \{2, 3, 4\}$ were all performed over a common range defined for $c_\kappa = 2$, in which $Q_{e_\psi} \ge 30$. Optimization convergence rates degraded for $c_\kappa \neq 1$ ($76/76$ valid iterations for $c_\kappa = 1$, versus $65/76, 67/76$, and $68/76$ for $c_\kappa = 2, 3, 4$, respectively). However, tracking performance exhibited a strong non-monotonic dependence on $c_\kappa$: $e_{y,\max} = 18.0$~m ($c_\kappa = 1$), $11.15$~m ($c_\kappa = 2$), $0.99$~m ($c_\kappa = 3$), and $12.95$~m ($c_\kappa = 4$). Among the gains evaluated over the common range, $c_\kappa = 3$ yields an $11$- to $13$-fold reduction in peak error relative to the neighboring values $c_\kappa = 2$ and $4$.

\begin{table}[htbp]
\centering
\footnotesize
\renewcommand{\arraystretch}{0.8}
\setlength{\aboverulesep}{0.2ex}
\setlength{\belowrulesep}{0.3ex}
\setlength{\tabcolsep}{4pt}
\caption{Best Bayesian optimization tracking performance across discrete curvature scaling gains $c_\kappa$ on the MMG plant; $e_{y,\max}$ is that of the verification run with the listed weights (Figure~\ref{fig:mmg-alpha-ey-comparison}).}
\label{tab:mmg-bo-alpha}
\begin{tabular}{rrrrrrr}
\toprule
$c_\kappa$ & Best $n$ & $e_{y,\max}$ [m] & Success Rate & $Q_{e_y}$ & $Q_{e_\psi}$ & $R_{\dot\delta}$ \\
\midrule
1 & 22 & 18.00 & 76/76 & 3412.8 & 0.060 & 66.5 \\
2 & 76 & 11.15 & 65/76 & 1124.8 & 30.0 & 0.675 \\
3 & 42 & 0.99 & 67/76 & 65.2 & 30.0 & 0.675 \\
4 & 35 & 12.95 & 68/76 & 4748.2 & 30.0 & 0.158 \\
\bottomrule
\end{tabular}
\end{table}

The best configuration at $c_\kappa = 3$ ($n = 42$, $e_{y,\max} = 0.987$~m, $\bm{Q}_\text{path} = \mathrm{diag}(65.243, 30.000, 0.1667, 0.00303, 0.0167)$, $\bm{R}_\text{mpc} = \mathrm{diag}(0.675, 0.595)$) placed the heading weight at $Q_{e_\psi} = 30.0$, the lower limit of the common search range (Section~\ref{ssec:qepsi-reversal}), matching the $c_\kappa = 2$ configuration while differing in lateral error weight $Q_{e_y}$ and control rate weight $R_{\dot\delta}$. Numerical solver failures did not correlate directly with tracking quality ($c_\kappa = 3$ experienced 9 failures alongside peak tracking, whereas $c_\kappa = 2$ logged 11 failures and $c_\kappa=4$ logged $8$, both with much larger errors), consistent with failures arising primarily from the Hessian ill-conditioning induced by extreme $Q_{e_\psi}$ and $R_{\dot\delta}$ values (Section~\ref{sec:curvature-dominance}) rather than from $c_\kappa$.

\begin{figure}[tbp]
    \centering
    \includegraphics[width=.6\columnwidth]{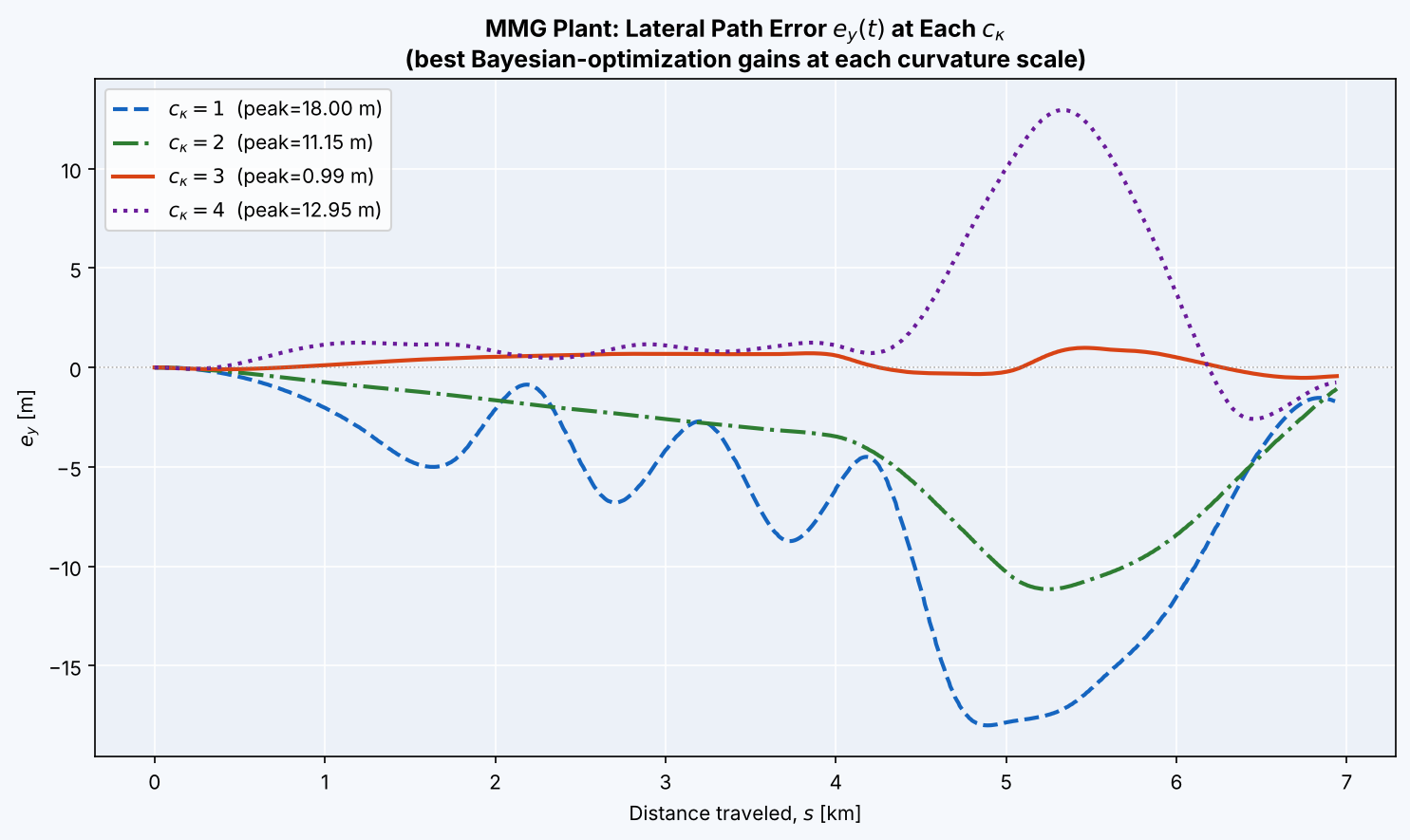}
    \caption{Cross-track error profile $e_y(s)$ along path arc length $s$ for optimal parameters across $c_\kappa \in \{1,2,3,4\}$ on the MMG plant.}
    \label{fig:mmg-alpha-ey-comparison}
\end{figure}

Evaluating cross-track profiles $e_y(s)$ (Figure~\ref{fig:mmg-alpha-ey-comparison}) reveals directional dynamics across $c_\kappa$: $c_\kappa = 1$ and $2$ generate negative excursions ($-18.0$~m and $-11.15$~m near $s = 5$~km), indicating feedforward under-compensation; $c_\kappa = 4$ overshoots positively ($+12.95$~m near $s=5.3$~km), signifying over-compensation; $c_\kappa = 3$ acts as a balanced crossover, suppressing peak errors and restoring $e_y \approx 0$ rapidly. In addition, $c_\kappa = 1$ exhibits persistent small-amplitude oscillations caused by reliance on feedback correction rather than feedforward compensation.

\subsubsection{Closed-Loop Verification at the Optimum}
\label{ssec:mmg-result-analysis}

The optimal $c_\kappa = 3$ parameter calibration ($n = 42$, $e_{y,\max} = 0.987$~m) was verified in a standalone closed-loop simulation on the MMG plant.

\newsavebox{\bxCa}\newsavebox{\bxCb}
\newlength{\hfigC}\newlength{\wfigCa}\newlength{\wfigCb}
\sbox{\bxCa}{\includegraphics{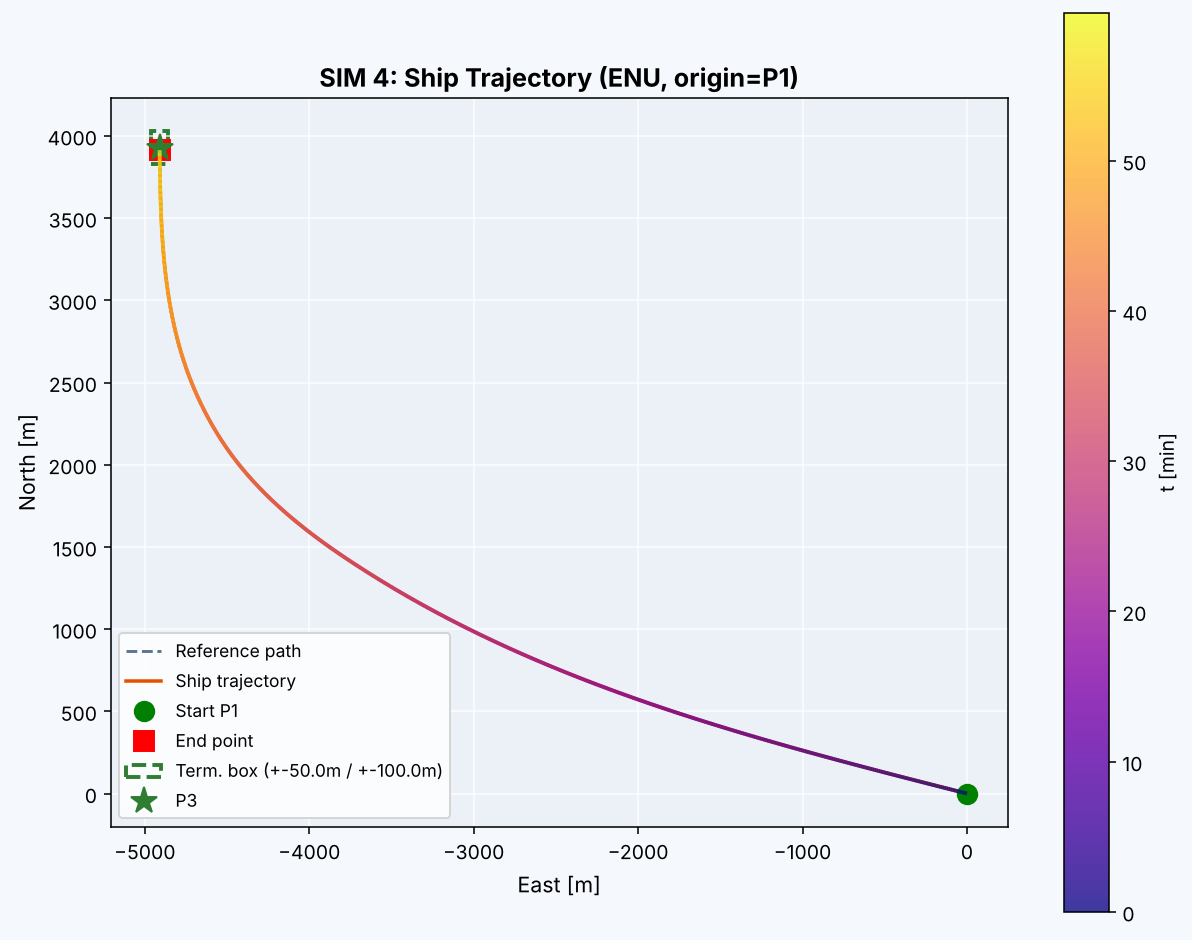}}
\sbox{\bxCb}{\includegraphics{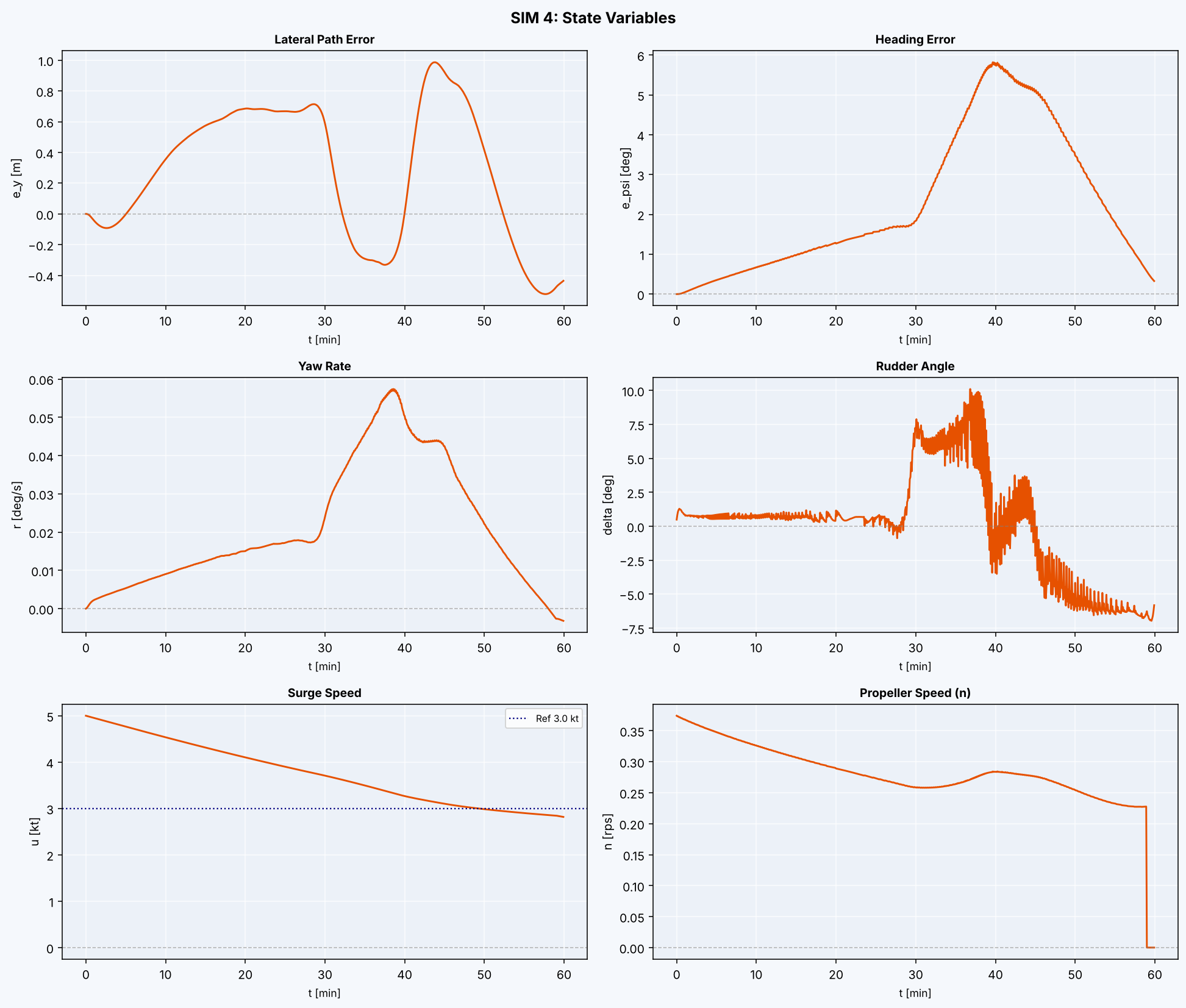}}
\setlength{\hfigC}{\fpeval{0.96*\textwidth/(\wd\bxCa/\ht\bxCa+\wd\bxCb/\ht\bxCb)}pt}
\setlength{\wfigCa}{\fpeval{\hfigC*\wd\bxCa/\ht\bxCa}pt}
\setlength{\wfigCb}{\fpeval{\hfigC*\wd\bxCb/\ht\bxCb}pt}
\begin{figure*}[thbp]
    \centering
    \begin{subfigure}[t]{\wfigCa}
        \centering
        \includegraphics[width=\linewidth]{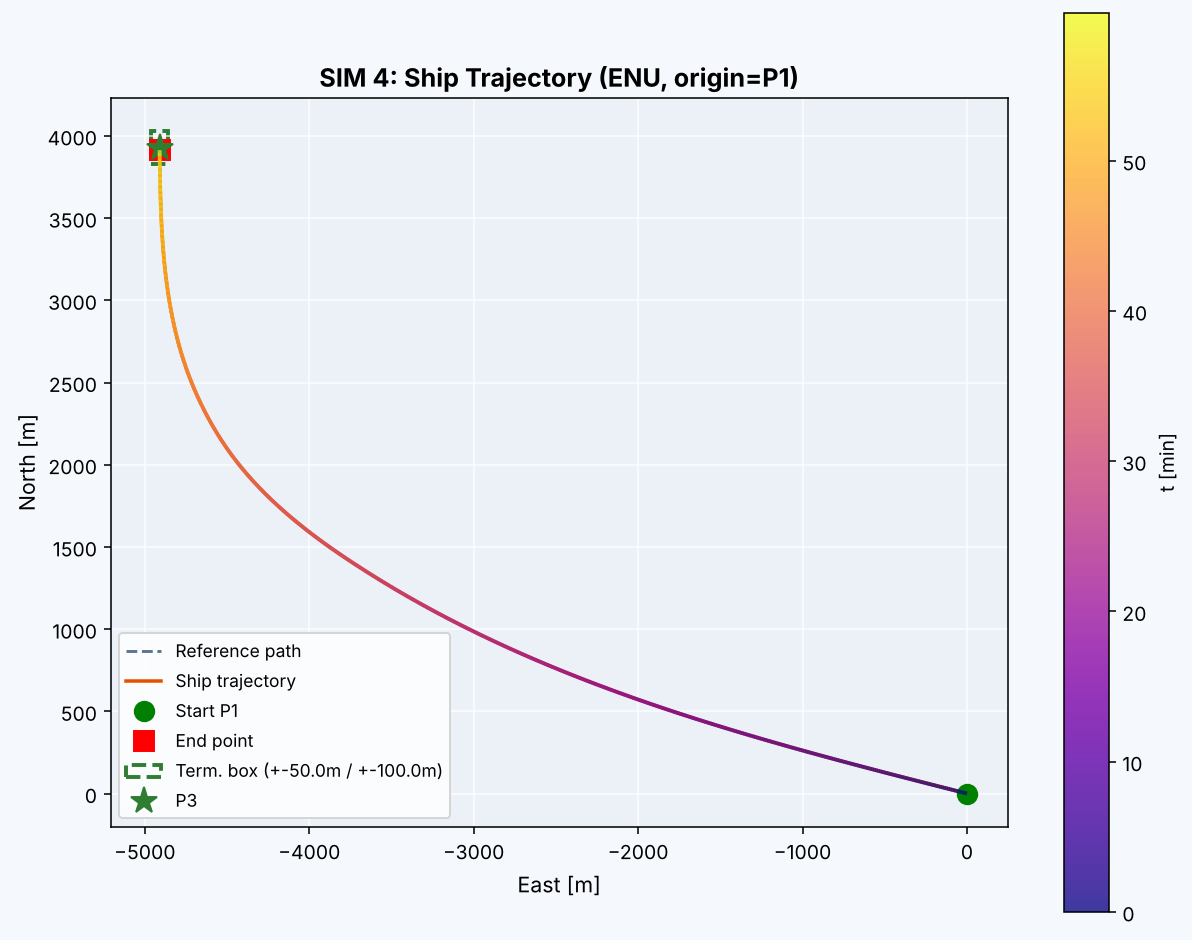}
        \caption{Closed-loop trajectory.}
        \label{fig:mmg-alpha3-trajectory}
    \end{subfigure}
    \hfill
    \begin{subfigure}[t]{\wfigCb}
        \centering
        \includegraphics[width=\linewidth]{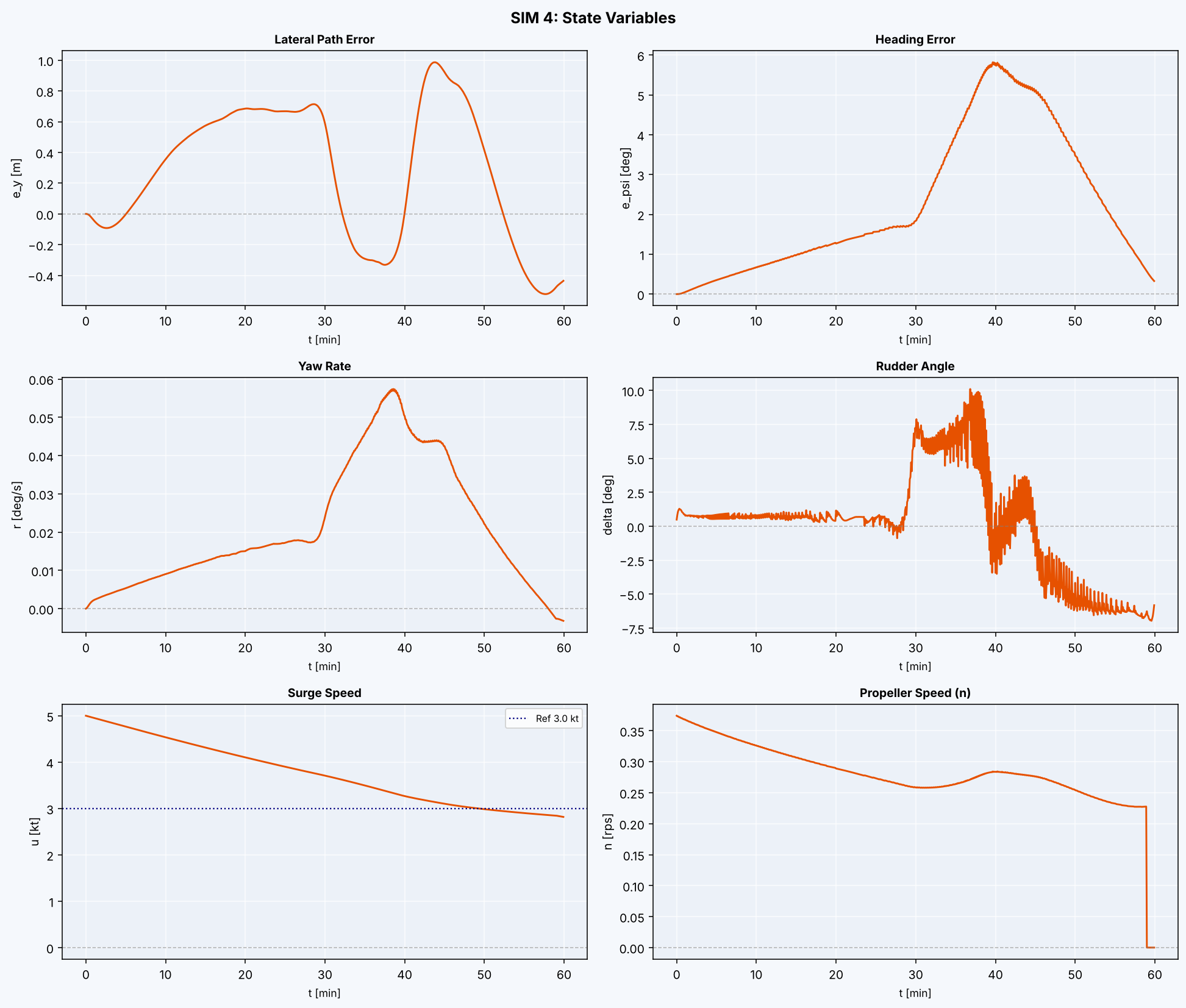}
        \caption{Closed-loop state responses.}
        \label{fig:mmg-alpha3-states}
    \end{subfigure}
    \caption{Closed-loop results on the MMG plant under the optimal $c_\kappa = 3$ calibration.}
    \label{fig:mmg-alpha3}
\end{figure*}

The standalone run (Figure~\ref{fig:mmg-alpha3-trajectory}) reproduced the optimization metric ($e_{y,\max} \approx 0.99$~m), demonstrating smooth path convergence from waypoint $P_1$ into the termination boundary. The state responses (Figure~\ref{fig:mmg-alpha3-states}) show that the cross-track error remains bounded within $0.71$~m during the initial $30$~minutes, peaking at $0.99$~m at $t \approx 43.8$~min before decaying toward zero. Rudder angle stays within $\pm2^\circ$ along straight segments, expanding to $-6.6^\circ / +10.1^\circ$ with high-frequency chattering between $t \approx 30\text{--}55$~min during maximum path curvature. Surge speed decays smoothly to $\approx2.8$~kt, slightly below the $3$~kt target after $t \approx 50$~min, while propeller speed decreases smoothly before terminating at the final waypoint. As on the Nomoto plant, the applied first input never reached an input bound; an input bound was active somewhere in the control horizon at $57\%$ of the steps, and these later-horizon constraints changed the applied first input by an RMS of $0.054$ in normalized units (about $30\%$ of its RMS value), so on the MMG plant the constraint correction $\bm{U}_c$ of Eq.~\eqref{eq:U-decomposition} is not negligible and the analysis of Section~\ref{ssec:optimal-control-law-decomp}, which sets it to zero, is approximate. Re-solving this closed loop with an exact active-set solver gives $e_{y,\max}=1.11$~m with the same rudder chattering, so the chattering is not a solver artifact.

\subsubsection{Mechanistic Analysis of \texorpdfstring{$Q_{e_\psi}$}{Qepsi} Sensitivity Reversal}
\label{ssec:qepsi-reversal}

The preceding OAT analysis highlighted a key discrepancy: $Q_{e_\psi}$ is the dominant weight whose OAT-identified optimization direction reverses most clearly between the two vessel models (increasing on the Nomoto plant, whereas decreasing on the MMG plant). Because $Q_{e_\psi} = 30$ in Table~\ref{tab:mmg-bo-alpha} (for $c_\kappa \in \{2, 3, 4\}$ the search was restricted to $Q_{e_\psi} \ge 30$) coincides with the lower limit of the common search range, it marks that limit rather than an interior optimum. For $c_\kappa = 1$, searched over the extended range, a reduced $Q_{e_\psi}$ is consistently preferred. The reversal is therefore established at $c_\kappa = 1$, where the range permitted it, and the range-limited searches at $c_\kappa \ge 2$ do not contradict it. Consequently, this reversal is interpreted as a plant-level structural phenomenon: Nomoto favors a large $Q_{e_\psi}$, whereas MMG favors a small $Q_{e_\psi}$.

\begin{figure}[htbp]
    \centering
    \includegraphics[width=.95\columnwidth]{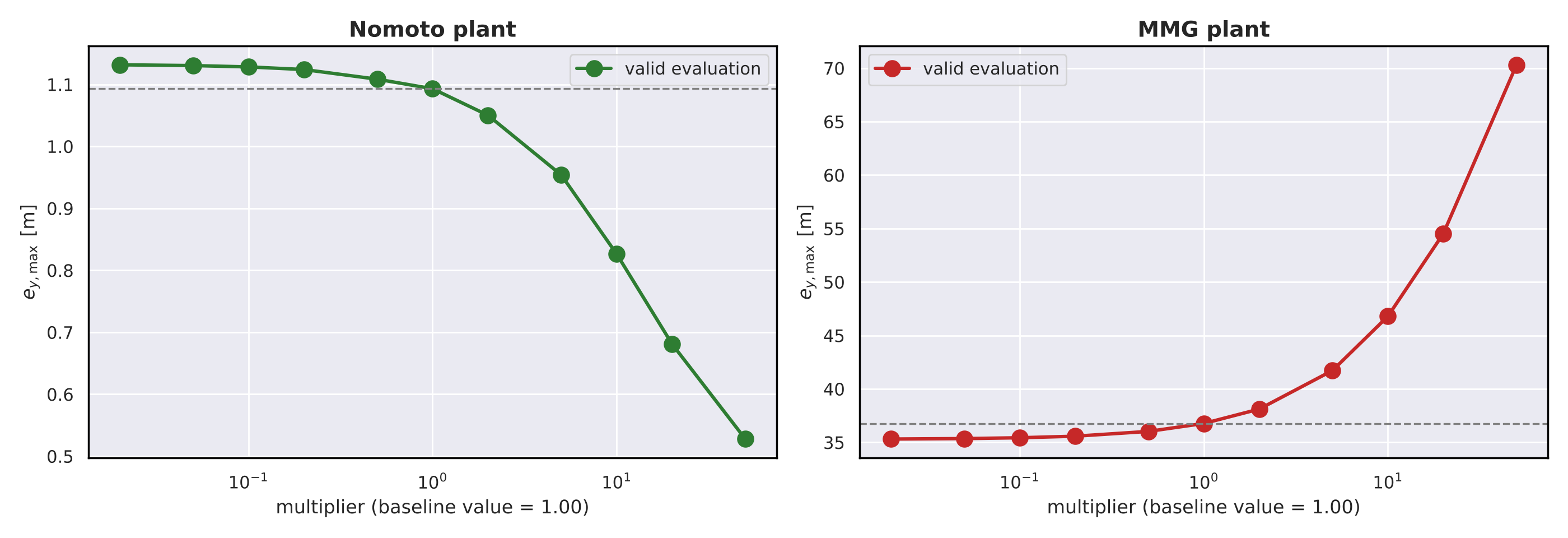}
    \caption{OAT sensitivity profiles of $Q_{e_\psi}$ evaluated on the Nomoto plant (left) versus the MMG plant (right) across identical multiplier and baseline scales. The sensitivity gradient exhibits a distinct sign reversal between the two plant models.}
    \label{fig:qepsi-nomoto-vs-mmg}
\end{figure}

As visualized in Figure~\ref{fig:qepsi-nomoto-vs-mmg}, the physical mechanism behind this reversal stems directly from the kinematic structure of the Nomoto model. Because the Nomoto model neglects sway dynamics ($v = 0$), the vessel heading $\psi$ coincides identically with its course over ground by construction. Consequently, minimizing the heading error $e_\psi$ on the Nomoto plant is mathematically equivalent to driving the vessel's true velocity vector onto the reference path. In contrast, this equivalence breaks down for the full nonlinear MMG plant. The actual course over ground for the MMG model is defined as $\chi = \psi + \beta$, where $\beta = \tan^{-1}(v/u)$ represents the drift (sway) angle omitted from the Nomoto state formulation. Thus, path-following accuracy on the MMG plant is governed by the course error $e_\chi = e_\psi + \beta$ rather than $e_\psi$ alone.

\begin{figure}[htbp]
    \centering
    \includegraphics[width=.6\columnwidth]{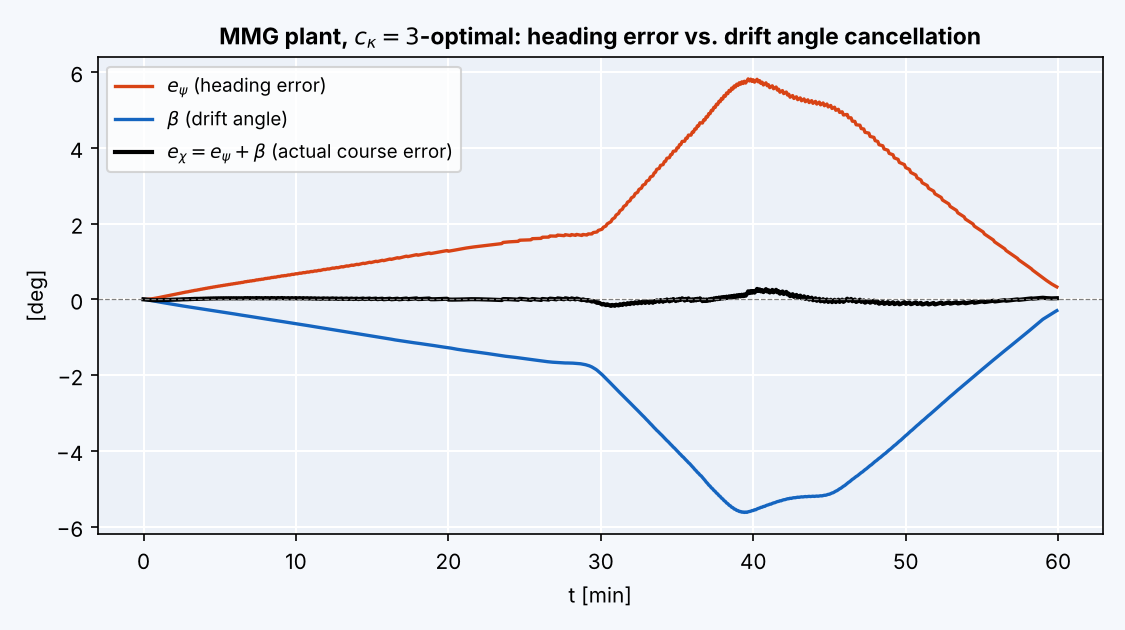}
    \caption{Closed-loop time series of heading error $e_\psi$, drift angle $\beta$, and the composite course error $e_\chi = e_\psi + \beta$ for the MMG plant under the optimal $c_\kappa = 3$ calibration.}
    \label{fig:mmg-alpha3-drift-cancellation}
\end{figure}

Quantifying $\beta$ directly from the closed-loop trajectories of the optimal $c_\kappa = 3$ calibration (Figure~\ref{fig:mmg-alpha3-drift-cancellation}) reveals that the drift magnitude $|\beta|$ tracks path curvature almost perfectly ($\mathrm{corr}(|\beta|, |\kappa|) = 0.999$). Furthermore, $e_\psi$ and $\beta$ consistently exhibit opposite signs whenever non-negligible drift occurs. As a result, heading error and drift angle nearly cancel each other, reducing the mean absolute course error to $|e_\chi| = 0.047^\circ$ compared to a mean heading error of $|e_\psi| = 2.256^\circ$—representing a $48\times$ error reduction through natural drift compensation. This cancellation mechanism was independently validated using raw position telemetry: the vessel's course angle, derived from successive spatial coordinates, lags the heading $\psi$ by an average value matching $|\beta|$ to three decimal places.

These findings directly explain the opposite tuning requirements for $Q_{e_\psi}$. On the Nomoto plant, $e_\psi$ directly represents the true course error, making heavy penalization optimal. On the MMG plant, however, $e_\psi$ acts as one half of a self-canceling state pair; a transient heading error reflects necessary drift-angle compensation that maintains the vessel on the reference course rather than poor tracking performance. Heavy penalization via a large $Q_{e_\psi}$ forces $e_\psi$ toward zero, suppressing the heading offset required to sustain the correct course vector and wasting control authority. Therefore, reducing $Q_{e_\psi}$ is beneficial for the MMG plant at $c_\kappa = 1$, and the value $Q_{e_\psi} = 30$ reported for $c_\kappa \ge 2$ in Table~\ref{tab:mmg-bo-alpha} reflects the lower limit of the search range rather than a shift in the physical tuning direction.

 \subsubsection{Critical Role of Curvature Feedforward Under Model Mismatch}
 \label{ssec:ff-matters-more-mmg} 
 Re-optimizing all $14$ cost weights independently at each discrete
curvature gain $c_\kappa \in \{1, 2, 3, 4\}$ (Table~\ref{tab:mmg-bo-alpha})
isolates $c_\kappa = 3$ as a highly pronounced optimum on the MMG
plant, yielding an 11- to 13-fold reduction in peak tracking error compared to the adjacent gain values $c_\kappa=2$ and
$c_\kappa=4$. By contrast,
on the matched Nomoto plant, $c_\kappa = 1$ is theoretically exact by
construction (Section~\ref{ssec:optimal-control-law-decomp}), and
the OAT sweep identifies $c_\kappa = 1$ as the best value, with a recommended range of $[1.00,\,1.50]$ (Table~\ref{tab:nomoto-sensitivity-top} and Figure~\ref{fig:nomoto-sensitivity-oat}). Curvature feedforward therefore assumes
a qualitatively more vital role on the MMG plant not because
feedforward acts as a novel mechanism, but because determining its
correct magnitude presents a nontrivial estimation problem under
model mismatch: while minor deviations in $c_\kappa$ exert negligible
influence on the matched Nomoto system, improper calibration on the
unmodeled MMG plant incurs performance degradation of up to an order
of magnitude.

\section{Conclusion}
\label{sec:conclusion}

\subsection{Summary of Findings}
\label{ssec:findings-summary}

This study investigated whether a predictive controller synthesized from a first-order Nomoto--surge model (Section~\ref{ssec:discrete-normalized-model})—identified solely from standard sea-trial maneuvers—can execute accurate berthing control on a high-fidelity MMG plant. Through the analytical decomposition $\bm{U}^\ast = \bm{U}_{x_0} + \bm{U}_{D_m} + \bm{U}_\text{ref}$ (Sections~\ref{ssec:optimal-control-law-decomp}--\ref{ssec:mismatch-mechanism}), a staged parameter-design framework (Section~\ref{ssec:opt-strategy}), and comparative maneuvering simulations (Sections~\ref{ssec:nomoto-results}--\ref{ssec:mmg-reopt}), the mechanistic origins of controller behavior and transfer failure were established:

\begin{enumerate}[label=\textbf{F\arabic* --}, leftmargin=*]
  \item \textbf{Dominance of curvature feedforward:} Across all tested $Q_{e_y}$ weights, direct cross-track error ($e_y$) feedback remains structurally secondary, whereas the curvature feedforward component $\bm{U}_{D_m}$ dictates trajectory tracking precision (Sections~\ref{ssec:feedback-limits},~\ref{sec:curvature-dominance}).
  
  \item \textbf{Feedback authority saturation via $\bm{H}^{-1}$:} The marginal control action of $\bm{U}_{D_m}$ decays by four orders of magnitude as $Q_{e_y}$ increases. Consequently, retuning state error weights alone cannot bridge the plant-model gap.
  
  \item \textbf{Model-plant mismatch floor:} Nomoto-optimized parameters suffer a severe performance breakdown when transferred to the MMG plant, with peak cross-track error escalating from $0.0414~\text{m}$ to $21.02~\text{m}$ ($508\times$). Tighter nominal calibration worsens closed-loop transfer due to unmodeled dynamic modes.
  
  \item \textbf{Systematic curvature-scaling bias:} The model mismatch manifests as a deterministic directional bias rather than a zero-mean bounded disturbance. The drift angle strongly correlates with path curvature ($r_\mathrm{P} = 0.999$), rendering fixed-bound constraint tightening ineffective (Sections~\ref{sec:mismatch},~\ref{ssec:qepsi-reversal}).
  
  \item \textbf{Efficacy and limits of curvature gain adjustment:} Jointly re-optimizing the scalar curvature gain $c_\kappa$ with cost weights drastically reduces $e_{y,\max}$ from $21.02~\text{m}$ to $0.987~\text{m}$ (Section~\ref{ssec:mmg-bo}). The remaining $24\times$ discrepancy relative to the matched baseline is most likely caused mainly by the omitted sway velocity $v$, which induces a drift angle (Section~\ref{ssec:qepsi-reversal}); nonlinear resistance and propeller--rudder interaction, which the nominal model also omits, may contribute, and the present study does not separate these effects.
  
  \item \textbf{Inactivity of constraint tightening:} Because the disturbance bias is systematic (F4), the constraint tightening was inactive in practice. The ancillary controller ($\bm{K}_\text{anc}$) provided error compensation, while the nominal MPC served as the foundational architecture rather than an empirical robustness demonstrator; for this reason the controller is referred to as linear MPC with ancillary feedback rather than tube MPC.
  
  \item \textbf{Limitations of One-at-a-Time (OAT) screening:} OAT identifies the direction in which each parameter influences $e_{y,\max}$ but does not locate the joint optimum. On the Nomoto plant, the individual sweeps favored increasing $Q_{e_y}$ and $Q_{e_\psi}$ up to the sweep boundary, whereas the joint Bayesian optimum placed both weights at the lower end of their OAT-recommended ranges, indicating an interaction that one-at-a-time variation cannot resolve (Section~\ref{ssec:bo-nomoto}). OAT is therefore restricted to pruning the search space ahead of a joint optimizer.
  
  \item \textbf{Heading error penalty inversion:} On the MMG plant, hydrodynamic drift induces a partial cancellation between $e_\psi$ and drift angle ($|e_\chi| \ll |e_\psi|$). Consequently, heavily penalizing $e_\psi$ suppresses a naturally stabilizing mechanism inherent to full MMG dynamics.
  
  \item \textbf{Undeployability of single-objective tracking optima:} Single-objective $e_{y,\max}$ minimization yields aggressive control action with severe rudder chattering (sign-flip rates exceeding $50\%$), highlighting the necessity of multi-objective trade-offs. The ancillary feedback $\bm{K}_\text{anc}$ is a contributing cause: on the MMG plant at $c_\kappa=3$, removing it lowers the RMS rudder rate from $0.35$ to $0.04^\circ/\text{s}$ and the sign-flip rate from $77\%$ to $42\%$, but raises $e_{y,\max}$ to $1.94$~m.
\end{enumerate}

\subsection{Limitations and Future Work}
\label{ssec:limitations-future-work}

\textbf{Multi-Objective Parameter Optimization.}
To resolve the high-frequency actuator chatter observed in single-objective tracking optima (F9), future calibration frameworks should employ multi-objective Bayesian optimization. Formulating a joint Pareto objective that penalizes both tracking error ($e_{y,\max}$) and control effort variation ($\Delta \bm{u}$) will yield smooth, physically realizable control laws with minimal sacrifice in tracking accuracy.

\textbf{Structural State Augmentation and Feedback Restoration.}
The structural weakness of direct $e_y$ feedback stems from the near-zero entry $A_{d,r\delta}=1.54\times10^{-4}~\mathrm{s^{-1}}$ of the discretized state-transition matrix, caused by the large effective time constant ($T = 549~\text{s}$ at $5$~kt). Because this limitation is structural, it cannot be circumvented by cost-matrix tuning alone. Prospective interventions comprise a second-order Nomoto model that reintroduces the yaw-acceleration state $\dot r$, a disturbance observer that estimates the model--plant mismatch and adds it to $\bm{d}_d$, and an integral error state ($\dot\eta = e_y$). A shorter prediction horizon would strengthen direct $e_y$ feedback but also shortens the curvature preview; with the optimized weights, shortening $N_p$ below $240$ increased $e_{y,\max}$ on both plants (Section~\ref{ssec:opt-strategy}). Most notably, augmenting the internal model with the sway velocity $v$ through $\dot e_y = u_0 e_\psi + v$ directly addresses the most likely main source of the residual mismatch identified in F5 and forms the primary priority for subsequent structural enhancements, at the cost of a model change and additional identification effort.

\textbf{Environmental Disturbances and Measurement Noise.}
All results above are obtained without wind, current, waves or measurement noise. A sensitivity check of the final MMG controller ($c_\kappa=3$, weights unchanged) shows the consequences. A uniform $0.1$~m/s current across the initial path raises $e_{y,\max}$ to about $23$~m, and $0.2$~m/s to about $46$~m, as a steady offset, because the controller has neither integral action nor a disturbance estimate. A $1$~kn ($0.51$~m/s) current toward $225^\circ$ drives the rudder to its $35^\circ$ limit, and the vessel drifts up to $291$~m from the path and does not reach the end of the path. Gaussian measurement noise (standard deviations $0.5$~m in position, $0.1^\circ$ in heading, $0.01^\circ$/s in yaw rate and $0.05$~m/s in surge speed) raises $e_{y,\max}$ to $6.3$~m on average over five seeds (range $4.5$--$8.4$~m) and drives the rudder to its $35^\circ$ limit, mainly through the yaw-rate channel. Operation in a real harbor therefore requires the disturbance observer or integral state discussed above, measurement filtering, and the multi-objective tuning that penalizes rudder activity.

\textbf{Offline Feedforward Calibration vs. Real-Time Gain Adaptation.}
To ensure robust feedforward tracking along curved maneuvers, future research presents two complementary avenues for curvature gain ($c_\kappa$) calibration. For pre-deployment setup, estimating $c_\kappa$ offline via linear regression over a single curved-path trial provides a deterministic baseline that completely avoids multi-dimensional closed-loop confounding. Alternatively, transitioning $c_\kappa$ into a real-time adaptive parameter driven by one-step-ahead heading residuals represents a promising line of inquiry for dynamic disturbance attenuation. Realizing this online framework will require multi-variable residual filtering to decouple physical sway drift from heading errors, alongside update-rate selection that guarantees closed-loop convergence without interfering with the outer predictive control loop.

\textbf{Scope of the Findings.}
The main aim of this study was to examine whether a linear MPC designed from a low-order model identified with standard maneuvers can be applied in the decelerating approach phase of berthing. The results support this possibility for the studied case: on the MMG plant, the controller followed the $6.9$~km approach path with a peak cross-track error of $0.99$~m while slowing from $5$ to $3$~kt. The explanations of this behavior (findings F1, F2 and F8) follow from the structure of the nominal model and the cost, such as the relative degree of four from $\dot\delta$ to $e_y$ and the large ratio $T/T_s$ at low speed, and are therefore expected to carry over to other slow, large ships. The specific values, in particular the optimum $c_\kappa=3$ and the residual error, were obtained for one hull, one reference path and one deceleration profile. Confirming them for other hulls, paths, speed profiles and environmental conditions is an important next step.

\clearpage
\appendix
\section{One-at-a-Time Sensitivity Sweep on the Matched Plant}
\label{app:oat-sweep}

\begin{figure*}[htbp]
    \centering
    \includegraphics[width=.6\textwidth,height=0.8\textheight,keepaspectratio]{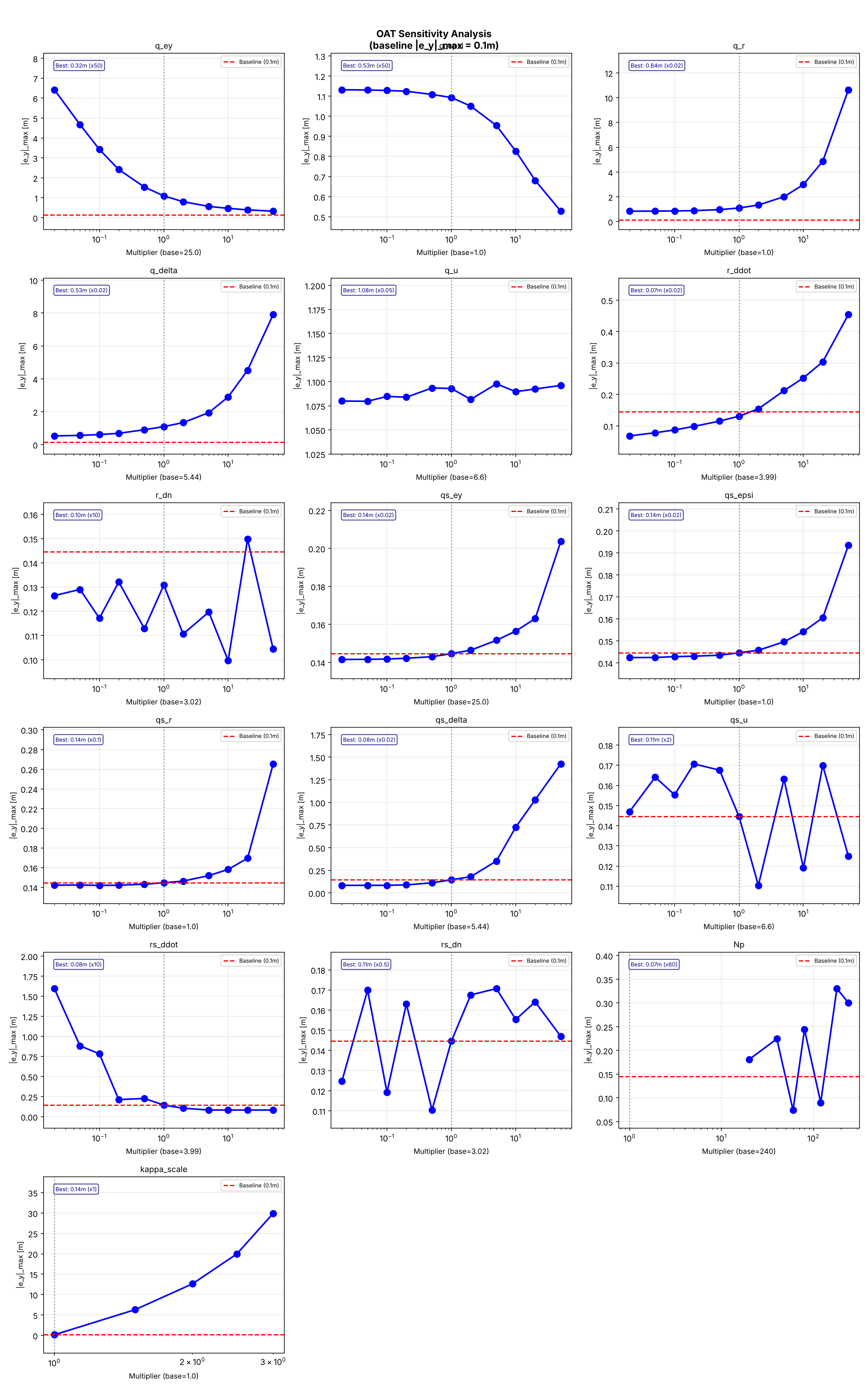}
    \caption{One-at-a-Time (OAT) sensitivity sweep evaluated on the matched Nomoto plant.}
    \label{fig:nomoto-sensitivity-oat}
\end{figure*}

Figure~\ref{fig:nomoto-sensitivity-oat} shows the peak cross-track error $e_{y,\max}$ obtained for every multiplier of each of the sixteen parameters evaluated in Section~\ref{ssec:nomoto-oat}; the corresponding sensitivities are ranked in Table~\ref{tab:nomoto-sensitivity-top}.

\section{One-at-a-Time Sensitivity Sweep on the MMG Plant}
\label{app:oat-sweep-mmg}

\begin{figure*}[htbp]
    \centering
    \includegraphics[width=.6\textwidth,height=0.8\textheight,keepaspectratio]{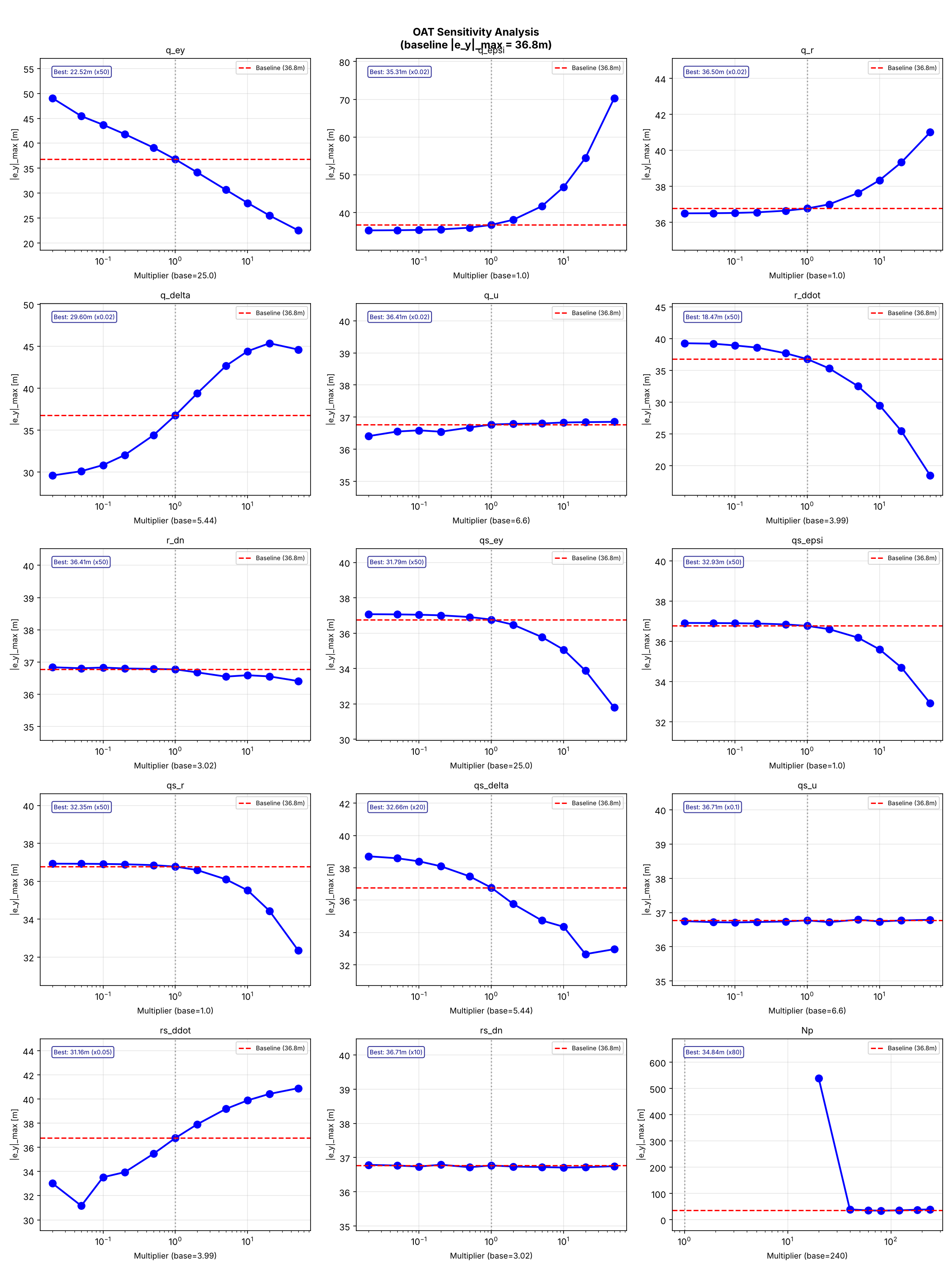}
    \caption{OAT sensitivity sweep executed on the full MMG plant. }
    \label{fig:mmg-sensitivity-oat}
\end{figure*}

Figure~\ref{fig:mmg-sensitivity-oat} shows the same sweep executed on the full nonlinear MMG plant, whose sensitivities are ranked in Table~\ref{tab:mmg-sensitivity-top}.

\clearpage

\bibliographystyle{elsarticle-num}
\bibliography{sample}

\end{document}